\documentclass[aps,prd,twocolumn,superscriptaddress,footinbib,floatfix,longbibliography,preprintnumbers]{revtex4-2}
\usepackage{graphicx}
\usepackage{amsmath,amssymb}
\usepackage{booktabs}
\usepackage{xcolor}
\usepackage[normalem]{ulem}
\usepackage[colorlinks=true,linkcolor=blue,citecolor=blue,urlcolor=blue]{hyperref}

\usepackage{cleveref}

\crefname{equation}{Eq.}{Eqs.}
\crefname{figure}{Fig.}{Figs.}
\crefname{table}{Table}{Tables}
\crefname{section}{Sec.}{Secs.}
\crefname{subsection}{Sec.}{Secs.}
\crefname{appsection}{App.}{Apps.}

\begin{document}

\preprint{FERMILAB-PUB-26-0798-T}

\title{Unpolarized, Helicity, and Transversity TMDPDFs of Proton: \\ Lattice QCD results with Chiral Fermions at Physical Quark Masses}

\author{Xiang Gao}
\email{xgao@bnl.gov}
\affiliation{Physics Division, Brookhaven National Laboratory, Upton, New York 11973, USA}
\author{Jinchen He}
\email{jinchen@fnal.gov}
\affiliation{Fermi National Accelerator Laboratory, Batavia, IL 60510, USA}
\affiliation{Maryland Center for Fundamental Physics, University of Maryland, College Park, MD 20742, USA}
\affiliation{Physics Division, Argonne National Laboratory, Lemont, IL 60439, USA}
\author{Swagato Mukherjee}
\affiliation{Physics Division, Brookhaven National Laboratory, Upton, New York 11973, USA}
\author{Peter Petreczky}
\affiliation{Physics Division, Brookhaven National Laboratory, Upton, New York 11973, USA}
\author{Yong Zhao}
\affiliation{Physics Division, Argonne National Laboratory, Lemont, IL 60439, USA}

\begin{abstract}
We determine the proton isovector transverse-momentum-dependent parton distribution functions (TMDPDFs) in the unpolarized, helicity, and transversity channels from lattice QCD at physical quark masses. The nonperturbative Coulomb-gauge-fixed quasi-TMD beam functions are perturbatively matched to light-cone distributions using the nonperturbative Collins-Soper kernel, extracted from pion quasi-TMD wave functions, and the nonperturbative intrinsic soft function, obtained by combining those wave functions with a large-momentum pion form factor. All physical results are obtained using a unitary chiral-fermion setup for the same $2+1$-flavor physical-mass domain-wall fermion ensemble, reaching a transverse separation $b_T$ as large as 1.25 fm or $(160\ {\rm MeV})^{-1}$. For moderate values of longitudinal-momentum fraction $x$, all three TMDPDFs exhibit similar falloff in $b_T$, despite their different magnitudes. The soft-function-subtracted TMDPDFs show an exponential decay for large $b_T$. At small-$b_T$ behavior of the TMDPDF is constrained through perturbative matching to the corresponding collinear PDF, which is computed using the same lattice QCD setup. These allow us to obtain the transverse-momentum ($k_T$) dependence of TMDPDFs. The resulting TMDPDFs provide the first complete lattice QCD calculations of spin-dependent three-dimensional momentum structures of proton, where all the necessary nonperturbative ingredients are computed using the same unitary physical-mass setup.
\end{abstract}
\maketitle

\section{Introduction}
\label{sec:introduction}

As a generalization of the collinear parton distribution functions (PDFs), the distribution of transverse momentum in a hard scattering process encodes information on transverse hadron structure. When the measured transverse momentum is small compared with the hard scale, the corresponding spectrum is sensitive to correlations over both perturbative and hadronic transverse distances. Transverse-momentum-dependent parton distribution functions (TMDPDFs) describe these correlations in a factorized treatment of semi-inclusive deep-inelastic scattering, Drell-Yan production, and low-transverse-momentum vector-boson production~\cite{Collins:2011zzd,Collins:1984kg,Boussarie:2023izj}. Measurements at Jefferson Lab and the Electron-Ion Collider, together with hadron-collider data, thus offer complementary access to the three-dimensional momentum and spin structure of the proton~\cite{Dudek:2012vr,Accardi:2023chb,Boer:2011fh,Accardi:2012qut,AbdulKhalek:2021gbh,Abir:2023fpo,Amoroso:2022eow}.

The separation of short- and long-distance physics is particularly transparent in the transverse-coordinate representation, where $b_T$ is conjugate to the parton transverse momentum $k_T$. At small $b_T$, an operator product expansion (OPE) expresses a TMDPDF in terms of collinear PDFs and perturbative matching coefficients. At large $b_T$, nonperturbative contributions which are not captured by the collinear expansion enter. Its scale dependence follows from two distinct evolutions: the usual renormalization-group evolution with the hard scale, and rapidity evolution governed by the Collins-Soper (CS) kernel~\cite{Collins:1981uk,Collins:1984kg}. The latter independently requires nonperturbative input at large $b_T$, so that a description of transverse-momentum spectra across hard scales rests on both the distributions themselves and a controlled treatment of their evolution.

Phenomenological determinations have evolved from early parametrizations of the nonperturbative contribution~\cite{Davies:1984sp,Ladinsky:1993zn, Landry:2002ix,Konychev:2005iy,Sun:2014dqm,DAlesio:2014mrz} into global analyses that combine measurements over a range of processes and scales~\cite{Bacchetta:2017gcc,Scimemi:2017etj,Bertone:2019nxa, Scimemi:2019cmh,Bacchetta:2019sam,Hautmann:2020cyp,Bury:2022czx, Bacchetta:2022awv,Isaacson:2023iui,Aslan:2024nqg,Moos:2023yfa, Bacchetta:2024qre,Moos:2025sal,Barry:2025glq,Fernando:2026elp}. Analyses of pion-induced Drell-Yan production similarly investigate the transverse structure of the pion~\cite{Vladimirov:2019bfa,Cerutti:2022lmb,Barry:2023qqh,Rossi:2025pwh,Chang:2026rft}. In such extractions, a single TMDPDF is never isolated: it is extracted together with the other functions entering the cross section, with data at different scales tied together by evolution. Comparisons across processes therefore test the distributions and the framework that relates them at the same time.

Polarization introduces further structure. The leading-twist time-reversal-even quark TMDPDFs with collinear counterparts include the unpolarized distribution $f_1$, the helicity distribution $g_{1L}$, and the transversity distribution $h_1$. They encode distinct spin correlations in the proton, yet share the same soft subtraction and rapidity evolution. Comparing these channels separates differences in their overall magnitude from differences in their transverse shape. 
The transverse dependence of the polarized distributions, however,
remains less well constrained phenomenologically, both for helicity
TMDPDFs~\cite{Bacchetta:2024yzl,Yang:2024drd,Yang:2026fwo}
and for transversity~
\cite{Anselmino:2013vqa,
Anselmino:2015sxa,
Gamberg:2022kdb}
In particular, transversity is chiral odd and enters a scattering observable only in combination with another chiral-odd quantity~\cite{Jaffe:1991ra,Jaffe:1991kp,DAlesio:2010sag,COMPASS:2023vqt}.

Lattice QCD offers complementary access to these spin-dependent distributions through hadronic matrix elements, although the light-cone correlations that define TMDPDFs are not directly accessible in Euclidean space-time. Large-momentum effective theory (LaMET) instead starts from quasi-distributions defined by equal-time correlations in a boosted hadron and relates them to light-cone distributions through an expansion in the inverse hadron momentum~\cite{Ji:2013dva,Ji:2014gla,Ji:2020ect,Ji:2024oka}. 
This expansion factorizes a perturbatively calculable matching coefficient from the long-distance physics shared by the equal-time and light-cone quantities. For TMD observables~\cite{Ji:2018hvs,Ebert:2019okf, Ebert:2019tvc,Ji:2019ewn,Vladimirov:2020ofp,Ebert:2020gxr,Ji:2020brr,Ji:2021znw,Ebert:2022fmh}, the matching also requires the CS kernel~\cite{Ji:2014hxa,Ebert:2018gzl} and an intrinsic soft function~\cite{Ji:2019sxk}. 
Since their large-distance behavior is nonperturbative, determining them is an essential part of extracting individual light-cone distributions from lattice matrix elements. The framework has been further extended to subleading power~\cite{Rodini:2022wic}, gluon quasi-TMDs~\cite{Schindler:2022eva,Zhu:2022bja}, and higher-order matching~\cite{delRio:2023pse,Ji:2023pba}.

Gauge-invariant lattice constructions employ nonlocal operators with staple-shaped Wilson lines, whose renormalization has been investigated within various approaches~\cite{Shanahan:2019zcq,Green:2020xco, Zhang:2022xuw,Alexandrou:2023ucc,Avkhadiev:2023poz,Spanoudes:2024kpb}. The CS kernel has been determined from the momentum dependence of quasi-TMD matrix elements, which provides nonperturbative access to rapidity evolution~\cite{Shanahan:2020zxr,LatticeParton:2020uhz,Li:2021wvl, Schlemmer:2021aij,Shanahan:2021tst,LatticePartonLPC:2022eev, Shu:2023cot,LatticePartonLPC:2023pdv,Avkhadiev:2023poz, Avkhadiev:2024mgd,Avkhadiev:2025wps}. The intrinsic soft function has likewise been extracted from the factorization of large-momentum-transfer meson form factors in terms of the corresponding quasi-TMD wave functions (quasi-TMDWFs)~\cite{Ji:2019sxk,Deng:2022gzi,LatticeParton:2020uhz,Li:2021wvl,LatticePartonLPC:2023pdv}. Together these ingredients have enabled lattice calculations of pion TMD wave functions~\cite{LatticeParton:2023xdl}, unpolarized nucleon TMDPDFs~\cite{LatticePartonCollaborationLPC:2022myp}, and pion and nucleon Boer-Mulders functions~\cite{LPC:2024voq,LPC:2025spt}.

The nonlocal Wilson lines in gauge-invariant quasi-TMD operators require additional ultraviolet renormalization and can exponentially degrade the numerical signal at large transverse separation. The Coulomb-gauge approach~\cite{Gao:2023lny,Zhao:2023ptv} offers a complementary construction: after gauge fixing, the equal-time quark bilinear contains no explicit staple-shaped Wilson line, and its relation to a light-cone TMD is established through LaMET expansion. 
Applications of this approach include a determination of the CS kernel~\cite{Bollweg:2024zet}, a combined study of pion TMD wave functions, the soft function, and pion TMDPDFs~\cite{Bollweg:2025iol}, and the unpolarized and helicity quasi-TMD beam functions of the proton~\cite{Bollweg:2025ecn}. These calculations reach transverse separations of order $1~{\rm fm}$, and thus provide the basis for the study of the large-$b_T$ region pursued here.

In this work, we carry out a complete lattice determination of the proton isovector TMDPDFs in three spin channels at physical quark masses. We compute quasi-beam matrix elements  with large momentum boost. The CS kernel is extracted from pion quasi-TMDWFs, and the same wave functions, together with large-momentum pion form factors, determine the intrinsic soft function needed to match the individual proton distributions. The proton matrix elements at $b_T=0$ in turn yield the collinear inputs entering the small-$b_T$ expansion. With these ingredients we examine both the spin-channel ratios and the individual distributions and reconstruct their dependence on transverse momentum.

\cref{sec:factorization} introduces the theoretical framework, including the proton and pion matrix elements, their common renormalization scheme, and the factorization relations for the TMDPDFs and their nonperturbative inputs. The lattice simulation and correlation functions are described in \cref{sec:lattice}, followed by the extraction of the proton quasi-TMD beam functions in \cref{sec:proton}. \cref{sec:cs} and \cref{sec:soft} present the pion calculations of the CS kernel and intrinsic soft function. In \cref{sec:results}, we discuss the spin-channel ratios and individual light-cone TMDPDFs, their small-$b_T$ connection to collinear PDFs, and their reconstruction in transverse momentum. Our conclusions follow. The appendices provide the collinear PDF extraction and the small-$b_T$ OPE predictions in \cref{sec:collinear}, the momentum-space spin-channel ratios in \cref{sec:momentum_ratios}, and the scheme dependence of the intrinsic soft function in \cref{sec:soft_scheme}.

\section{Theoretical framework}
\label{sec:factorization}

\subsection{Proton Quasi-TMD Matrix Elements and LaMET Matching}

The light-cone parton distributions that define TMDPDFs are not directly accessible in Euclidean lattice QCD. Large-momentum effective theory (LaMET) relates them instead to quasi-distributions defined from equal-time correlations in a boosted hadron through an expansion in inverse powers of its momentum. We employ the Coulomb-gauge construction~\cite{Gao:2023lny,Zhao:2023ptv}, in which the spatially separated quark fields are not connected by an explicit staple-shaped Wilson line. Coulomb-gauge quasi-PDFs belong to the same universality class as their gauge-invariant counterparts~\cite{Ji:2020ect,Hatta:2013gta}. In the TMD case, the corresponding factorization relates the Coulomb-gauge quasi-TMDs to light-cone distributions through perturbative matching, CS evolution, and the nonperturbative soft factor~\cite{Zhao:2023ptv}.

We use Euclidean Dirac matrices for lattice operators and spin projectors, with $\gamma^t\equiv\gamma_4$. For external four-momenta and light-cone kinematics, we use the Minkowski metric $g^{\mu\nu}=\mathrm{diag}(1,-1,-1,-1)$, with $P^t$ denoting the hadron energy and $P_z$ the longitudinal component of its three-momentum.

For a proton of momentum $P^\mu=(P^t,0,0,P_z)$ and polarization $\Lambda$, the bare isovector quasi-TMD matrix element deonted by the superscript ``0'' at lattice spacing $a$ is 
\begin{align}
 &\tilde h^0_{\tilde\Gamma}(b_z,b_T,P_z;a)
 =\frac{1}{2P^t}\nonumber\\
 &\quad\times\langle P,\Lambda|
 \bar q(b_z/2,\vec b_T)\tilde\Gamma q(-b_z/2,\vec0)
 |P,\Lambda\rangle_{\nabla\cdot\vec A=0}.
 \label{eq:bare_beam}
\end{align}
Here $b_z$ and $\vec b_T$ are the longitudinal and transverse separations of the quark fields, with $b_T=|\vec b_T|$. The bilinear is understood to denote the isovector combination $\bar u\tilde\Gamma u-\bar d\tilde\Gamma d$, whose disconnected contractions cancel in the isospin-symmetric limit. The Dirac structure of the bilinear selects the quark polarization channel, while the projector entering the three-point function selects the proton spin. We choose these structures in pairs,
\begin{align}
 (\tilde\Gamma,{\cal P}_\Gamma)
 =\begin{cases}
 \bigl(\gamma^t,(1+\gamma^t)/2\bigr),&f_1,\\
 \bigl(i\gamma^5\gamma^z,(1+\gamma^t)i\gamma^5\gamma^z/2\bigr),&g_{1L},\\
 \bigl(i\gamma^y\gamma^z,(1+\gamma^t)i\gamma^5\gamma^x/2\bigr),&h_1.
 \end{cases}
 \label{eq:projectors}
\end{align}
so that the three matrix elements provide the quasi-TMD inputs for the unpolarized, helicity, and transversity channels. In the transversity channel, the tensor insertion and proton projector both select the quark and proton polarization along $\hat x$. 

The connection to the light-cone distributions is most conveniently expressed in longitudinal momentum-fraction space. At fixed $b_T$, the quasi-TMD beam function is the Fourier transform
\begin{align}
 \tilde f^{\rm R}_{\tilde\Gamma}(x,b_T,P_z)
 =P_z\int\frac{db_z}{2\pi}e^{ixP_zb_z}
 \tilde h^{\rm R}_{\tilde\Gamma}(b_z,b_T,P_z),
 \label{eq:quasibeam}
\end{align}
where $\tilde h^{\rm R}_{\tilde\Gamma}$ is the matrix element in the renormalization scheme defined below. Here $x$ is conjugate to $P_zb_z$. We use $\tilde\Gamma$ to label the equal-time Dirac structure and $\Gamma$ for the corresponding light-cone spin channel. The extraction and longitudinal continuation of the matrix elements needed for the transform are described in \cref{sec:proton}.

At large proton momentum, the quasi-beam function factorizes into the light-cone TMDPDF and a perturbative hard coefficient, together with nonperturbative soft factor and CS kernel. The matching relation reads
\begin{align}
 &\sqrt{S_I^{\rm R}}\,\tilde f^{\rm R}_{\tilde\Gamma}
 =f_\Gamma(x,b_T;\mu,\zeta)H_f(xP_z,\mu)
 \nonumber\\
 &\quad\times
 \exp\!\left[\frac{\gamma^{\overline{\rm MS}}(b_T,\mu)}{2}
       \ln\frac{(2xP_z)^2}{\zeta}\right]
 \nonumber\\
 &\quad+{\cal O}\!\left(\frac{\Lambda_{\rm QCD}}{xP_z},
                   \frac{1}{xP_zb_T}\right).
 \label{eq:matching}
\end{align}
Here $H_f(x,P_z;\mu)=|C_{\rm TMD}(xP_z;\mu)|^2$ is the Coulomb-gauge hard kernel, where $C_{\rm TMD}$ is the coefficient for matching the QCD quark field operator onto soft-collinear effective theory (SCET)~\cite{Vladimirov:2020ofp}.
This matching coefficient has been calculated at next-to-leading order (NLO)~\cite{Zhao:2023ptv}. The quantities $S_I^{\rm R}(b_T;\mu)$ and $\gamma^{\overline{\rm MS}}(b_T,\mu)$ denote the intrinsic soft function in our particular renormalization scheme ``R'' and the CS kernel, respectively.
In this scheme, the $b_T$-dependent pion quasi-TMDWF matrix element at $b_z=0$ and $P_z=0$ is used to renormalize both the pion quasi-TMDWF matrix elements at $P_z>0$ and the proton quasi-TMDPDF matrix elements in all spin channels. These ratios cancel the common ultraviolet renormalization factors, including the quark-field renormalization there is only quark wave function renormalization. The explicit definitions are given in \cref{eq:ratio_scheme} and \cref{eq:pion_ratio}. The scheme dependence on ``R'' cancels between the quasi-TMD beam function and intrinsic soft factor once they are combined together. Hence, from now on, we omit the superscript ``R'' on renormalized quantities unless otherwise necessary.
The soft function supplies the soft subtraction, while the CS kernel relates the quasi-distribution rapidity scale $(2xP_z)^2$ to the light-cone scale $\zeta$. We use the 
Coulomb-gauge coefficient with next-to-leading-logarithmic (NLL) renormalization-group improvement~\cite{Zhao:2023ptv}, and the same hard-matching accuracy in the pion analysis. Note that Due to the double logarithmic term, the NLL accuracy uses a tree-level matching coefficient, one-loop noncusp anomalous dimensions, and two-loop cusp anomalous dimensions.

Throughout this article $f_\Gamma$ denotes the normalized distributions $\{f_1^{u-d},g_{1L}^{u-d}/g_A,h_1^{u-d}/g_T\}$, where $g_A$ and $g_T$ are the isovector axial and tensor charges. The same normalization is used for the corresponding collinear PDFs. Our convention for the CS kernel is
\begin{align}
 \frac{\partial\ln f_\Gamma(x,b_T;\mu,\zeta)}
      {\partial\ln\sqrt\zeta}
 =\gamma^{\overline{\rm MS}}(b_T,\mu).
 \label{eq:cs_convention}
\end{align}
All distributions are quoted at $\mu=2~{\rm GeV}$ and $\zeta=4~{\rm GeV}^2$ unless stated otherwise. The power corrections in \cref{eq:matching} become increasingly important when $xP_z$ and/or $xP_zb_T$ are small. This motivates the emphasis on moderate $x$ and the separate short-$b_T$ treatment developed in \cref{sec:short_distance}.

From \cref{eq:matching} it is clear that individual TMDPDFs  require, in addition to the proton quasi-beam functions, the CS kernel and the intrinsic soft function. We determine both nonperturbative inputs from pion matrix elements in the same lattice setup: the momentum dependence of the pion quasi-TMDWF gives the kernel~\cite{Bollweg:2024zet}, while its combination with a large-momentum pion form factor yields the soft function~\cite{Bollweg:2025iol}. We first introduce these pion matrix elements and the common renormalization scheme, then describe the relations used to extract the two inputs.

\subsection{Pion Quasi-TMD Wave Function}

The pion quasi-TMDWF is constructed from a vacuum-to-pion matrix element of a spatially separated quark bilinear in the same Coulomb gauge. For a pion with momentum $P^\mu=(P^t,0,0,P_z)$, we define the bare coordinate-space amplitude at lattice spacing $a$ as 
\begin{align}
 &\tilde\varphi^0_{\tilde\Gamma}(b_z,b_T,P_z;a)
 =\frac{e^{-ib_zP_z/2}}{if_\pi N_{\tilde\Gamma}}\nonumber\\
 &\quad\times\langle\Omega|\bar q(b_z/2,\vec b_T)\tilde\Gamma
 q(-b_z/2,\vec{0})|P\rangle_{\rm CG}.
 \label{eq:pion_wf}
\end{align}
Here $|\Omega\rangle$ is the QCD vacuum, $b_z$ is the longitudinal separation, and the exponential fixes the phase convention for symmetric quark coordinates. We use the temporal axial structure $\tilde\Gamma=\gamma^t\gamma^5$, for which $N_{\tilde\Gamma}=E_\pi$, so the
local matrix element in \cref{eq:pion_wf} is $i f_\pi E_\pi$.

The zero-momentum amplitude at $b_z=0$ supplies the transverse-separation-dependent denominator of the renormalization scheme ``R'' introduced below. The boosted matrix elements, in turn, determine the CS kernel and enter the extraction of the intrinsic soft function. The pion calculation thus provides both the intermediate normalization of the quasi-TMD matrix elements and the nonperturbative inputs needed for their matching to light-cone distributions.

\subsection{Renormalization}
\label{sec:ratio_scheme}

The bare matrix elements require ultraviolet renormalization before they can be matched to light-cone distributions. In Coulomb gauge, the common quark-field renormalization is independent of the quark separation and of the external hadron state~\cite{Gao:2023lny,Zhang:2024omt}. It can therefore be canceled by dividing the matrix element by a pion quasi-TMDWF matrix element. We take this denominator at zero longitudinal separation and zero pion momentum, retaining its dependence on $b_T$. With an additional normalization of the local proton matrix element, we define the R-scheme renormalized matrix element as
\begin{align}
 \tilde h_{\tilde\Gamma}(b_z,b_T,P_z)
 &=\frac{\tilde h^0_{\tilde\Gamma}(b_z,b_T,P_z;a)}
 {\tilde\varphi^0_{\gamma^t\gamma^5}(0,b_T,0;a)}
 \frac{\tilde\varphi^0_{\gamma^t\gamma^5}(0,0,0;a)}
 {\tilde h^0_{\tilde\Gamma}(0,0,P_z;a)},
 \label{eq:ratio_scheme}
\end{align}
where the denominator is the zero-momentum pion amplitude defined in \cref{eq:pion_wf}.
We use it for all three proton channels. Together with the first ratio, the local normalization factor sets $\tilde h_{\tilde\Gamma}(0,0,P_z)=1$ in every channel. The resulting ratio is independent of $\mu$, and the corresponding light-cone distributions carry the local charge normalization specified above.

Although the ``R'' scheme renormalization factor is nonperturbative at large  $b_T$, it does not cause any issue in the final TMDPDF. This is because the intrinsic soft function is extracted using pion quasi-TMDWFs renormalized with the same factor in \cref{eq:ratio_scheme}, which exactly cancels in the combination $\sqrt{S_I^{\rm R}}\,\tilde f^{\rm R}_{\tilde\Gamma}$ together with the scheme dependence. The $b_T$-dependence of the R-scheme quasi-beam function alone therefore does not the determine profile of the light-cone TMDPDF; that profile follows after the soft factor and the remaining matching ingredients are included, subject to the accuracy of the factorization and the lattice calculation.

\subsection{Collins-Soper Kernel from Pion Quasi-TMD Wave Functions}

The CS kernel governs rapidity evolution independently of the external hadron. It can therefore be extracted from pion matrix elements and applied to the proton distributions. The pion quasi-TMDWF is particularly useful for the moderate $x$ region, where the quark and antiquark both carry appreciable longitudinal momentum and the large-momentum expansion is less sensitive to endpoint effects.

To determine the kernel, we divide the pion amplitudes at each momentum by the same rest-frame denominator used in \cref{eq:ratio_scheme}. The resulting R-scheme amplitude and its longitudinal Fourier transform are
\begin{align}
 &\tilde\varphi_{\gamma^t\gamma^5}(b_z,b_T,P_z)
 =\frac{\tilde\varphi^0_{\gamma^t\gamma^5}(b_z,b_T,P_z;a)}
 {\tilde\varphi^0_{\gamma^t\gamma^5}(0,b_T,0;a)},
 \label{eq:pion_ratio}\\
 &\tilde\phi_{\gamma^t\gamma^5}(x,b_T,P_z)
 =P_z\int\frac{db_z}{2\pi}e^{ixP_zb_z}
 \tilde\varphi_{\gamma^t\gamma^5}(b_z,b_T,P_z).
 \label{eq:pion_fourier}
\end{align}
The momentum fraction $x$ is conjugate to $b_zP_z$.

The LaMET factorization of \cref{eq:pion_fourier} separates the perturbative matching from the light-cone TMD wave function and the intrinsic soft function~\cite{Ji:2019sxk,Ji:2021znw,Zhao:2023ptv}:
\begin{align}
 &\sqrt{S_I^{\rm R}(b_T,y_n;\mu)}\,
 \tilde\phi(x,b_T,P_z)\nonumber\\
 &\quad=\phi(x,b_T,y_n;\mu,\zeta,\bar\zeta)
 H_\phi+{\rm p.c.},
 \label{eq:pion_matching}
\end{align}
where $\phi$ is the light-cone pion TMD wave function, $y_n$ is the rapidity parameter, and ${\rm p.c.}$ denotes power corrections. The two rapidity scales correspond to the quark and antiquark momentum fractions: $\zeta=2(xP^+)^2e^{-2y_n}$, where $y_n$ is the auxiliary rapidity parameter that sets the CS scale $\zeta$, and $\bar\zeta=2((1-x)P^+)^2e^{-2y_n}$, with $P^+=(P^t+P_z)/\sqrt2$. 
The hard factor is the product of their matching coefficients, $H_\phi=C_{\rm TMD}(xP_z;\mu)C_{\rm TMD}((1-x)P_z;\mu)$. We suppress the Dirac label on $\tilde\phi$ for the temporal axial projection used here.

The rapidity-dependent soft function in \cref{eq:pion_matching} is related to the $y_n=0$ quantity in \cref{eq:matching} by $S_I^{\rm R}(b_T,y_n;\mu)=S_I^{\rm R}(b_T;\mu)\exp[-2y_n\gamma^{\overline{\rm MS}}(b_T,\mu)]$~\cite{Bollweg:2025iol}. The ``R'' scheme renormalization factor is independent of the pion momentum and does not alter this rapidity evolution. Together with the evolution of the light-cone TMD wave function, this relation separates the boost dependence governed by the CS kernel from the hard matching coefficient.

At fixed $(x,b_T)$, we extract the CS kernel by paramterizating the quasi-TMDWFs according to their factorization formula
\begin{align}
 \tilde\phi(x,b_T,P_z;\mu)
 &=A(x,b_T)H_\phi(x,1-x,P_z;\mu)\nonumber\\
 &\quad\times
 \exp\!\left[\tilde\gamma(x,b_T)
              \ln\frac{P_z}{P_{\rm fix}}\right],
 \label{eq:cs_fit}
\end{align}
where $A(x,b_T)$ is a momentum-independent fit amplitude and $P_{\rm fix}$ is a reference momentum. The two light-cone rapidity scales are held fixed as the pion boost is varied; the use of $P_z$ in the evolution follows the large-momentum relation $P^+\simeq\sqrt2 P_z$. In logarithmic scales, the fitted slope in $\ln P_z$, $\tilde\gamma(x,b_T)$, approaches the $x$-independent kernel in the leading-power description; finite-momentum power corrections can induce residual $x$ dependence.
We determine $\gamma^{\overline{\rm MS}}(b_T,\mu)$ from a constant fit to these slopes in a selected central-$x$ region. The momentum and $x$ ranges, their variations, and the resulting kernel are discussed in \cref{sec:cs}. 

\subsection{Pion Form Factor and Intrinsic Soft Function}

The CS kernel determines rapidity evolution but does not by itself fix the soft subtraction needed for an individual TMDPDF. To obtain the intrinsic soft function, we combine the pion quasi-TMDWFs with a matrix element of two currents separated in the transverse plane. We define the dimensionless form factor
\begin{align}
 F(b_T,P_1,P_2,\Gamma,\Gamma')
 =-4N_c\frac{\langle P_2|J_\Gamma(b_T)J_{\Gamma'}(0)|P_1\rangle}
                    {f_\pi^2(P_1\cdot P_2)},
 \label{eq:pion_formfactor}
\end{align}
where $J_\Gamma=\bar q\Gamma q$, with the flavor labels of the two currents suppressed, and $f_\pi$ is the pion decay constant. The labels $\Gamma,\Gamma'$ here specify the current structures and are distinct from the proton spin-channel label used above. The pion momenta are chosen back to back, $P_{1,2}=(P^t,0,0,\pm P_z)$, so that the spacelike momentum transfer is $Q^2=-(P_1-P_2)^2=4P_z^2$. 
Motivated by the Fierz-rearrangement strategy for suppressing higher-twist contamination~\cite{Li:2021wvl,Deng:2022gzi,LatticePartonLPC:2023pdv}, we combine the transverse vector and axial-vector channels with equal weights. Denoting the form factor with identical current insertions $\Gamma=\Gamma'$ by $F_\Gamma(b_T,P_z)$, we use
\begin{align}
 F(b_T,P_z)=\frac{1}{2}\left[
 F_{\gamma^y}(b_T,P_z)+F_{\gamma^y\gamma^5}(b_T,P_z)
 \right].
\end{align}
The ground-state contributions are extracted separately in the two channels and averaged on each bootstrap sample.
In the factorization below, $F(b_T,P_z)$ abbreviates the form factor in these kinematics.

At large momentum transfer, the form factor factorizes into two light-cone pion TMD wave functions and a perturbative hard kernel~\cite{Ji:2019sxk,Ji:2021znw,Deng:2022gzi}. Suppressing the wave-function scale arguments and power corrections, the leading contribution is
\begin{align}
 F(b_T,P_z)&=\int dx_1dx_2\,H_F(x_1,x_2,P_z;\mu)
 \nonumber\\
 &\quad\times\phi^\dagger(x_1,b_T,y_n;\mu)
 \phi(x_2,b_T,-y_n;\mu).
 \label{eq:formfactor_factorization}
\end{align}
The wave functions correspond to pions moving in opposite directions; their $y_n$ dependence cancels in the product. The hard kernel $H_F$ is built from Sudakov factors. Combining \cref{eq:formfactor_factorization} with \cref{eq:pion_matching} at $y_n=0$ gives the soft function in terms of the lattice form factor and quasi-TMDWFs. For a common pion boost, the leading-power relation is
\begin{align}
 S_I^{\rm R}(b_T;\mu)
 &=\frac{F(b_T,P_z)}
 {\displaystyle\int dx_1dx_2\,H_F(x_1,x_2,P_z;\mu)
                        \tilde\Phi^\dagger(x_1)\tilde\Phi(x_2)},
 \label{eq:soft_extraction}\\
 \tilde\Phi(x)&=\frac{\tilde\phi(x,b_T,P_z)}
 {H_\phi(x,1-x,P_z;\mu)}.
 \label{eq:reduced_wavefunction}
\end{align}
The reduced quasi-TMDWFs $\tilde\Phi$ removes the single-parton hard factors before the convolution. Because the quasi-TMDWFs use the same pion denominator as the proton matrix elements, \cref{eq:soft_extraction} determines the soft function in precisely the scheme required by \cref{eq:matching}. In particular, the intermediate pion-denominator dependence cancels in the matched product $\sqrt{S_I^{\rm R}}\,\tilde f_{\tilde\Gamma}^{\rm R}$.

The form-factor convolution samples a broader range of momentum fractions than the central region used for the CS kernel. Its treatment near the endpoints, the comparison of different pion momenta, and the associated finite-momentum sensitivity are described in \cref{sec:soft}. Together, the proton quasi-beam functions, the CS kernel, and this soft function provide the inputs for the individual light-cone TMDPDFs in \cref{eq:matching}.

\section{Lattice Simulation}
\label{sec:lattice}

\subsection{Lattice Setup}

\begin{table*}[t]
 \centering
 \begin{tabular}{lcccc}
 \toprule
 Correlator & $n_z$ & $t_{\rm sep}/a$ & $N_{\rm cfg}$ &
 $N_{\rm exact},\,N_{\rm sloppy}$\\
 \midrule
 Proton quasi-TMD & $7$ & $4$ & $81$ & $1,16$\\
                    &     & $6$ & $81$ & $1,32$\\
                    &     & $8$ & $81$ & $1,64$\\
                    &     & $10$ & $81$ & $1,128$\\
 Proton rest-frame & $0$ & $6,8,10$ & $81$ & $1,4$\\
 Pion quasi-TMD wave function & $0$ & n/a & $63$ & $1,32$\\
                              & $5,6,7,8$ & n/a & $63$ & $1,128$\\
 Pion form factor & $6,8$ & $6,8,10,12$ & $72$ & $1,128$\\
 \bottomrule
 \end{tabular}
 \caption{Statistics of the proton and pion correlator calculations. $N_{\rm cfg}$ is the number of gauge configurations, and $N_{\rm exact}$ and $N_{\rm sloppy}$ are the numbers of exact and sloppy solves per configuration for the listed momenta and source-sink separations. The separation $t_{\rm sep}$ is not applicable to the pion quasi-TMDWF two-point correlator.}
 \label{tab:statistics}
\end{table*}

The proton quasi-beam functions and the pion matrix elements entering the CS kernel and intrinsic soft function are calculated on the physical-mass 64I ensemble generated by the RBC and UKQCD Collaborations~\cite{RBC:2014ntl,RBC:2023pvn}. The ensemble uses $2+1$ flavors of domain-wall fermions and the Iwasaki gauge action. Domain-wall fermions preserve chiral symmetry well at finite lattice spacing~\cite{Shamir:1993zy,Furman:1994ky}. The lattice dimensions are $L_s^3\times L_t\times L_5=64^3\times128\times12$, where $L_5$ is the extent in the fifth dimension. The inverse lattice spacing is $a^{-1}=2.3549(49)~{\rm GeV}$, corresponding to $a=0.0836~{\rm fm}$ and a spatial extent of approximately $5.35~{\rm fm}$. All calculations are carried out under an unitary setup using the physical-mass sea and valance  domain-wall fermions.

The hadron momenta are chosen along the $z$ direction in units of $2\pi/(L_sa)=0.232~{\rm GeV}$, so that $P_z=2\pi n_z/(L_sa)$. \cref{tab:statistics} summarizes the momenta, source-sink separations, and statistics of the individual correlator calculations. Quark propagators are computed on Coulomb-gauge-fixed configurations with a deflated solver using 2000 eigenvectors. The measurements use the \texttt{GPT} software suite and the \texttt{Grid} library~\cite{GPT,Boyle:2016lbp,Yamaguchi:2022feu}.

The nonlocal proton and pion bilinears require a definite gauge-fixing prescription on each configuration. We fix to Coulomb gauge independently on each time slice by minimizing
\begin{align}
 F[U^\Omega]=-
 \frac{1}{9V}\sum_{\vec x}\sum_{i=1}^3
 {\rm Re}\,{\rm Tr}\,U_i^\Omega(t,\vec x),
 \label{eq:gauge_fixing}
\end{align}
where $U_i^\Omega(t,\vec x)$ are the spatial links after the gauge transformation $\Omega$, and $V$ is the spatial lattice volume. We use the first converged gauge-fixed copy, following Refs.~\cite{Bollweg:2024zet,Bollweg:2025iol,Bollweg:2025ecn}. Convergence is required on every time slice, with $\theta(t)<10^{-14}$, where $\theta(t)$ is the normalized mean-square residual of the lattice Coulomb-gauge condition, as defined in Ref.~\cite{Hudspith:2014oja}. The nonlocal bilinears constructed on these configurations do not contain an explicit staple-shaped Wilson line. Their finite-momentum matrix elements are gauge dependent and are related to the light-cone TMDPDFs through the Coulomb-gauge LaMET expansion of \cref{sec:factorization}~\cite{Hatta:2013gta,Gao:2023lny,Zhao:2023ptv}.

\subsection{Proton Correlation Functions}

We obtain the proton matrix elements in \cref{eq:bare_beam} from Euclidean two- and three-point functions. Their dependence on the source-sink separation and the operator insertion time allows us to extract the ground-state matrix element and control the excited-state contributions. The proton interpolating operator is
\begin{align}
 N_\alpha^s(\vec x,t)=\epsilon_{abc}u_{a\alpha}^s(\vec x,t)
 \left[u_b^s(\vec x,t)^TC\gamma_5d_c^s(\vec x,t)\right],
 \label{eq:proton_interpolator}
\end{align}
where $C=\gamma^t\gamma^y$, $a,b,c$ are color indices, and $s$ denotes the smearing of the quark fields. We use boosted Gaussian smearing~\cite{Bali:2016lva,Izubuchi:2019lyk} with radius $r_G=0.75~{\rm fm}$ to improve the overlap with the proton. The quark boost parameters are $j_z=0$ and $3$ for proton momenta $n_z=0$ and $7$, respectively. The momentum-projected two-point function is
\begin{align}
 C_2(t,\vec P)&=\sum_{\vec x}e^{-i\vec P\cdot\vec x}
 {\cal P}^{\rm 2pt}_{\alpha\beta}
 \langle N_\alpha^s(\vec x,t)\bar N_\beta^s(0)\rangle,
 \label{eq:proton_two_point}
\end{align}
with ${\cal P}^{\rm 2pt}=(1+\gamma^t)/2$. It provides the energies and overlaps used in the analysis of the three-point function
\begin{align}
 C_3(t,\tau)&=\sum_{\vec x,\vec b_0}e^{-i\vec P\cdot\vec x}
 ({\cal P}_\Gamma)_{\alpha\beta}\nonumber\\
 &\quad\times\langle N_\alpha^s(\vec x,t)
 {\cal O}_{\tilde\Gamma}(\vec b_0,\vec b,\tau)
 \bar N_\beta^s(0)\rangle,
 \label{eq:proton_three_point}
\end{align}
where $t$ and $\tau$ are the source-sink and source-insertion separations, respectively. The nonlocal isovector insertion is
\begin{align}
 {\cal O}_{\tilde\Gamma}(\vec b_0,\vec b,\tau)
 =\bar u(\vec b_0+\vec b,\tau)\tilde\Gamma u(\vec b_0,\tau)
 -(u\to d).
 \label{eq:insertion}
\end{align}
The quark separation $\vec b$ has longitudinal component $b_z$ and transverse component $\vec b_T$; the projector ${\cal P}_\Gamma$ is chosen as in \cref{eq:projectors}. The sum over $\vec b_0$ projects zero momentum transfer. The midpoint convention in \cref{eq:bare_beam} is obtained by translating the bilinear in \cref{eq:insertion}. Inserting complete sets of states into these correlators gives the spectral forms used for the ground-state extraction in \cref{sec:proton}.

The quasi-TMD calculation uses $n_z=7$, corresponding to $P_z=1.62~{\rm GeV}$. The unpolarized and helicity correlators are taken from Ref.~\cite{Bollweg:2025ecn}, while the transversity correlators are computed in this work using the same ensemble, hadron momentum, and source construction. The three channels can consequently be analyzed using common renormalization and matching prescriptions. The proton measurements use 81 gauge configurations. All-mode averaging~\cite{Shintani:2014vja} combines exact solves with tolerance $10^{-8}$ and sloppy solves with tolerance $10^{-4}$; their numbers per configuration and the source-sink separations are given in \cref{tab:statistics}. The range of separations allows us to investigate excited-state contributions as described in \cref{sec:proton}.

\subsection{Correlation Functions for Pion Quasi-TMD Wave Function Calculations}

The pion quasi-TMDWF requires a vacuum-to-pion matrix element.
For a charged pion, we use a smeared interpolating field $\pi_s(\vec x,t)=\bar d_s(\vec x,t)\gamma^5u_s(\vec x,t)$ and its momentum projection $\pi_s(\vec P,t)=\sum_{\vec x}e^{-i\vec P\cdot\vec x}\pi_s(\vec x,t)$. The corresponding nonlocal Coulomb-gauge bilinear, projected onto the same momentum, is
\begin{align}
 &O_{\gamma^t\gamma^5}^{\rm CG}(\vec P,\vec b,t)
 =\sum_{\vec y}e^{-i\vec P\cdot\vec y}\nonumber\\
 &\quad\times\left.\bar d(\vec y+\vec b/2,t)\gamma^t\gamma^5
 u(\vec y-\vec b/2,t)\right|_{\nabla\cdot\vec A=0},
 \label{eq:pion_nonlocal_operator}
\end{align}
where $\vec b=(\vec b_T,b_z)$ is the quark separation and $\vec y$ is the bilinear midpoint. The sum runs over the allowed bilinear positions on the lattice. The phase and local axial normalization in \cref{eq:pion_wf} are applied when constructing the quasi-TMDWF amplitude from the extracted matrix element.

We calculate the correlator with a smeared pion source and the nonlocal bilinear at the sink, together with a pion-pion two-point function:
\begin{align}
 C_\varphi(t)&=\langle O_{\gamma^t\gamma^5}^{\rm CG}(\vec P,\vec b,t)
                     \pi_s^\dagger(\vec P,0)\rangle,\nonumber\\
 C_{\pi\pi}(t)&=\langle\pi_s(\vec P,t)
                     \pi_s^\dagger(\vec P,0)\rangle.
 \label{eq:pion_correlators}
\end{align}
The quark separation and momentum arguments are suppressed on the left-hand sides. The pion-pion correlator determines the energies and source overlaps used in the fit, while the ground-state amplitude of $C_\varphi$ gives the vacuum-to-pion matrix element of \cref{eq:pion_nonlocal_operator}. Together they determine the bare amplitude in \cref{eq:pion_wf}. The extraction and the phase convention used in averaging opposite longitudinal separations are discussed in \cref{sec:cs}.

The wave-function calculation uses pion momenta $n_z=0,5,6,7,8$ on 63 gauge configurations. The nonzero momenta correspond to $P_z=1.16,1.39,1.62,1.85~{\rm GeV}$. The rest-frame matrix element supplies the denominator of the R scheme, while the boosted matrix elements enter the CS-kernel and soft-function analyses. The numbers of exact and sloppy solves are listed in \cref{tab:statistics}.

\subsection{Correlation Functions for Pion Form Factor Calculations}

The form factor in \cref{eq:pion_formfactor} requires a pion-to-pion matrix element with two spatially separated currents. Following the wall-source strategy of Refs.~\cite{LatticeParton:2020uhz,Li:2021wvl,Bollweg:2025iol}, we construct pion interpolators on Coulomb-gauge-fixed time slices. Unlike the localized smeared interpolators used for the quasi-TMDWF, the wall construction sums the quark and antiquark fields over spatial positions independently. For a charged pion, we write the momentum-projected interpolator as
\begin{align}
 \pi_w(\vec P,t)&=\sum_{\vec x,\vec y}W_{\vec P}(\vec x,\vec y)
 \bar d(\vec x,t)\Gamma_-u(\vec y,t),\nonumber\\
 \Gamma_-&=\gamma^z\gamma^5-\gamma^x\gamma^5.
 \label{eq:pion_wall_operator}
\end{align}
Here $W_{\vec P}$ denotes the momentum phases and normalization of the wall construction. Its translation property projects the total pion momentum $\vec P$; we leave the distribution of momentum phases between the quark fields implicit. The choice of the longitudinal axial structure and its transverse combination is motivated by the kinematically enhanced interpolators studied in Ref.~\cite{Zhang:2025hyo}. The same $\Gamma_-$ structure is used at the source and sink of the form-factor correlator, with the source operator Hermitian conjugated.

The two currents are inserted at a common Euclidean time $\tau$, with transverse separation $\vec b_T$. For the flavor-diagonal currents in \cref{eq:pion_formfactor}, their product at a spatial origin $\vec r$ is
\begin{align}
 {\cal J}_{\Gamma\Gamma'}(\vec r,\vec b_T,\tau)
 &=J_\Gamma(\vec r+\vec b_T,\tau)
   J_{\Gamma'}(\vec r,\tau),\nonumber\\
 J_\Gamma(\vec x,\tau)&=\bar q(\vec x,\tau)\Gamma q(\vec x,\tau),
 \label{eq:ff_current_product}
\end{align}
with the flavor labels of the two currents suppressed. We use the vector and axial structures specified below \cref{eq:pion_formfactor}. The origin and spatial sums are fixed consistently with the momentum projection; the relative current separation remains purely transverse.

We choose the initial and final pion momenta to be $\vec P$ and $-\vec P$, respectively. With $t$ the source-sink separation, the three-point function and its axial two-point normalization are
\begin{align}
 C_F(t,\tau)&=\langle\pi_w(-\vec P,t)
 {\cal J}_{\Gamma\Gamma'}(\vec0,\vec b_T,\tau)
 \pi_w^\dagger(\vec P,0)\rangle,\nonumber\\
 C_A(t)&=\langle A_{zx}(\vec P,t)
 \pi_w^\dagger(\vec P,0)\rangle,
 \label{eq:pion_ff_correlators}
\end{align}
where the local axial insertion is projected onto the same momentum as the wall source,
\begin{align}
 A_{zx}(\vec P,t)&=\sum_{\vec x}e^{-i\vec P\cdot\vec x}
 \bar d(\vec x,t)\Gamma_+u(\vec x,t),\nonumber\\
 \Gamma_+&=\gamma^z\gamma^5+\gamma^x\gamma^5.
 \label{eq:ff_axial_operator}
\end{align}
Thus, the local axial sink in $C_A$ uses $\Gamma_+$, whereas the wall source uses $\Gamma_-$. The momentum projections and spatial sums in \cref{eq:pion_ff_correlators} follow the wall-source normalization of the calculation.

We calculate the form-factor correlators at $n_z=6,8$, corresponding to $P_z=1.39,1.85~{\rm GeV}$, on 72 gauge configurations. The source-sink separations and numbers of exact and sloppy solves are given in \cref{tab:statistics}. These form factors provide, together with the pion quasi-TMDWFs, the nonperturbative input for the soft-function extraction.

In the ground-state limit, $C_F$ contains the desired two-current pion matrix element multiplied by the source and sink overlaps. The axial correlator $C_A$ supplies the corresponding local matrix element and overlap normalization; the ratio formed from $C_F$ and $C_A$ therefore isolates the form factor up to its kinematic and wall-volume normalization. Its spectral decomposition, the finite-time fit, and the current renormalization are described in \cref{sec:soft}.

\section{Proton Quasi-TMD Beam Functions}
\label{sec:proton}

\subsection{Ground-State Matrix Elements}

The two- and three-point functions defined in \cref{sec:lattice} contain the desired proton matrix element together with contributions from excited states. Inserting complete sets of states makes their dependence on the source-sink separation $t$ and insertion time $\tau$ explicit. With overlap amplitudes $z_n$ and energies $E_n$, the spectral representations take the form
\begin{align}
 C_2(t)&=\sum_n\frac{|z_n|^2}{2E_n}
 \left[e^{-E_nt}+e^{-E_n(L_t-t)}\right],\nonumber\\
 C_3(t,\tau)&=\sum_{n,m}\frac{z_n^*O_{nm}z_m}{4E_nE_m}
 e^{-E_n(t-\tau)}e^{-E_m\tau}.
 \label{eq:proton_spectral}
\end{align}
The diagonal ground-state contribution $O_{00}$ gives the desired matrix element. Equivalently, the ratio $R(t,\tau)=C_3(t,\tau)/C_2(t)$ approaches the bare matrix element of \cref{eq:bare_beam} as the source-operator and operator-sink separations become large. 

Following Ref.~\cite{Bollweg:2025ecn}, we use three different determinations with different sensitivity to excited states. The one-state plateau fit uses $t/a=6,8,10$ and omits up to three insertion times near each end, where excited-state contributions are most pronounced. The two-state fit retains the ground and first excited states in the spectral description and jointly analyzes $t/a=4,6,8,10$ over $\tau\in[2a,t-2a]$. Its ground-state energy is constrained by the dispersion relation, and the two-point analysis supplies priors for the overlaps and first excited-state energy.

The third determination sums the ratio over the insertion time at each source-sink separation, using the same separations and insertion window as the two-state fit. Its large-$t$ behavior is
\begin{align}
 a\sum_{\tau=2a}^{t-2a}R(t,\tau)
 =A+t\,\tilde h^0_{\tilde\Gamma}
 +{\cal O}\!\left(t e^{-\Delta E t}\right),
 \label{eq:summation}
\end{align}
where $\Delta E$ is the energy gap to the excited state and the insertion-window offset is absorbed in $A$. The ground-state matrix element is obtained from the slope; the remaining excited-state contribution is suppressed as the source-sink separation increases.

\begin{figure*}[tbp]
 \centering
 \includegraphics[width=.3\textwidth]{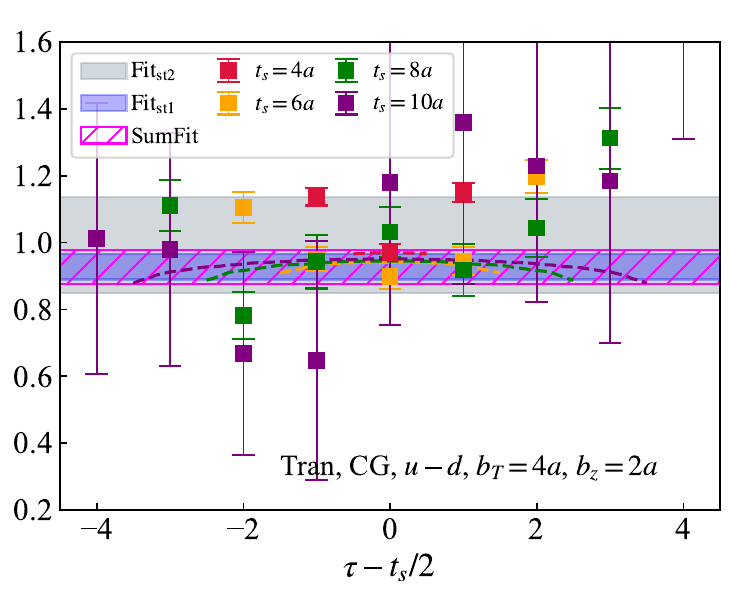}
 \includegraphics[width=.3\textwidth]{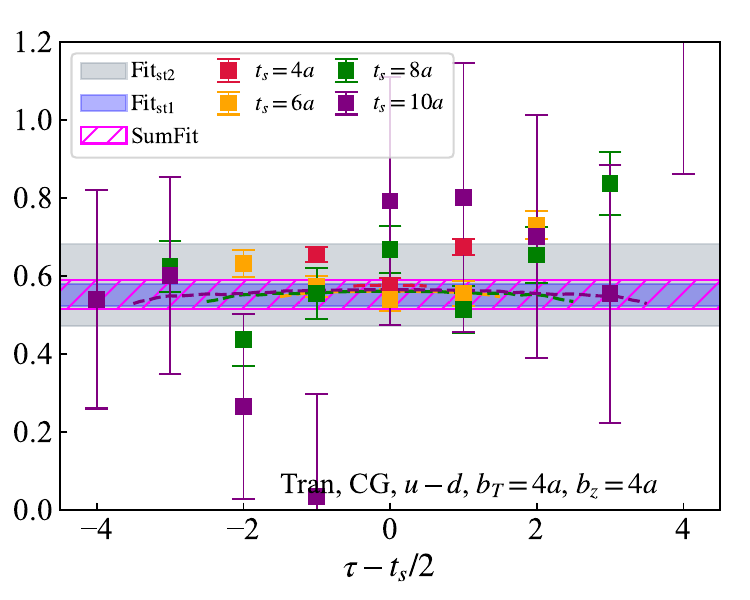}
 \includegraphics[width=.3\textwidth]{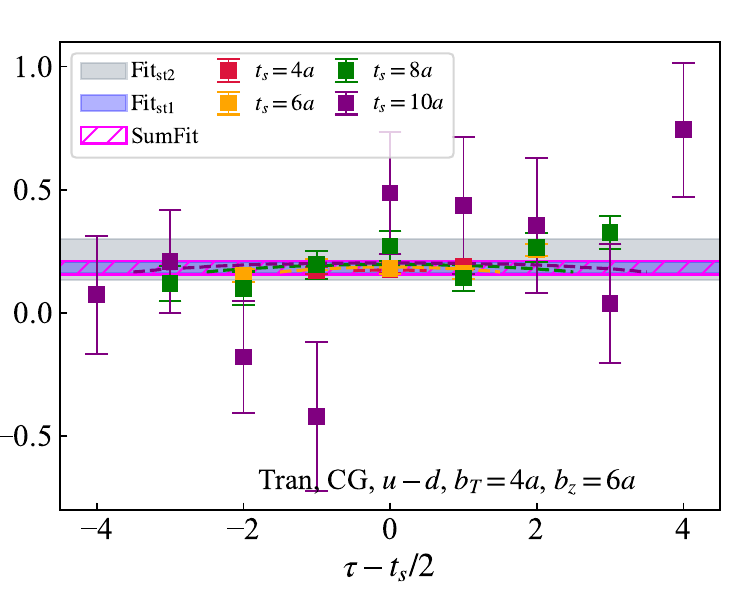}
 \includegraphics[width=.3\textwidth]{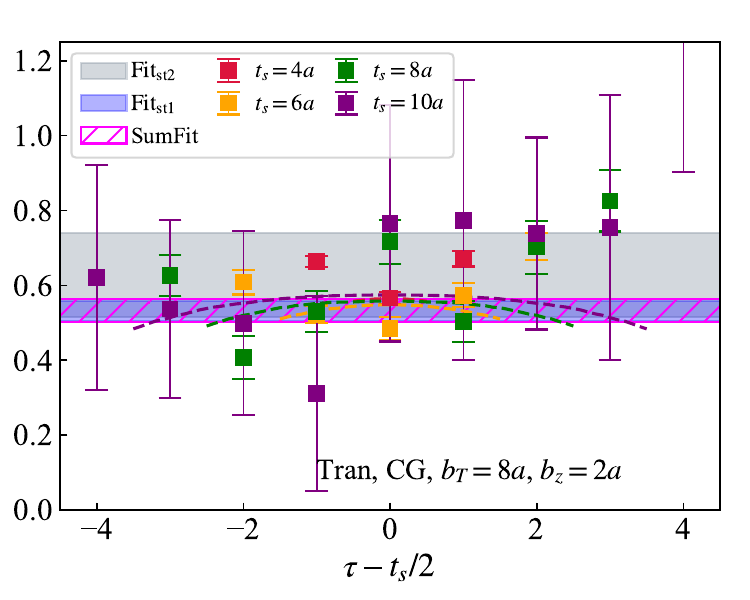}
 \includegraphics[width=.3\textwidth]{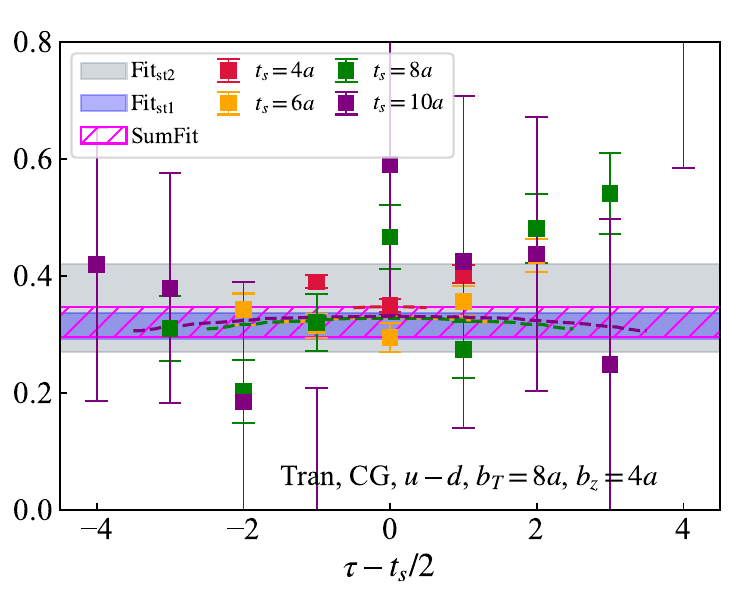}
 \includegraphics[width=.3\textwidth]{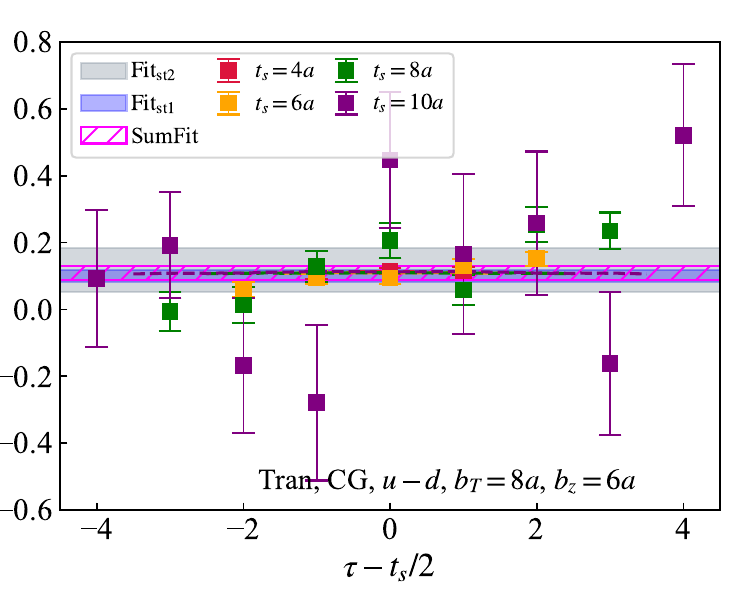}
 \caption{Transversity three-point to two-point ratios at $P_z=1.62~{\rm GeV}$. Rows correspond to $b_T=4a,8a$; columns to $b_z=2a,4a,6a$. Curves and bands compare the two-state, plateau, and summation determinations.}
 \label{fig:transversity_fits}
\end{figure*}

The fits minimize an uncorrelated $\chi^2$, while configuration-wise bootstrap resampling propagates statistical fluctuations through the extraction. In \cref{fig:transversity_fits}, we compare the three determinations for representative transversity matrix elements. The plateau, two-state, and summation results are consistent within uncertainties over the separations shown, although the precision decreases as the quark separation increases. Their agreement provides a comparison of methods with different sensitivities to excited-state contributions.

\begin{figure*}[tbp]
 \centering
 \includegraphics[width=.32\textwidth]{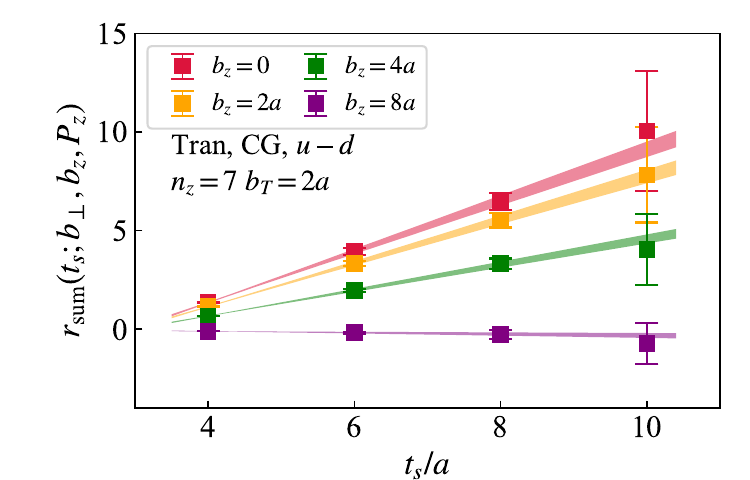}
 \includegraphics[width=.32\textwidth]{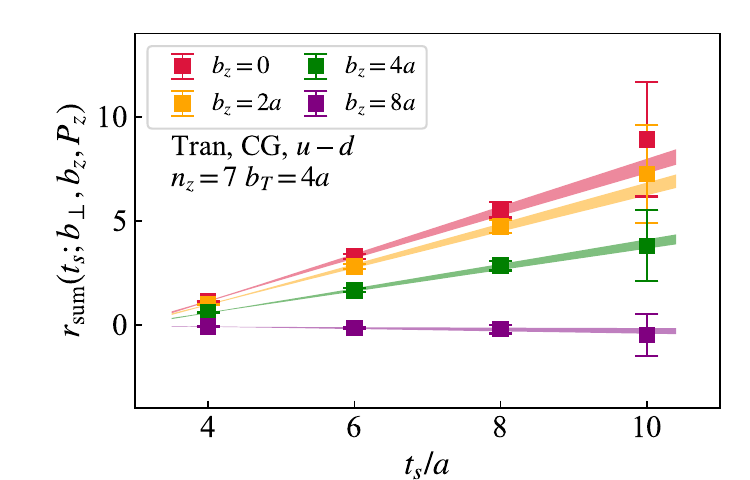}
 \includegraphics[width=.32\textwidth]{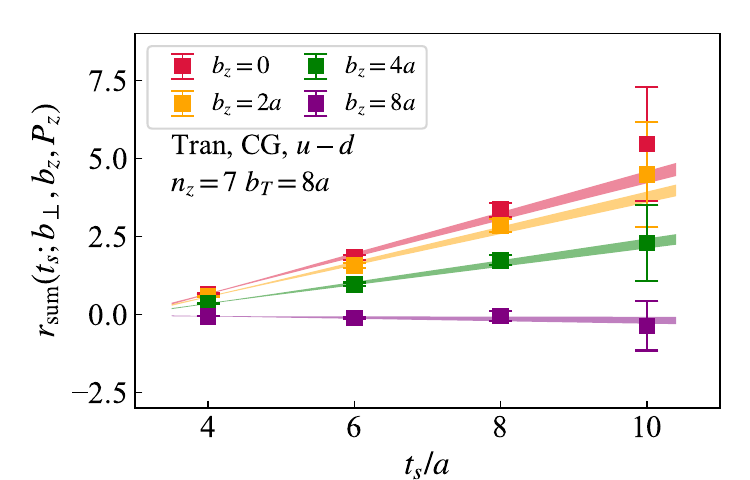}
 \caption{Summation fits for transversity at $b_T=2a,4a,8a$ (left to right) and several $b_z$. The source-sink dependence determines the ground-state matrix elements through the slopes.}
 \label{fig:summation_fits}
\end{figure*}

The summed ratios themselves are displayed in \cref{fig:summation_fits} for several longitudinal and transverse separations. Over the source-sink separations shown, they exhibit the approximately linear behavior expected from \cref{eq:summation}; the slope determines the corresponding ground-state matrix element. In the following analysis we use the summation-fit results for the proton matrix elements in all three spin channels. The plateau and two-state determinations serve as comparisons of the ground-state extraction.

\subsection{Longitudinal Extrapolation and Fourier Transform}
\label{sec:longitudinal_extrapolation}

\begin{figure*}[tbp]
 \centering
 \includegraphics[width=.32\textwidth]{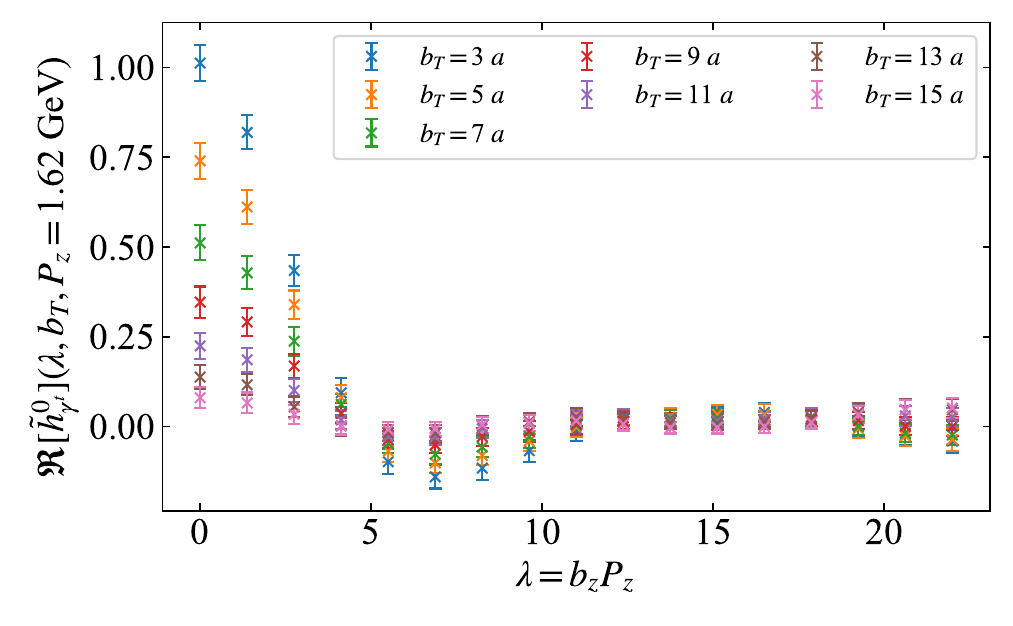}
 \includegraphics[width=.32\textwidth]{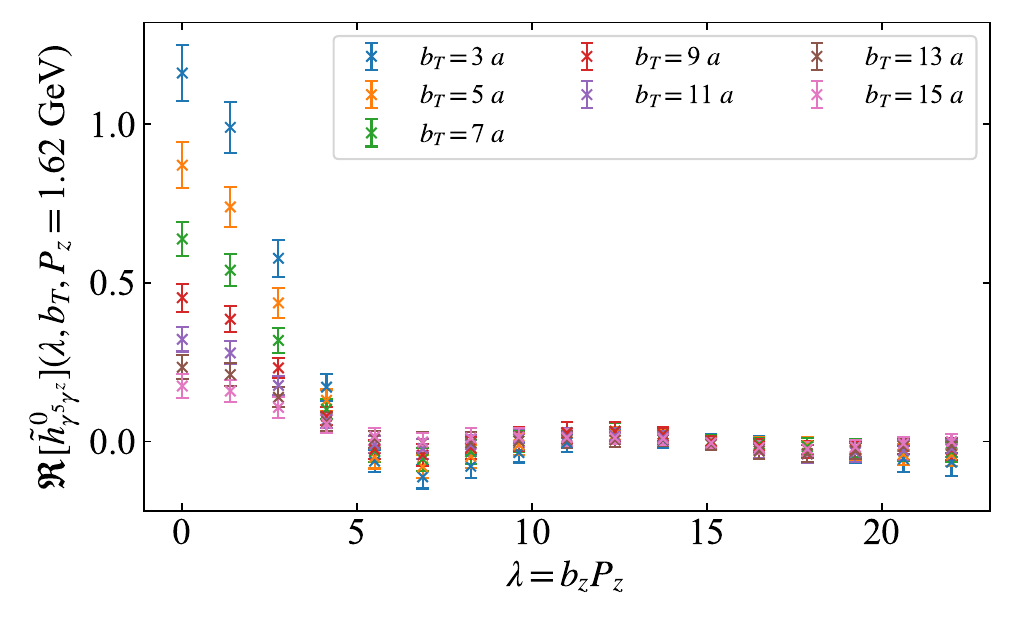}
 \includegraphics[width=.32\textwidth]{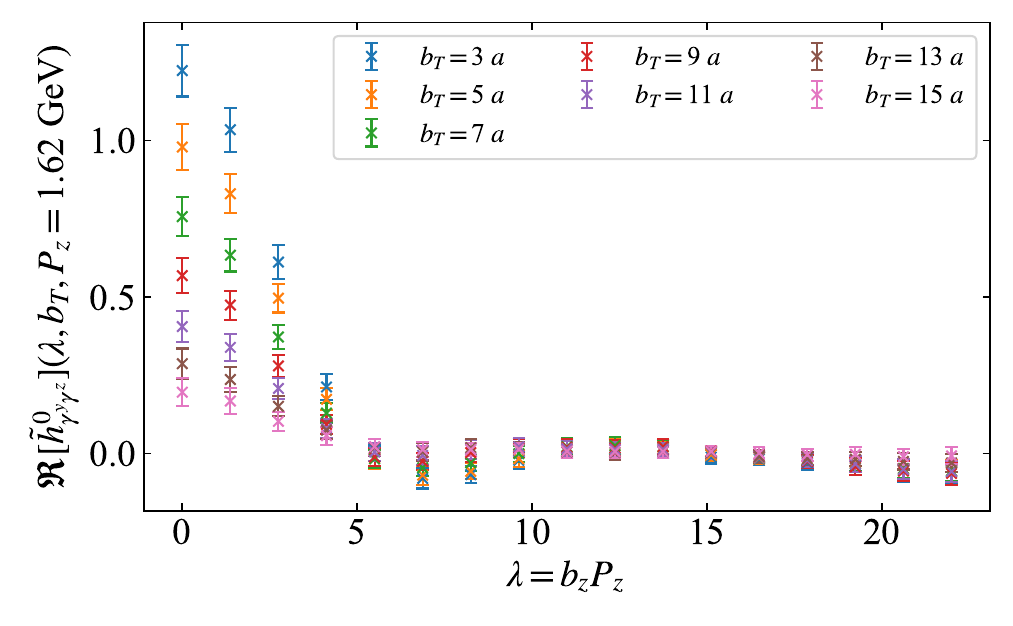}
 \includegraphics[width=.32\textwidth]{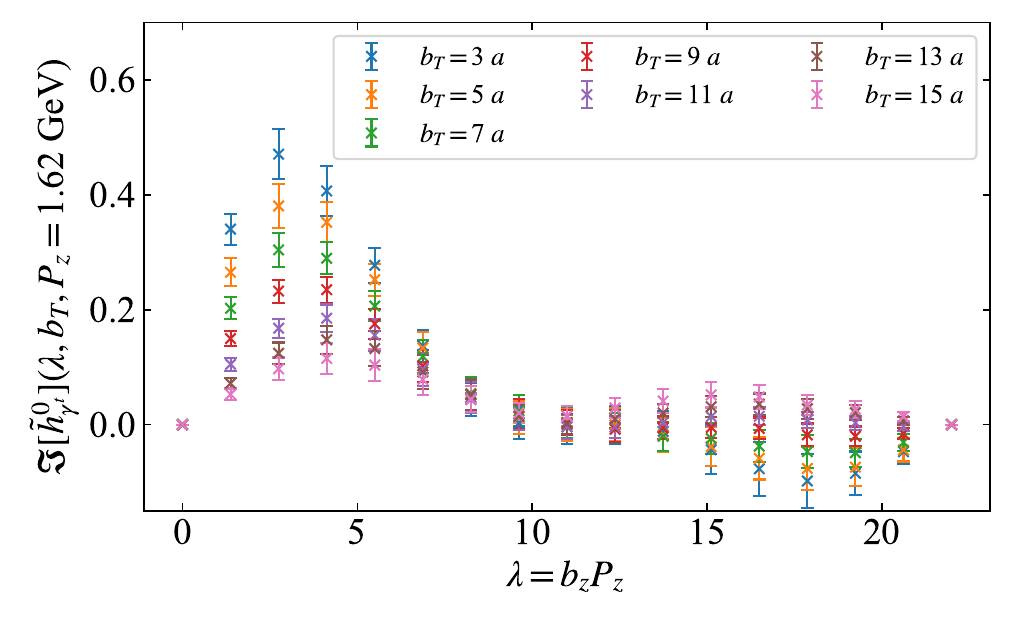}
 \includegraphics[width=.32\textwidth]{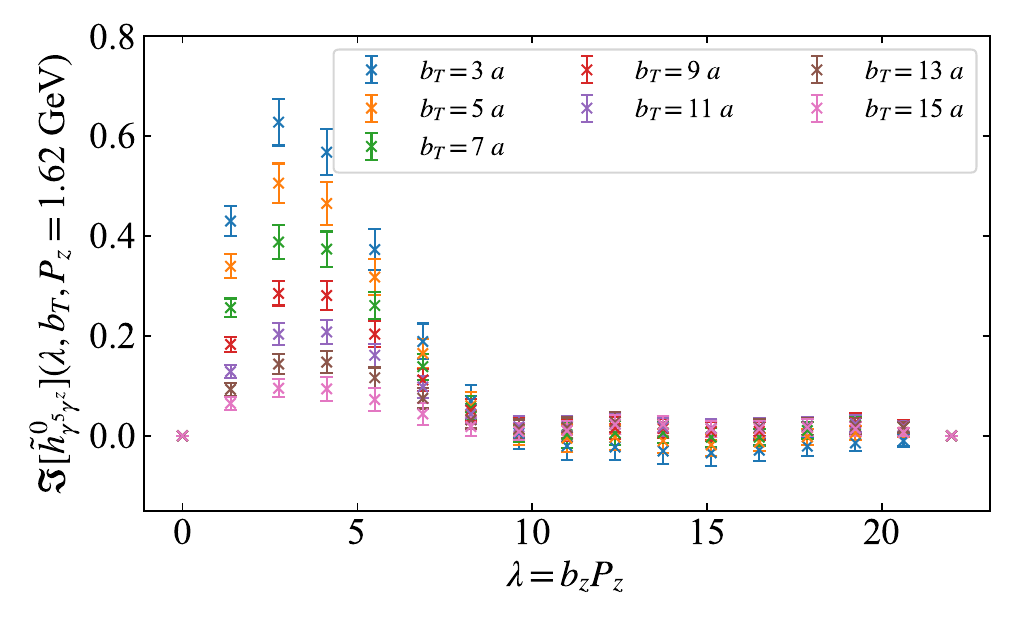}
 \includegraphics[width=.32\textwidth]{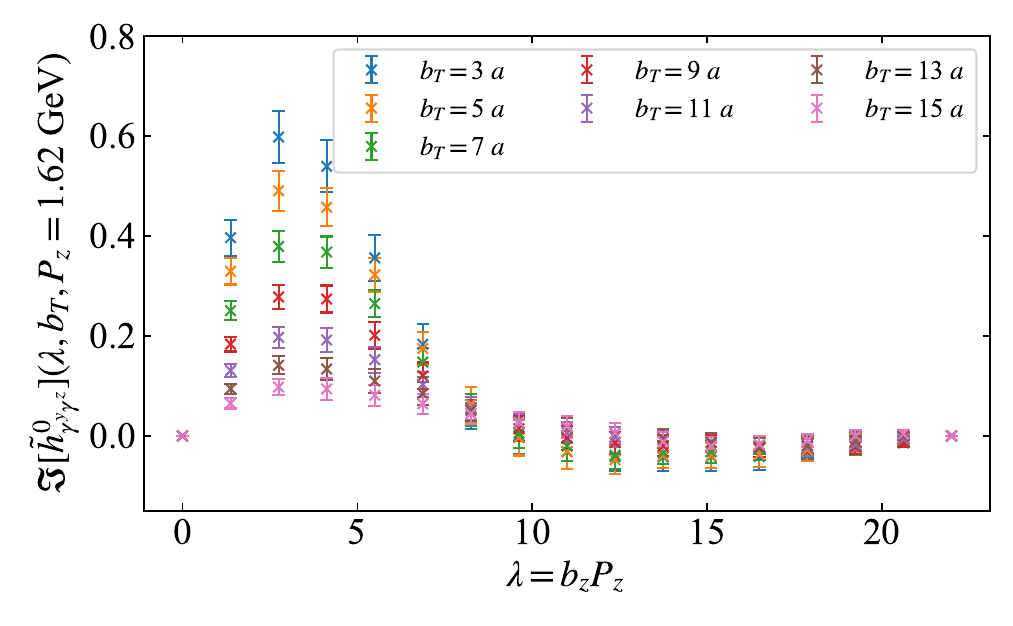}
 \caption{Bare proton matrix elements against $\lambda=b_zP_z$ for several transverse separations at $P_z=1.62~{\rm GeV}$. Columns show unpolarized, helicity, and transversity channels; rows show real and imaginary parts. Unpolarized and helicity matrix elements are from Ref.~\cite{Bollweg:2025ecn}; transversity is computed here.}
 \label{fig:bare_beams}
\end{figure*}

\cref{fig:bare_beams} shows the extracted bare matrix elements as functions of $\lambda=b_zP_z$ for several transverse separations. The unpolarized and helicity inputs are from Ref.~\cite{Bollweg:2025ecn}; the transversity matrix elements are obtained in the present calculation. The signal extends to transverse separations of order $1~{\rm fm}$ and beyond, giving access to the large-$b_T$ region. In the longitudinal direction, the real and imaginary parts decrease and become compatible with zero at sufficiently large $|b_z|$.

After applying \cref{eq:ratio_scheme}, we need the renormalized matrix element over the entire longitudinal range that enters the Fourier transform of \cref{eq:quasibeam}. Although the central values at large $|b_z|$ are compatible with zero, their statistical uncertainties remain appreciable. A sharp truncation of the measured correlator can then introduce oscillations in the uncertainty bands of the reconstructed $x$-dependence. We use a physical extrapolation of the long-distance matrix elements to reduce this effect~\cite{Chen:2025cxr,Ji:2026vir}, while retaining the measured matrix elements before the extrapolation region.

The extrapolation is guided by the long-distance behavior of spatial correlations. 
A dispersive analysis of gauge-invariant quasi-PDFs derives the following asymptotic behavior of proton matrix elements at large $b_z$ as~\cite{Ji:2026vir},
\begin{align}
 \tilde h(\lambda)=
 \left[A_2e^{i\,\mathrm{sgn}(\lambda)\phi_2}
 +\frac{A'_2}{|\lambda|}e^{i\,\mathrm{sgn}(\lambda)\phi'_2}\right]
 \frac{e^{-m|b_z|}}{|\lambda|^n}.
 \label{eq:longitudinal_tail}
\end{align}
where the exponential decay constant $m$ corresponds to the binding energy of a heavy-light meson. The constant phases $\phi_1, \phi_2$ and amplitudes $A_2, A'_2$ are real. The algebraic decay exponent $n$ depends on the dynamics and equals $0$ for the gauge-invariant Wilson line operators. In the Coulomb-gauge correlators, this exponent has not been explicitly derived, so we leave it as a free parameter. To enforce a physically sensible exponential decay and avoid solutions with an anomalously small decay rate, we impose a loose lower bound on the decay constant $m>0.1~{\rm GeV}$.
In practice, we implement this constraint through the parametrization
\begin{align}
    m=0.1~{\rm GeV}+m',\qquad m'>0.
\end{align}
The decay constant is expected to be set by a hadronic mass gap of order the heavy-light binding energy, typically several hundred MeV in the Wilson-line operators~\cite{Ji:2026vir}. Thus, the $0.1~{\rm GeV}$ lower bound is deliberately conservative and mainly serves to stabilize the fit.
The real and imaginary parts are fitted jointly. The same window and loose priors are used for the unpolarized, helicity, and transversity channels and for every transverse separation $b_T$. 
For our central results, the fit uses the data points in the region $1.34~{\rm fm}\le |b_z|\le 2.34~{\rm fm}$.
Varying the fit window and comparing the leading asymptotic and next-to-leading asymptotic forms of Ref.~\cite{Ji:2026vir} produces shifts much smaller than the statistical uncertainty in all three TMDPDFs over the kinematic range studied, so we neglect this source of systematic uncertainty.

\begin{figure*}[tbp]
 \centering
 \includegraphics[width=.32\textwidth]{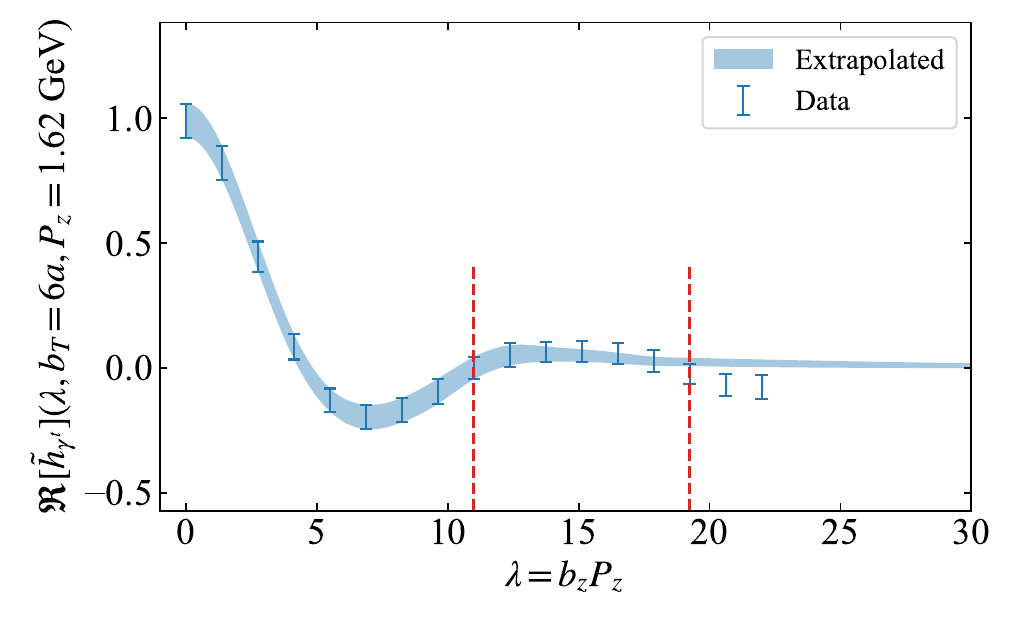}
 \includegraphics[width=.32\textwidth]{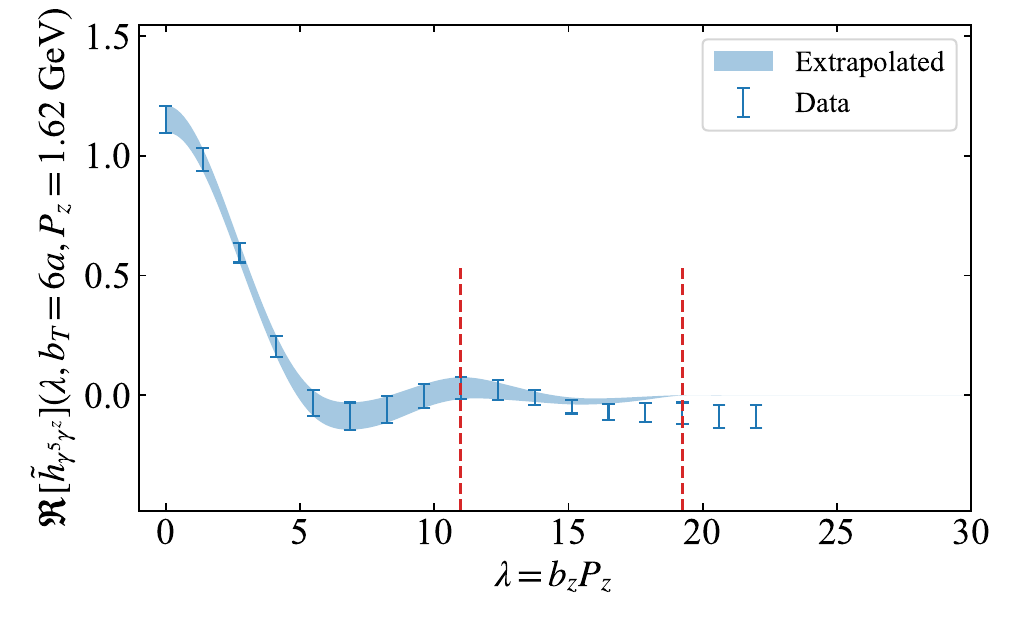}
 \includegraphics[width=.32\textwidth]{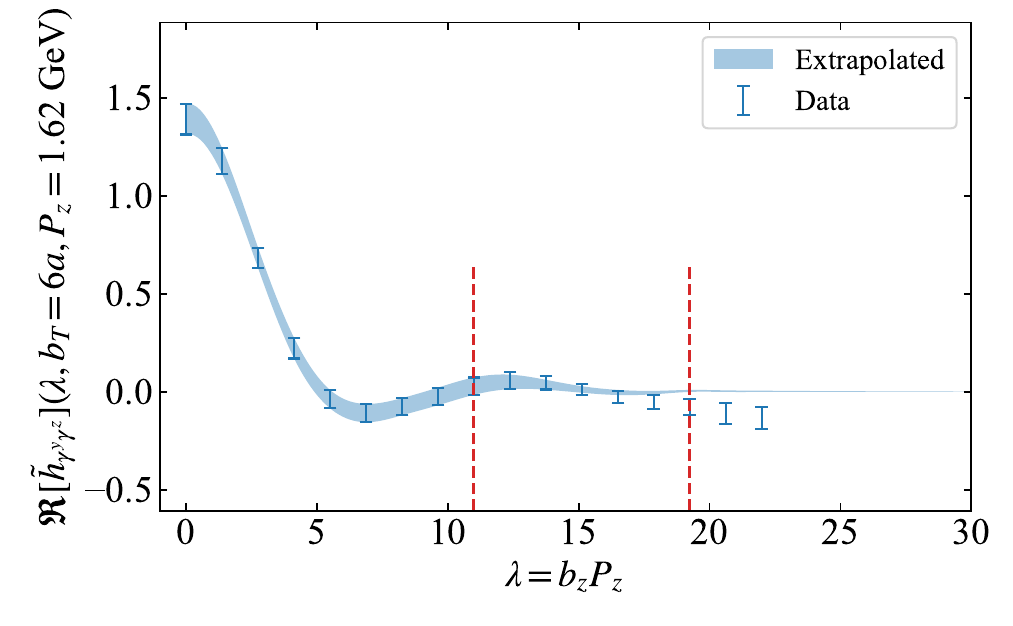}
 \includegraphics[width=.32\textwidth]{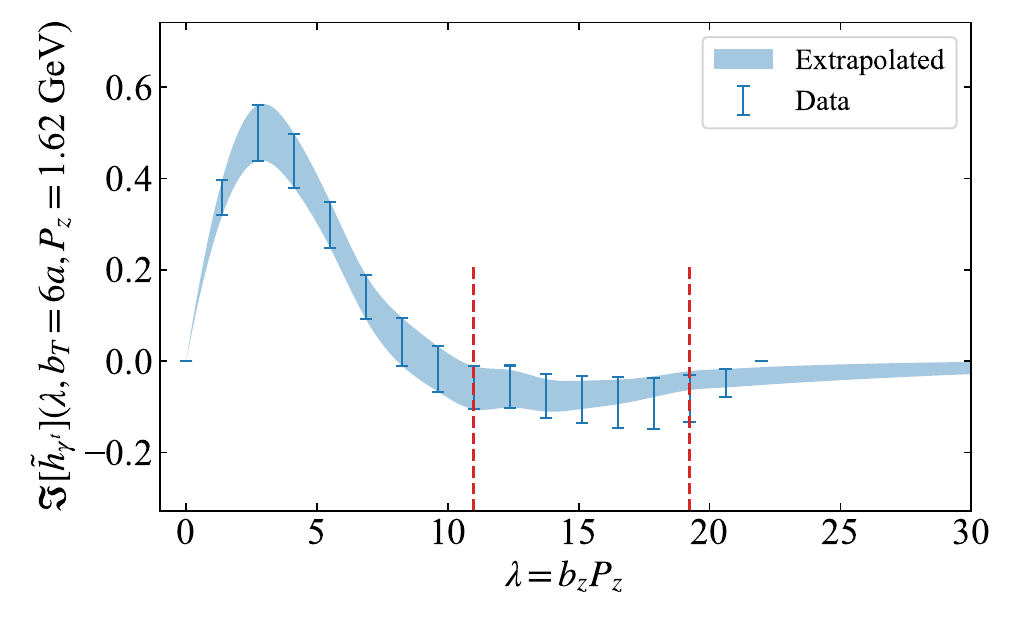}
 \includegraphics[width=.32\textwidth]{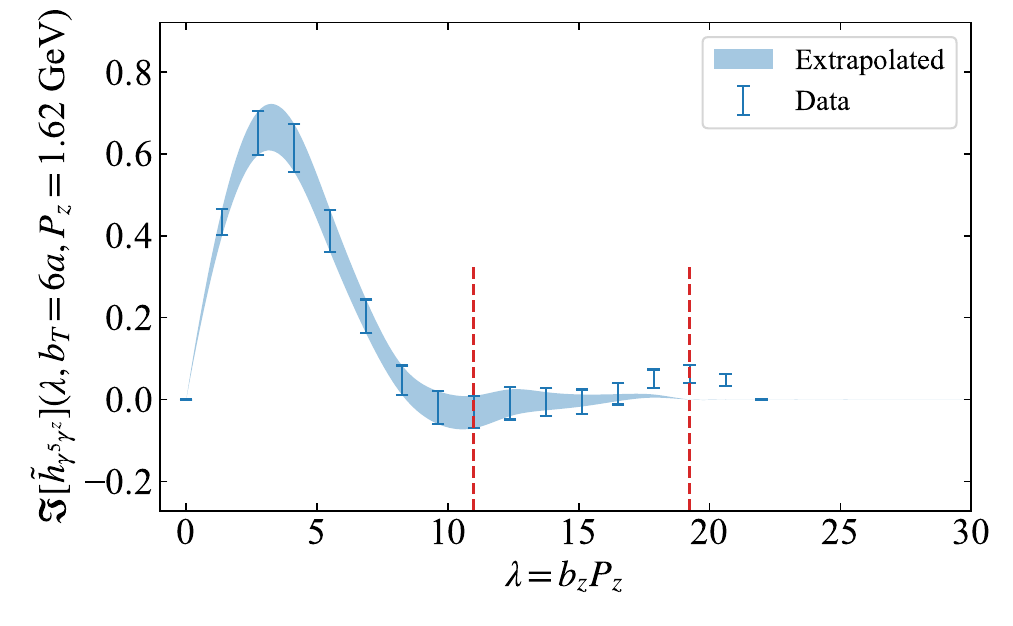}
 \includegraphics[width=.32\textwidth]{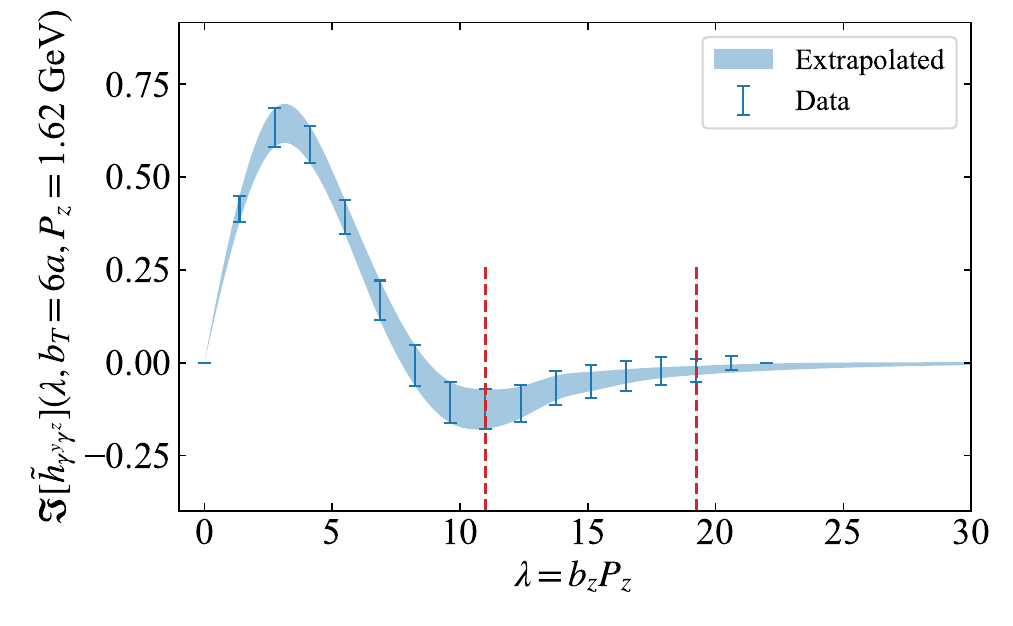}
 \caption{Renormalized proton quasi-beam function matrix elements with extrapolation at representative $b_T$ for the three channels, with real parts above and imaginary parts below. The extrapolation uses \cref{eq:longitudinal_tail}.}
 \label{fig:longitudinal_tail}
\end{figure*}

The fitted continuation is joined to the R-scheme data through $\tilde h^{\rm ext}=w\tilde h^{\rm fit}+(1-w)\tilde h^{\rm data}$, where the weight $w$ increases linearly from zero to one across the blending interval. The blending interval is the same as the fit window. The weight vanishes at $|b_z|=1.34~{\rm fm}$ and equals one at $|b_z|=2.34~{\rm fm}$, increasing linearly through the seven equally spaced separations. These endpoints are held fixed for all three channels and all $b_T$. The measured matrix element is thus used before the transition, and the fit supplies the continuation beyond it. The procedure is applied at each transverse separation before the longitudinal Fourier transform. \cref{fig:longitudinal_tail} shows representative examples for the three channels, including the real and imaginary parts.

\begin{figure*}[tbp]
 \centering
 \includegraphics[width=.32\textwidth]{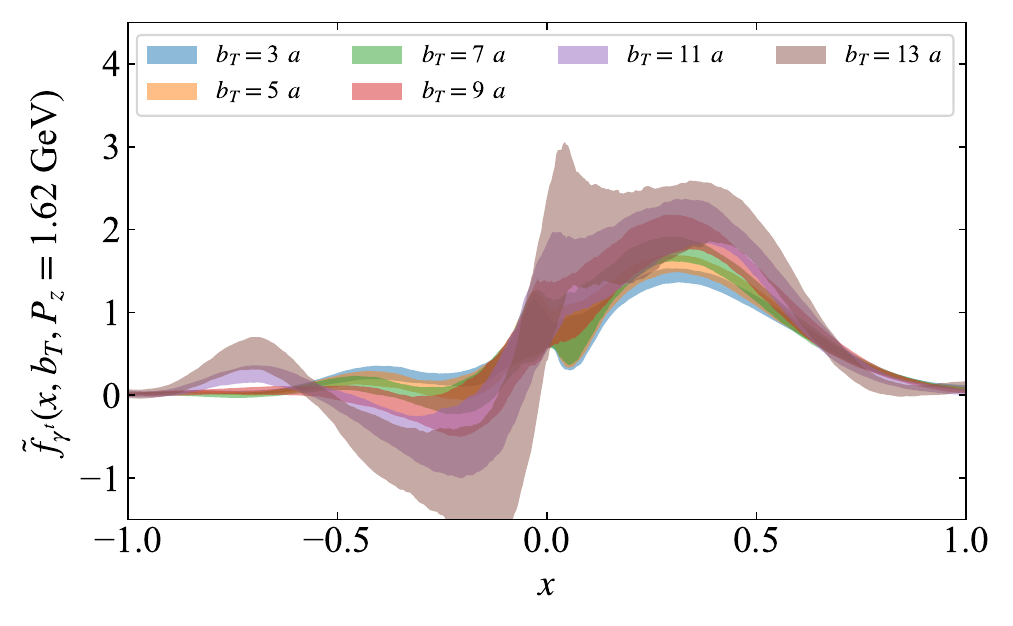}
 \includegraphics[width=.32\textwidth]{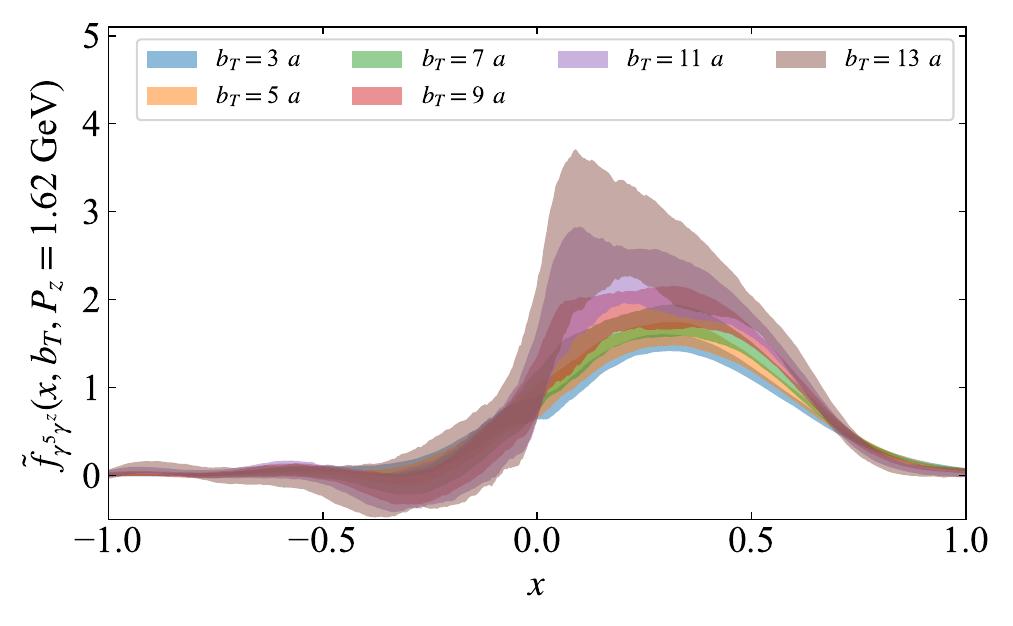}
 \includegraphics[width=.32\textwidth]{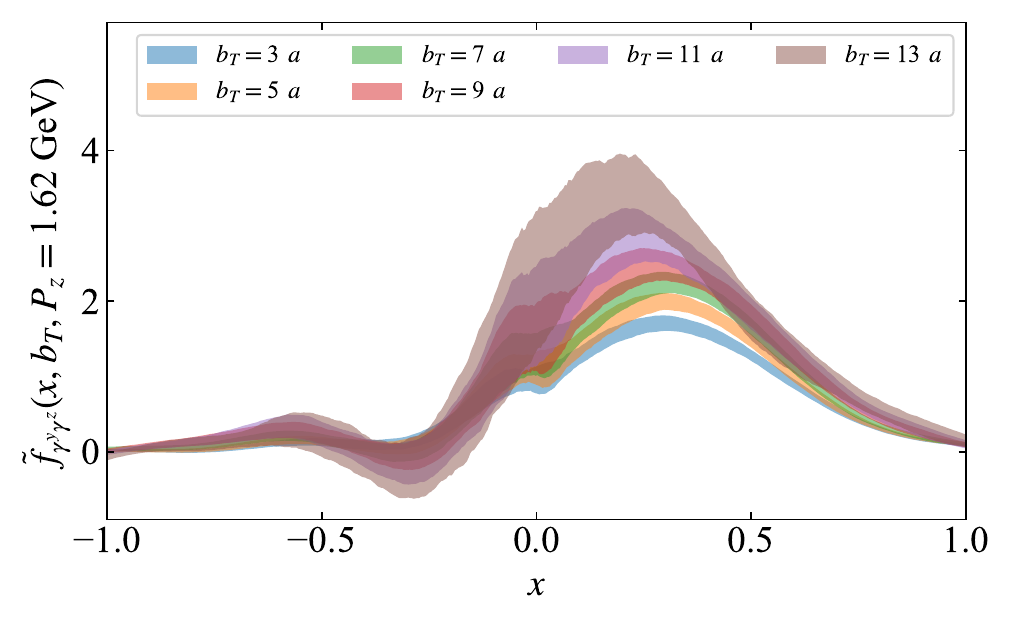}
 \caption{R-scheme proton quasi-beam functions versus $x$ at $P_z=1.62~{\rm GeV}$ for several $b_T$. Reading order is unpolarized, helicity, and transversity distributions.}
 \label{fig:quasibeams_x}
\end{figure*}

The longitudinal Fourier transform of the extrapolated matrix elements gives the quasi-beam functions in \cref{fig:quasibeams_x}, shown as functions of $x$ at several transverse separations. In the chosen R scheme, the quasi-beam functions vary comparatively slowly with $b_T$ due to the cancellation of $b_T$-dependence in the ratio. By contrast, the intrinsic soft function extracted below in \cref{sec:soft} decreases approximately exponentially over its fitted range. The soft factor $\sqrt{S_I^{\rm R}}$ therefore supplies the principal exponential transverse attenuation in the combination $\sqrt{S_I^{\rm R}}\,\tilde f_{\tilde\Gamma}^{\rm R}$. This separation of transverse dependence between the quasi-beam and soft factors reflects the choice of intermediate scheme.

\section{Collins-Soper Kernel from Pion Quasi-TMD Wave Functions}
\label{sec:cs}

\subsection{Pion Quasi-TMD Wave Functions}

The pion matrix elements entering \cref{eq:pion_wf} are extracted from the nonlocal two-point correlator in \cref{eq:pion_correlators}. Its spectral representation is
\begin{align}
 C_\varphi(t)&=\sum_n\frac{z_n}{2E_n}
 \langle\Omega|O_{\gamma^t\gamma^5}^{\rm CG}|n\rangle\nonumber\\
 &\quad\times\left[e^{-E_nt}+e^{-E_n(L_t-t)}\right],
 \label{eq:pion_spectral}
\end{align}
where $z_n$ is the source overlap with the state $|n\rangle$ of energy $E_n$, and the two exponentials describe forward and backward propagation in the temporal extent $L_t$. The ground-state contribution determines the vacuum-to-pion matrix element in \cref{eq:pion_wf}; excited-state contributions are separated using its Euclidean-time dependence, following Ref.~\cite{Bollweg:2024zet}. The boosted pion momenta $n_z=5,6,7,8$ correspond to $P_z=1.16,1.39,1.62,1.85~{\rm GeV}$. A zero-momentum pion matrix element supplies the common denominator.

To extract the ground-state matrix elements, we form the ratio of the nonlocal pion correlator to the pion-pion two-point function at the same momentum, taking advantage of their statistical correlations as in Ref.~\cite{Bollweg:2024zet}. For nonzero longitudinal separation, the correlators at $+b_z$ and $-b_z$ are averaged after the phase convention in \cref{eq:pion_wf} is applied. We also average over the two transverse directions to improve the statistical precision.

\begin{figure*}[tbp]
 \centering
 \includegraphics[width=.32\textwidth]{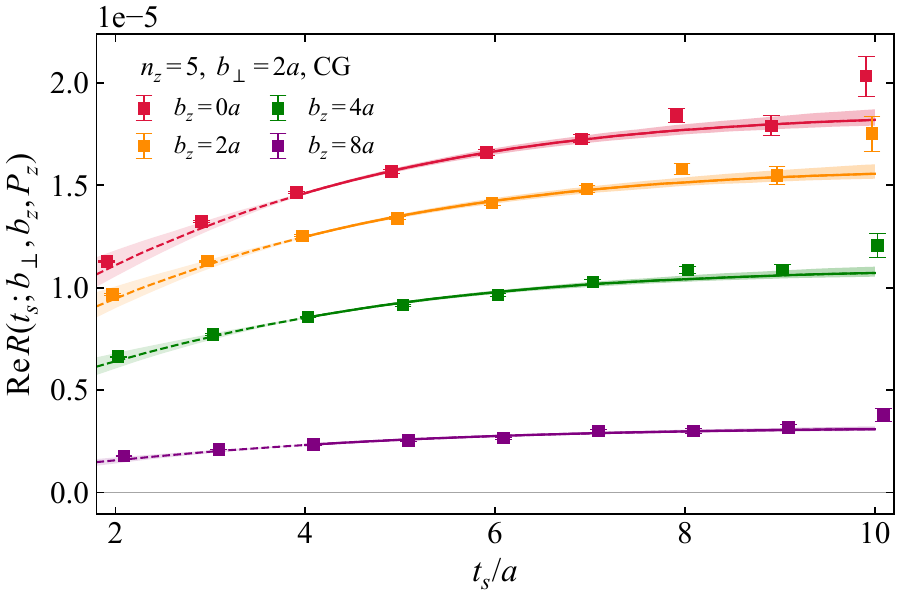}
 \includegraphics[width=.32\textwidth]{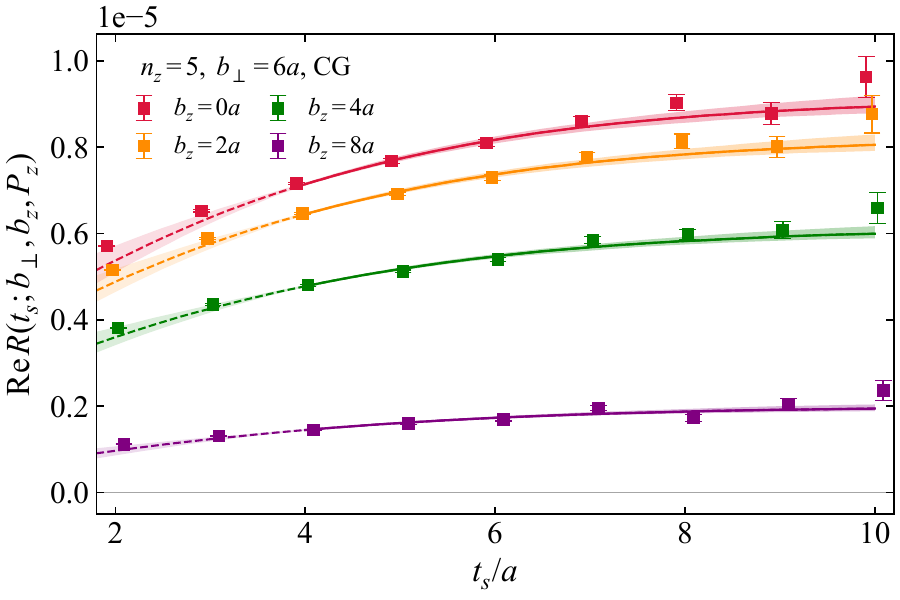}
 \includegraphics[width=.32\textwidth]{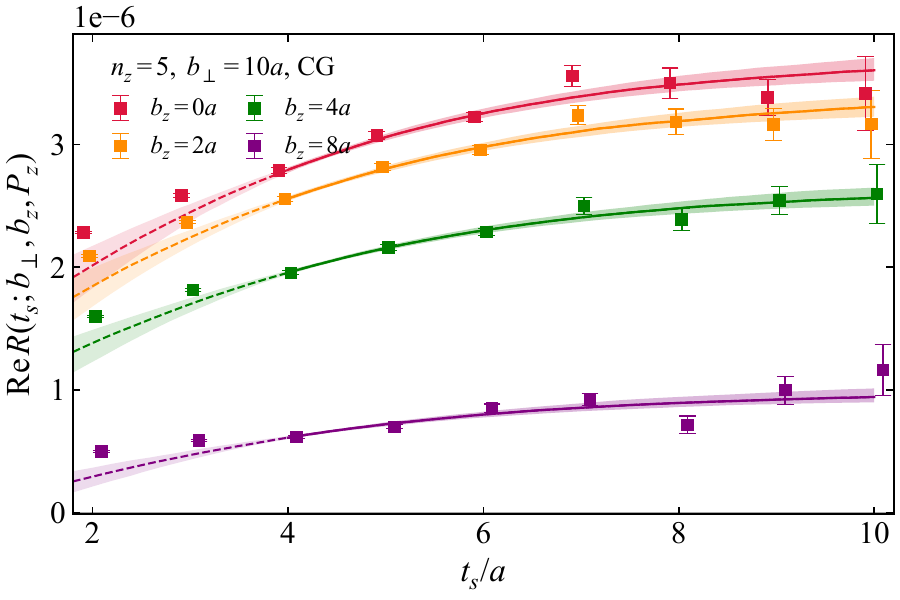}\\
 \includegraphics[width=.32\textwidth]{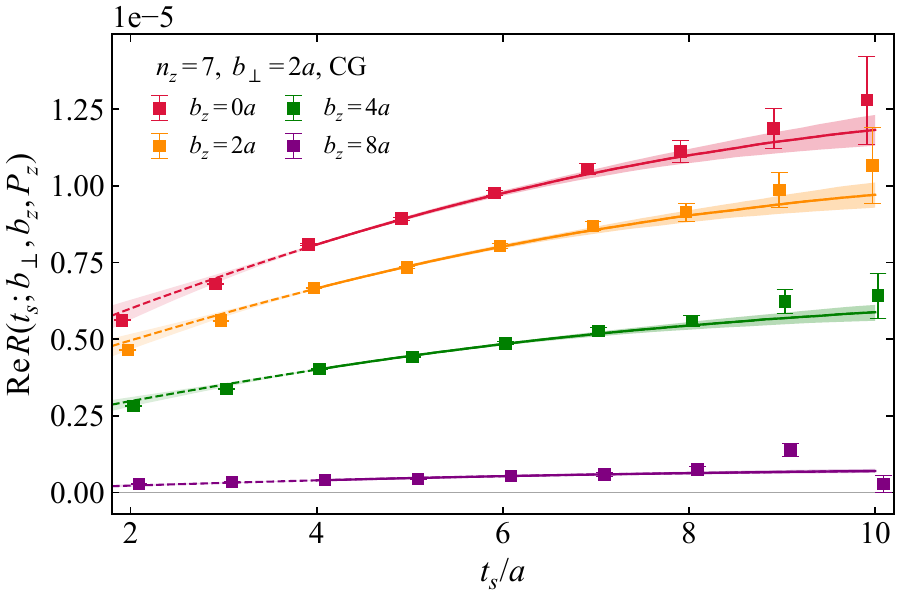}
 \includegraphics[width=.32\textwidth]{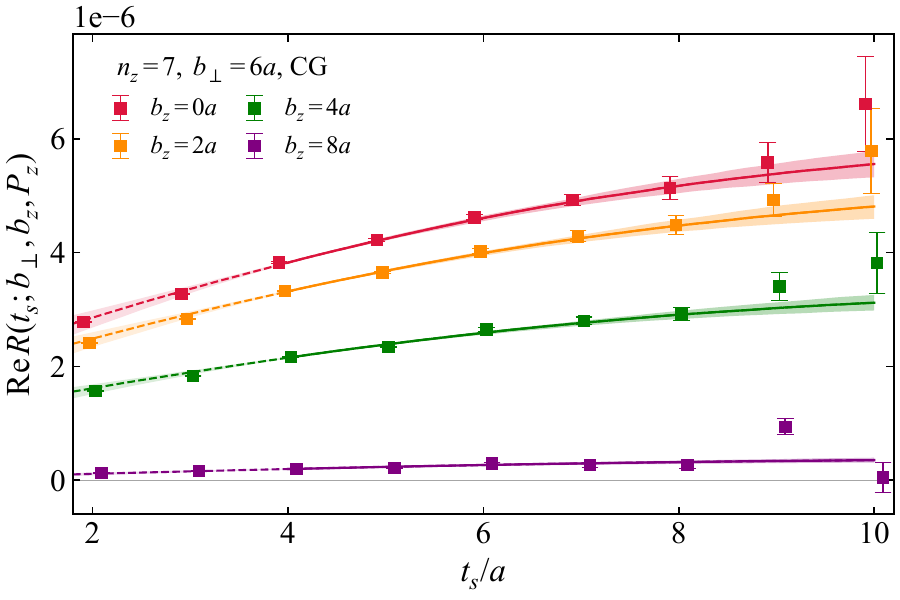}
 \includegraphics[width=.32\textwidth]{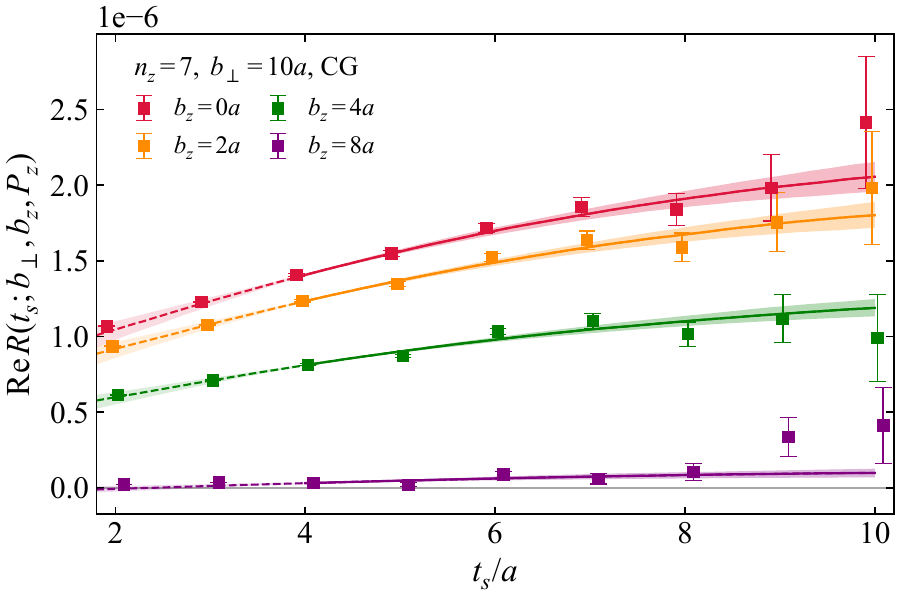}
 \caption{Real parts of the ratios of nonlocal pion correlators to pion-pion two-point functions, shown as functions of the source-sink separation $t_s$. The upper and lower rows correspond to $n_z=5$ and $7$, respectively; from left to right, $b_T/a=2,6,10$. The symbols show results for $b_z/a=0,2,4,8$, and the bands represent two-state fits. Solid curves indicate the fit interval $4\leq t_s/a\leq10$; dashed curves show the continuation outside that interval.}
 \label{fig:pion_ratio_fits}
\end{figure*}

The ratio is fitted using a two-state spectral description. The energies and overlap amplitudes are obtained from the pion-pion two-point analysis and propagated to the ratio fit through bootstrap samples; the nonlocal matrix elements are then determined from the ratio. The fits use $t/a=4$--$12$ at $n_z=0$ and $t/a=4$--$10$ at $n_z=5,6,7,8$. \cref{fig:pion_ratio_fits} shows representative ratios and fits at two pion momenta and three transverse separations.

\begin{figure*}[tbp]
 \centering
 \includegraphics[width=.48\textwidth]{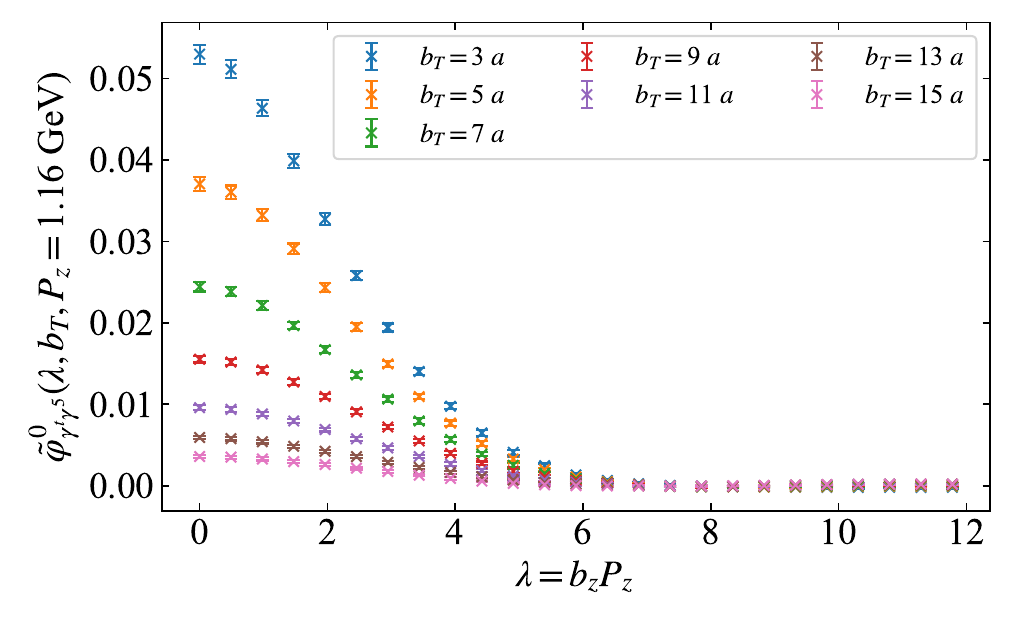}
 \includegraphics[width=.48\textwidth]{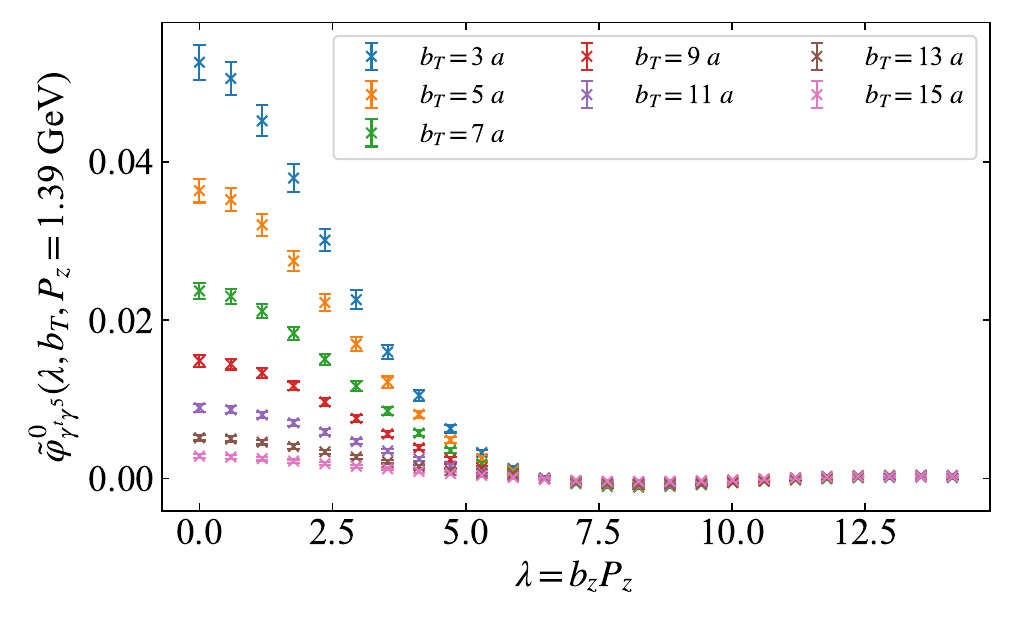}
 \includegraphics[width=.48\textwidth]{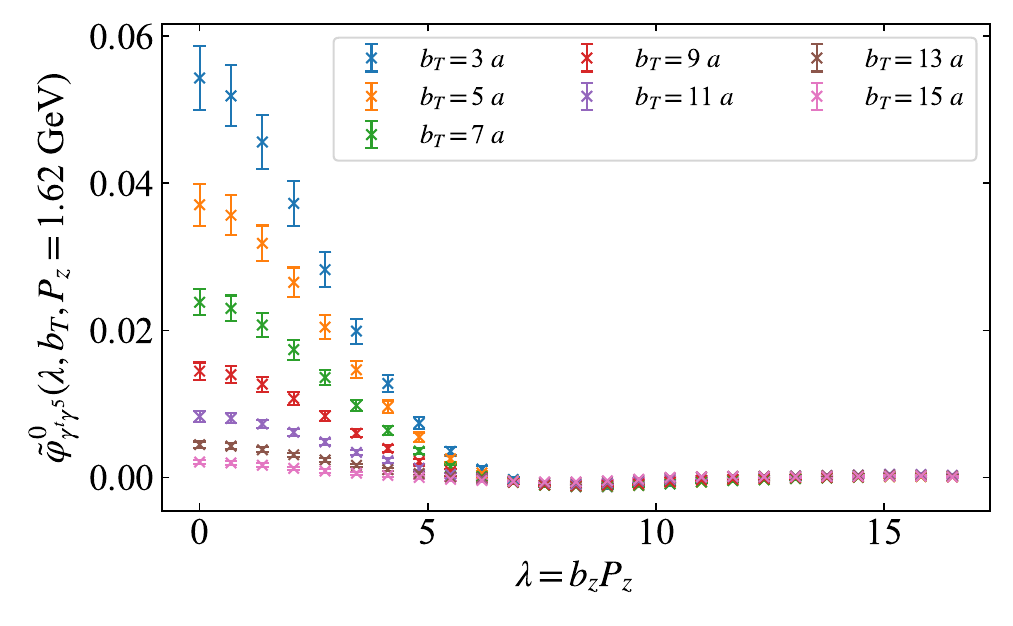}
 \includegraphics[width=.48\textwidth]{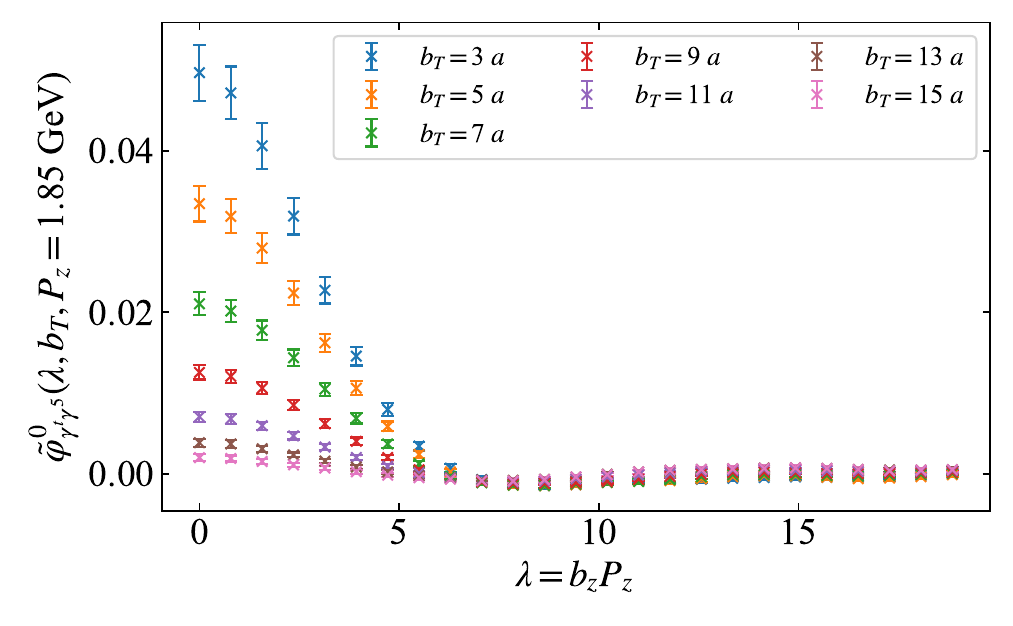}
 \caption{Bare pion quasi-TMDWFs versus $\lambda=b_zP_z$ at momenta $1.16,1.39,1.62,1.85~{\rm GeV}$ (reading order), for several transverse separations.}
 \label{fig:pion_bare}
\end{figure*}

The resulting bare matrix elements are shown in \cref{fig:pion_bare} as functions of $\lambda=b_zP_z$ at the four nonzero pion momenta. Their magnitudes decrease with increasing transverse separation, and the longitudinal dependence brings the amplitudes toward zero at large $|\lambda|$. The resolved dependence on both separations provides the coordinate-space input for the wave-function analysis.

To renormalize the pion amplitudes, we divide each boosted matrix element by the zero-momentum pion matrix element at the same transverse separation, as defined in \cref{eq:pion_ratio}. The denominator removes the separation-independent ultraviolet factor and defines the same intermediate scheme used for the proton quasi-beam functions. Unlike the proton ratio in \cref{eq:ratio_scheme}, the pion wave-function ratio does not contain an additional local proton matrix-element normalization.

\begin{figure*}[tbp]
 \centering
 \includegraphics[width=.48\textwidth]{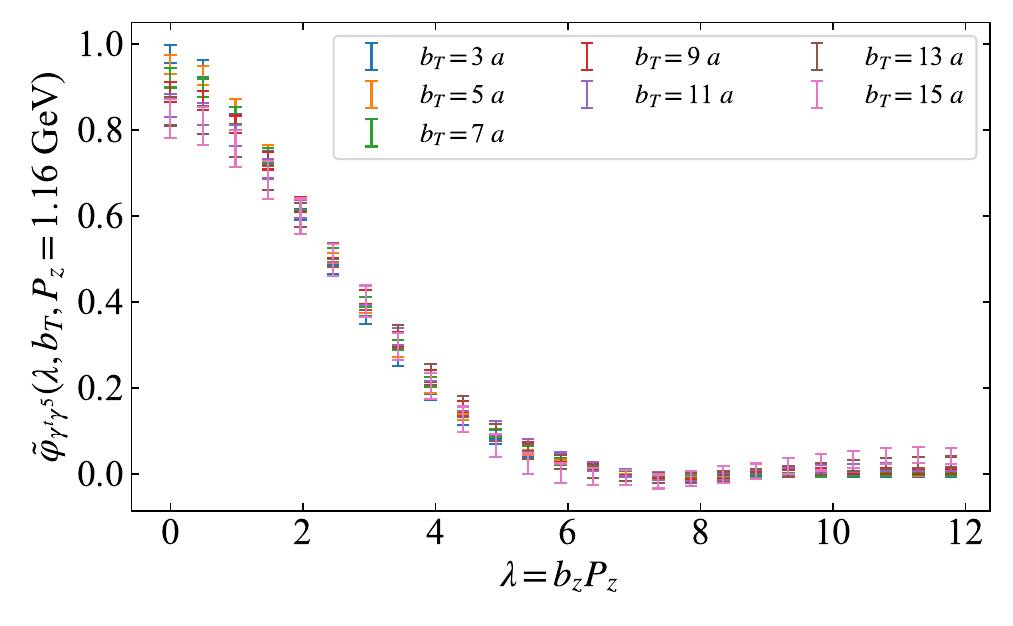}
 \includegraphics[width=.48\textwidth]{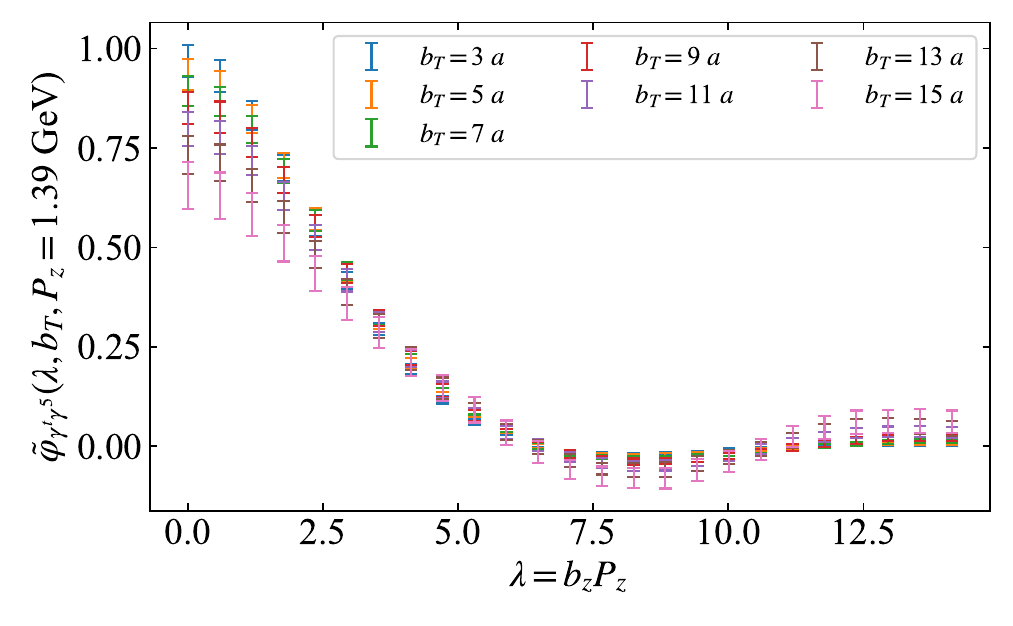}
 \includegraphics[width=.48\textwidth]{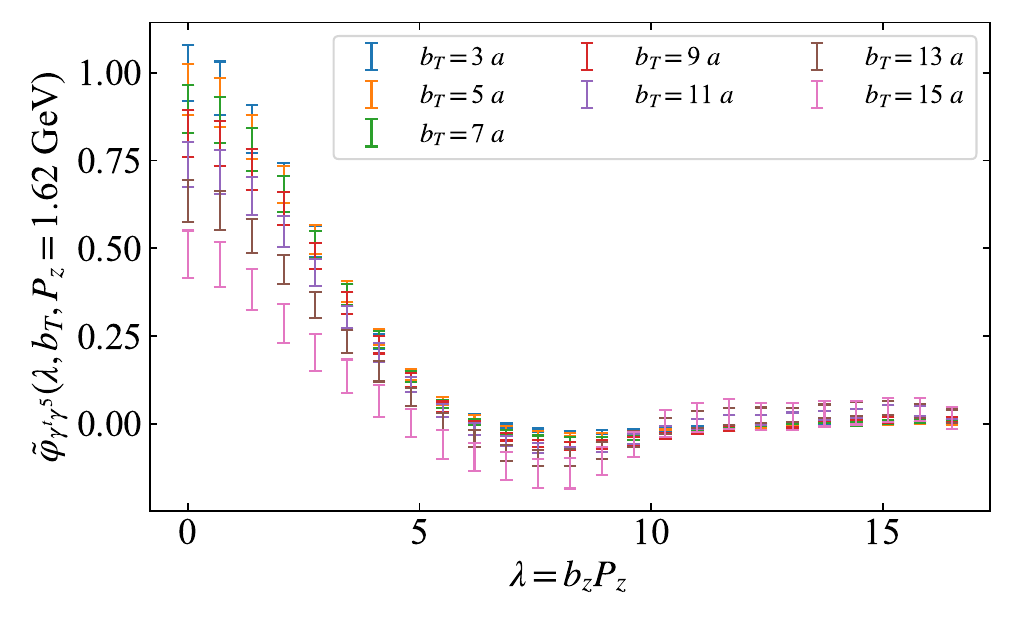}
 \includegraphics[width=.48\textwidth]{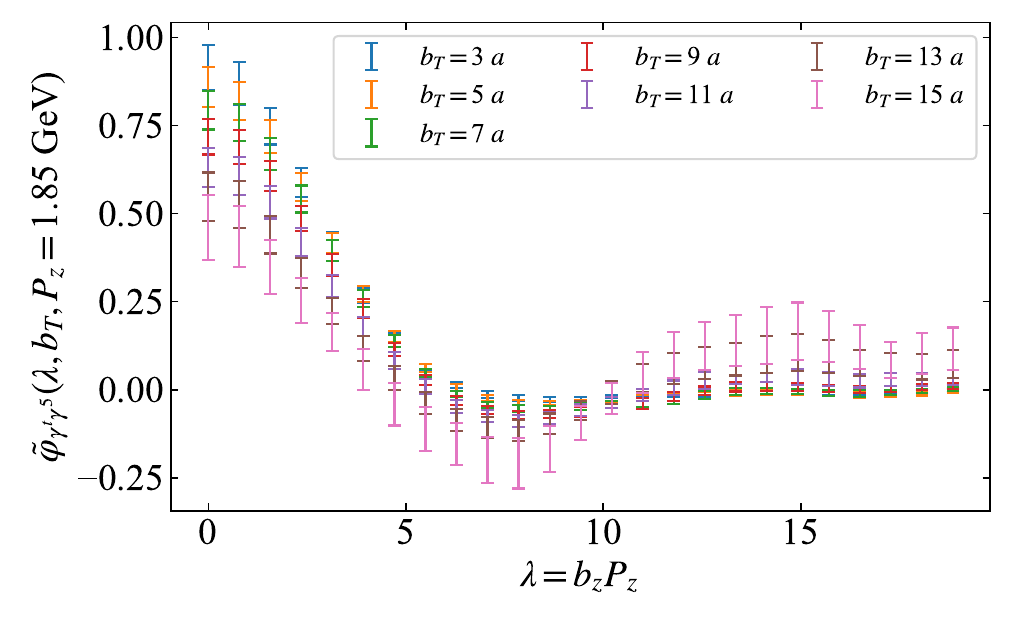}
 \caption{R-scheme pion quasi-TMDWFs corresponding to \cref{fig:pion_bare}, defined in \cref{eq:pion_ratio}.}
 \label{fig:pion_renormalized}
\end{figure*}

\cref{fig:pion_renormalized} displays the resulting amplitudes. The strong suppression with increasing $b_T$ seen in the bare matrix elements is substantially reduced by the rest-frame pion denominator, although transverse-separation dependence remains, particularly at the largest separations. 
Before the Fourier transform, we extrapolate the pion quasi-TMDWFs at each $b_T$ and $P_z$. Similar to the proton quasi-TMD matrix elements, we use the next-to-leading asymptotic form of pion quasi distribution amplitudes in Ref.~\cite{Ji:2026vir}, multiplied by a fitted algebraic $1/|\lambda|^{n_\pi}$ term. With $s_\lambda=\mathrm{sgn}(\lambda)$, we parametrize the large-$|b_z|$ tail of the pion quasi-TMDWF as
\begin{align}
 \tilde\varphi_{\gamma^t\gamma^5}^{\rm tail}(b_z,b_T,P_z)
 &= \frac{e^{-m|b_z|}}{2|\lambda|^{n_\pi}}
 \Bigg\{
 A_\pi \left[
 e^{-i\lambda+i s_\lambda\phi_\pi}
 + e^{-i s_\lambda\phi_\pi}
 \right] \nonumber\\
 &\quad
 + \frac{A'_\pi}{|\lambda|}
 \left[
 e^{-i\lambda+i s_\lambda\phi'_\pi}
 + e^{-i s_\lambda\phi'_\pi}
 \right]
 \Bigg\}.
 \label{eq:pion_longitudinal_tail}
\end{align}
We follow the same strategy for the extrapolation and Fourier transform as for the proton quasi-TMD beam functions in \cref{sec:proton}, and we find that the associated uncertainty is negligible.

\begin{figure*}[tbp]
 \centering
 \includegraphics[width=.32\textwidth]{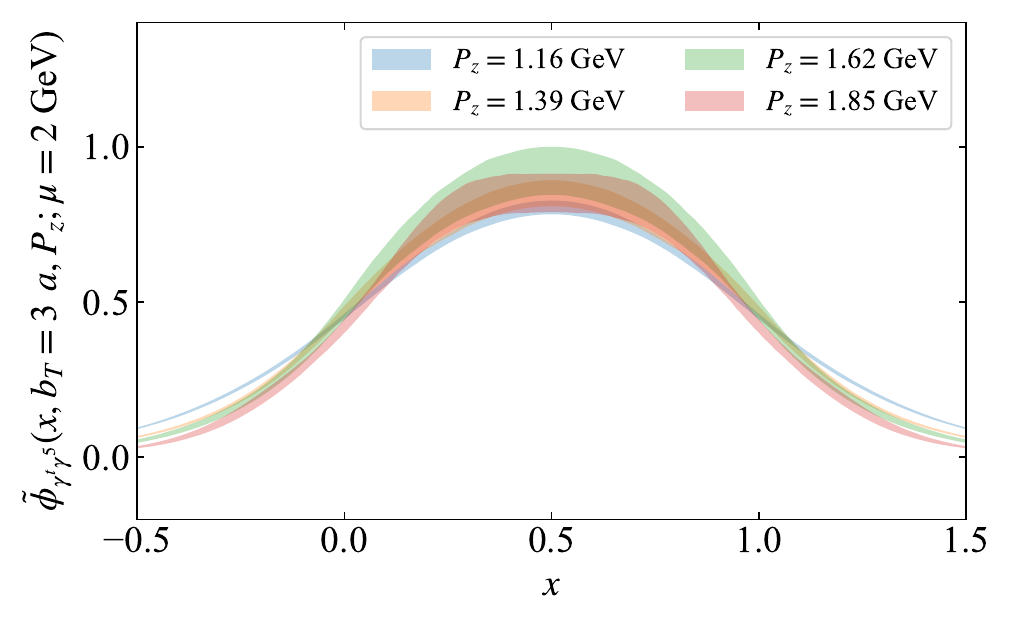}
 \includegraphics[width=.32\textwidth]{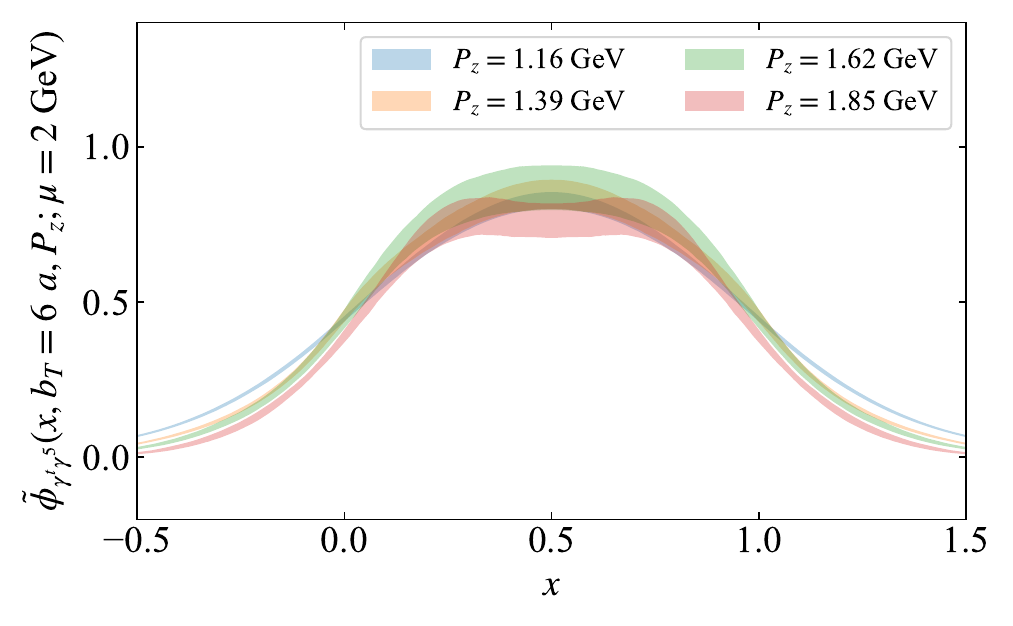}
 \includegraphics[width=.32\textwidth]{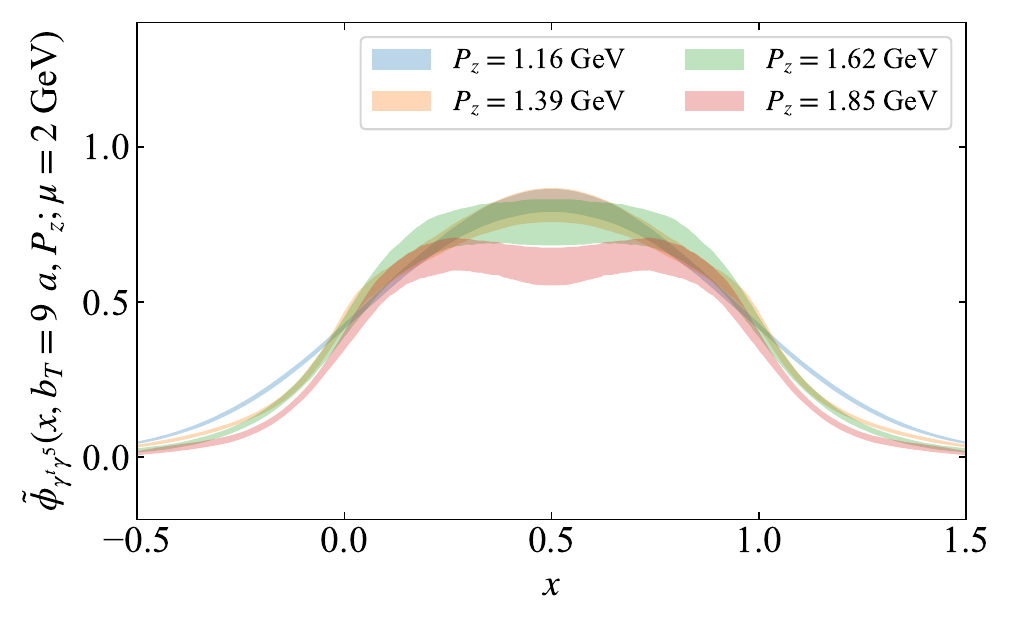}
 \caption{Pion quasi-TMDWFs in $x$ at $b_T=3a,6a,9a$ (reading order), comparing the four pion momenta used in the rapidity-evolution analysis.}
 \label{fig:pion_x}
\end{figure*}

The resulting momentum-fraction dependence is shown in \cref{fig:pion_x} at $b_T=3a,6a,9a$. The central region around $x=1/2$ supplies the input for the kernel fit below.
The same quasi-TMDWFs also enter the intrinsic-soft-function extraction, where their endpoint behavior requires a separate treatment. 

\subsection{Collins-Soper Kernel Extraction}

We extract the momentum dependence of the wave functions at fixed $x$ and $b_T$ using \cref{eq:cs_fit}, with $P_{\rm fix}=1.62~{\rm GeV}$. The hard coefficient is evaluated at one loop with NLL renormalization-group improvement, consistently with the proton matching~\cite{Bollweg:2024zet}.
The central fit uses $P_z = 1.16, 1.39, 1.62~\mathrm{GeV}$. To estimate the momentum-window dependence, we repeat the fit with an additional wave function at $P_z = 1.85~\mathrm{GeV}$, keeping the same
functional form and $P_{\rm fix}$. At each $b_T$, we fit the $x$-dependent slope from each momentum window to a constant over the same $x$ interval. The two fitted constants give the corresponding kernel estimates at that $b_T$. We add their absolute difference in quadrature to the bootstrap uncertainty of the central fit.
These fits give a slope $\tilde\gamma(x,b_T)$ at each momentum fraction and transverse separation.

\begin{figure}[tbp]
 \centering
 \includegraphics[width=\linewidth]{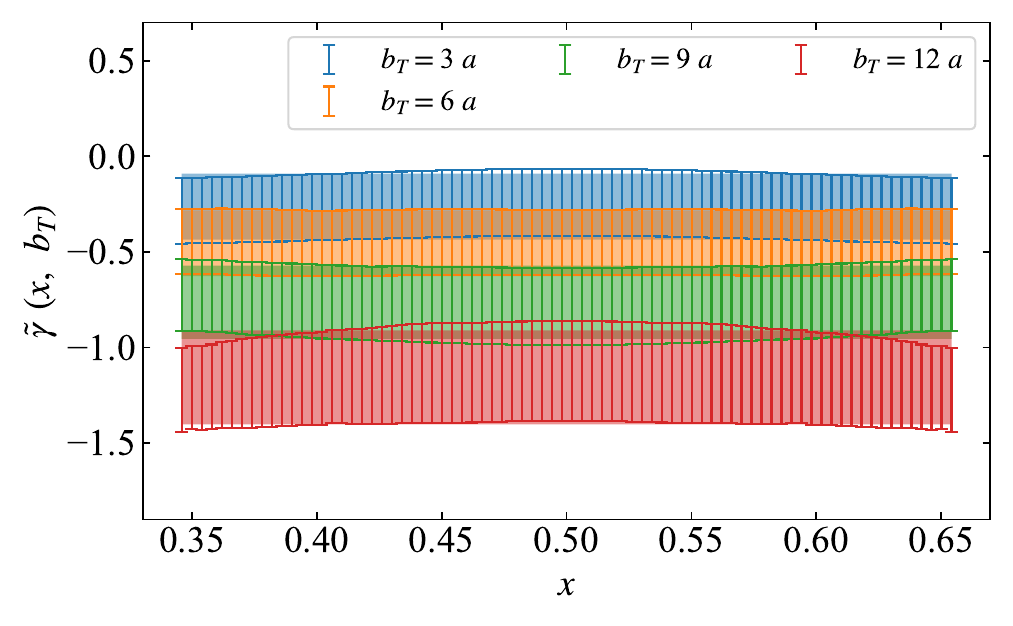}
 \caption{The fitted slope $\tilde\gamma(x,b_T)$ at representative transverse separations. Constant fits in the selected central-$x$ intervals give the CS kernel.}
 \label{fig:cs_slopes}
\end{figure}

\cref{fig:cs_slopes} shows representative momentum slopes as functions of $x$. Their dependence on $x$ is weak within the displayed uncertainties, consistent with the expected momentum-fraction independence of the CS kernel. At each transverse separation, we determine the kernel from a correlated constant fit to the slopes over a central interval symmetric about $x=1/2$.

The fit interval is selected using $2xP_zb_T>1$ and $2xP_z>0.8~{\rm GeV}$, together with the corresponding conditions for $1-x$. These requirements restrict the analysis to a region in which neither constituent carries a very small longitudinal momentum and in which the transverse separation is not too short for the available boost. At the smallest separation, $b_T=2a$, the lowest pion momentum does not satisfy the transverse criterion for both constituents. In this case we use the central interval $0.45\leq x\leq0.55$ for both momentum sets.

Correlations among momenta and $x$ are propagated through bootstrap samples. The statistical uncertainty is obtained from the bootstrap distribution of the constant fit, while the shift under the enlarged momentum set estimates the associated momentum-window systematic. The two uncertainties are combined in quadrature.

\begin{figure}[tbp]
 \centering
 \includegraphics[width=\linewidth]{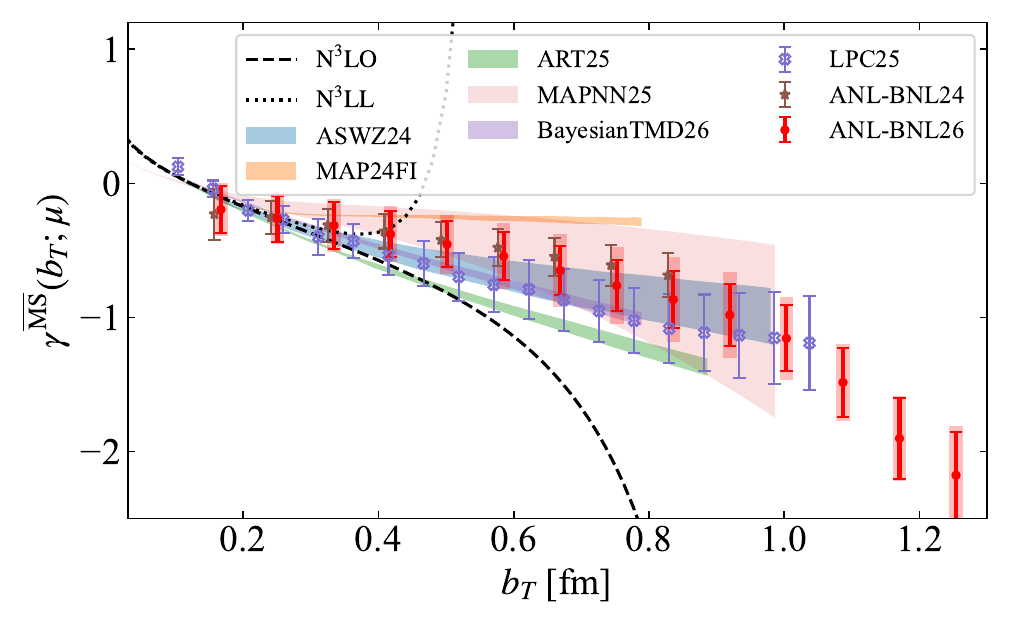}
 \caption{
 Collins-Soper kernel at $\mu=2~{\rm GeV}$. Perturbative curves use Refs.~\cite{Li:2016ctv,Vladimirov:2016dll}. Comparisons are ASWZ24~\cite{Avkhadiev:2024mgd}, MAP24FI~\cite{Bacchetta:2024qre}, ART25~\cite{Moos:2025sal}, MAPNN25~\cite{Bacchetta:2025ara}, BayesianTMD26~\cite{Kang:2026mod}, LPC25~\cite{Tan:2025CSK}, and ANL-BNL24~\cite{Bollweg:2024zet}. For the results of this work (ANL-BNL26), the solid red error bars indicate statistical uncertainties, while the light red boxes show the total uncertainties, with statistical and systematic contributions combined in quadrature.
 }
 \label{fig:cs_kernel}
\end{figure}

The resulting kernel at $\mu=2~{\rm GeV}$ is compared with perturbation theory and other determinations in \cref{fig:cs_kernel}. It is determined at transverse separations from $b_T=2a$ to $15a$, the largest corresponding to $b_T\simeq1.25~{\rm fm}$. At short transverse distances it is consistent with the three-loop expectation; at large $b_T$ it agrees within uncertainties with recent lattice determinations and remains compatible with phenomenological extractions. 
Beyond $b_T\simeq1~{\rm fm}$, however, the kernel exhibits a steep decrease with $b_T$, a change of slope not seen in earlier lattice calculations, which were limited to $b_T\lesssim1~{\rm fm}$.

This kernel supplies the rapidity evolution in \cref{eq:matching}. The same pion quasi-TMDWFs also enter the soft extraction discussed next, linking the two nonperturbative inputs through the common R scheme. The kernel and the intrinsic soft function play different roles: the former governs evolution in rapidity, while the latter is additionally needed to determine the individual light-cone distributions.

\section{Intrinsic Soft Function from Large-Momentum Pion Form Factors}
\label{sec:soft}

\subsection{Pion Form Factor}

The form factor defined in \cref{eq:pion_formfactor} is the second pion input to the soft-function extraction. We calculate it at $P_z=1.39,1.85~{\rm GeV}$, corresponding to momentum transfers $Q^2=7.7,13.7~{\rm GeV}^2$, respectively.

The form factor is extracted from the wall-source pion correlators in \cref{eq:pion_ff_correlators} with source-sink separations $t_{\rm sep}/a=6,8,10,12$. Following Ref.~\cite{Zhang:2025hyo}, the local axial insertion used for the two-point normalization improves the large-momentum signal; its leading ground-state amplitude is $A_0=if_\pi P_z$. Writing $t$ for the source-sink separation, we form
\begin{align}
 \tilde R_F(t,\tau)&=\frac{C_F(t,\tau)}{|C_A(t/2)|^2},\nonumber\\
 R_F(t,\tau)&=\frac{-4N_c}{1+(P^t/P_z)^2}\tilde R_F(t,\tau).
 \label{eq:formfactor_ratio}
\end{align}
The spectral representations of the three- and two-point functions can be written as
\begin{align}
 C_F(t,\tau)&=\sum_{n,m}\frac{z_nF_{nm}z_m^*}{4E_nE_m}
 e^{-E_n(t-\tau)-E_m\tau},\nonumber\\
 C_A(t)&=\sum_n\frac{z_n^*A_n}{2E_n}e^{-E_nt},
 \label{eq:formfactor_spectral}
\end{align}
where $z_n$ denotes the overlap of the wall interpolator in \cref{eq:pion_wall_operator} with a pion state, $F_{nm}$ the matrix element of the two-current product in \cref{eq:ff_current_product}, and $A_n$ the matrix element of the local axial operator in \cref{eq:ff_axial_operator}. At finite $t$ and $\tau$, excited states contribute to both the numerator and the normalization. Retaining their leading contributions motivates the fit form
\begin{align}
 R_F(t,\tau)&\simeq
 \frac{-4N_c}{1+(P^t/P_z)^2}\frac{F_{00}}{|A_0|^2}\nonumber\\
 &\quad\times\frac{1+c_1[e^{-\Delta E(t-\tau)}+e^{-\Delta E\tau}]}
      {1+c_2e^{-\Delta Et/2}}.
 \label{eq:formfactor_fit}
\end{align}
where $\Delta E$ is an energy gap and $c_1,c_2$ parametrize the leading excited-state terms. In the ground-state limit, the kinematic factor in \cref{eq:formfactor_ratio} converts the ratio to the bare form factor $F^0$: the corresponding matrix element is $F_{00}=-F^0f_\pi^2[(P_z)^2+(P^t)^2]/(4N_c)$.

\begin{figure*}[tbp]
 \centering
 \includegraphics[width=.485\textwidth]{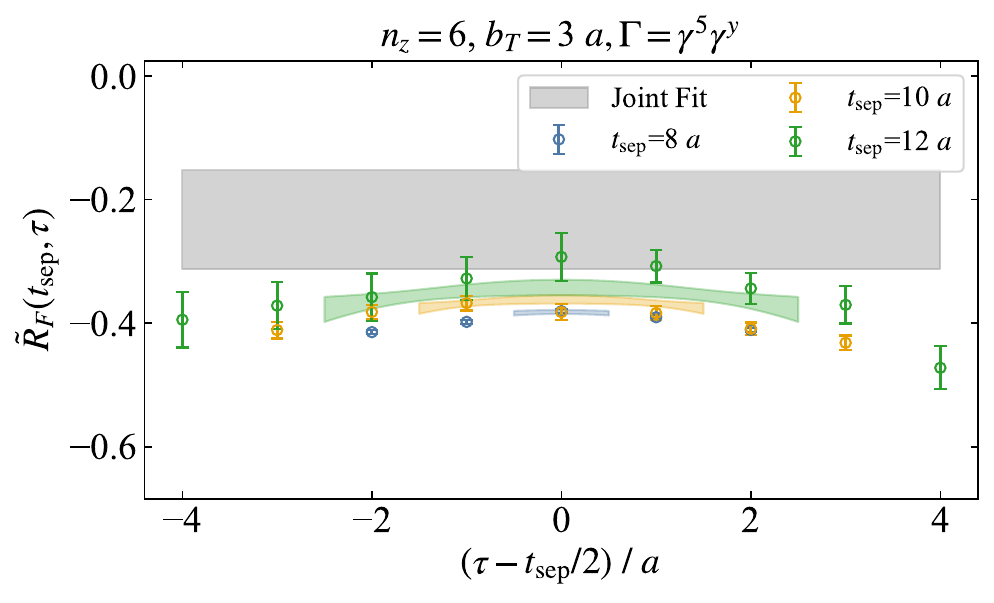}
 \includegraphics[width=.485\textwidth]{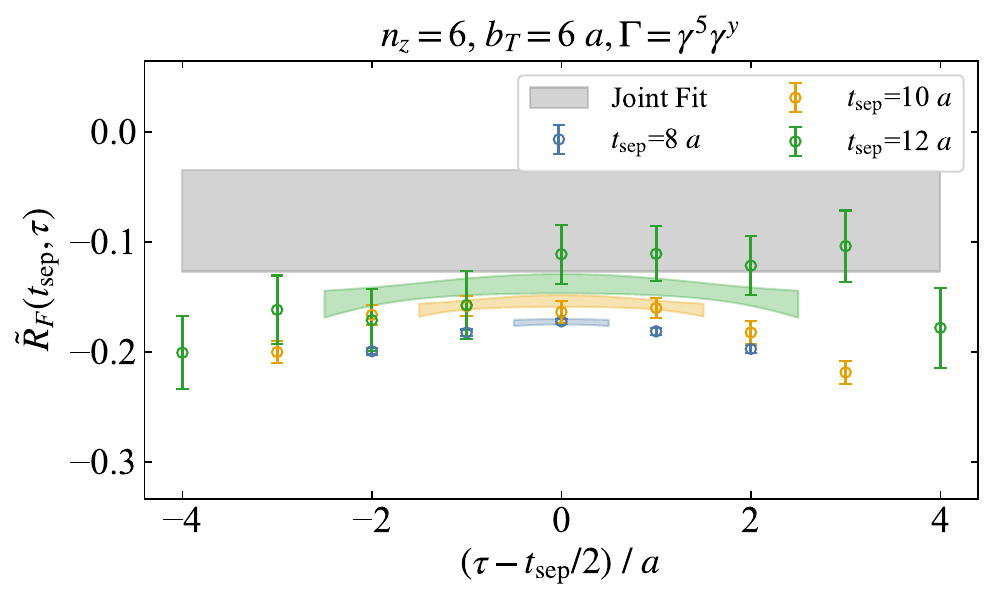}\\
 \includegraphics[width=.485\textwidth]{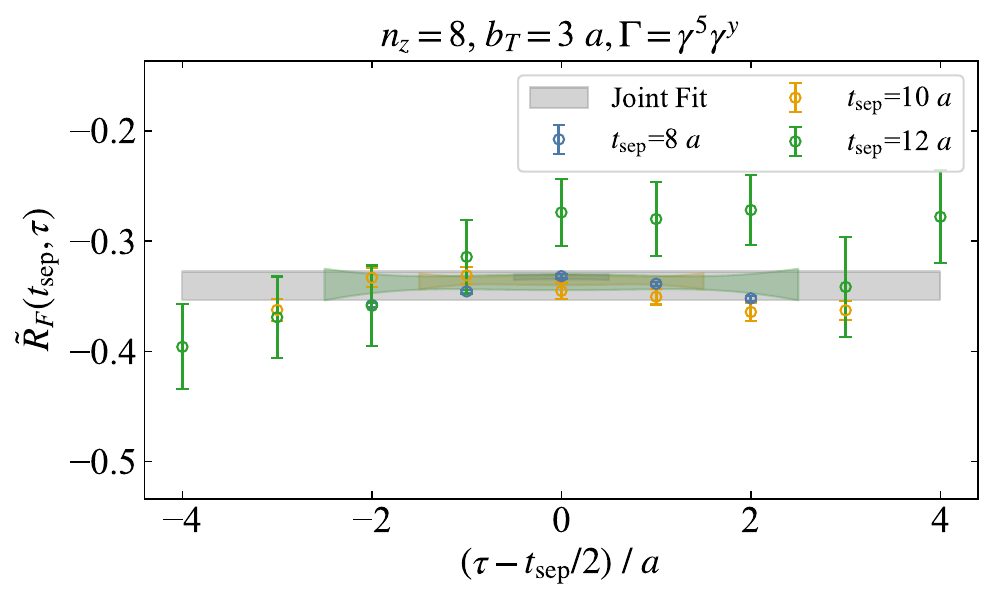}
 \includegraphics[width=.485\textwidth]{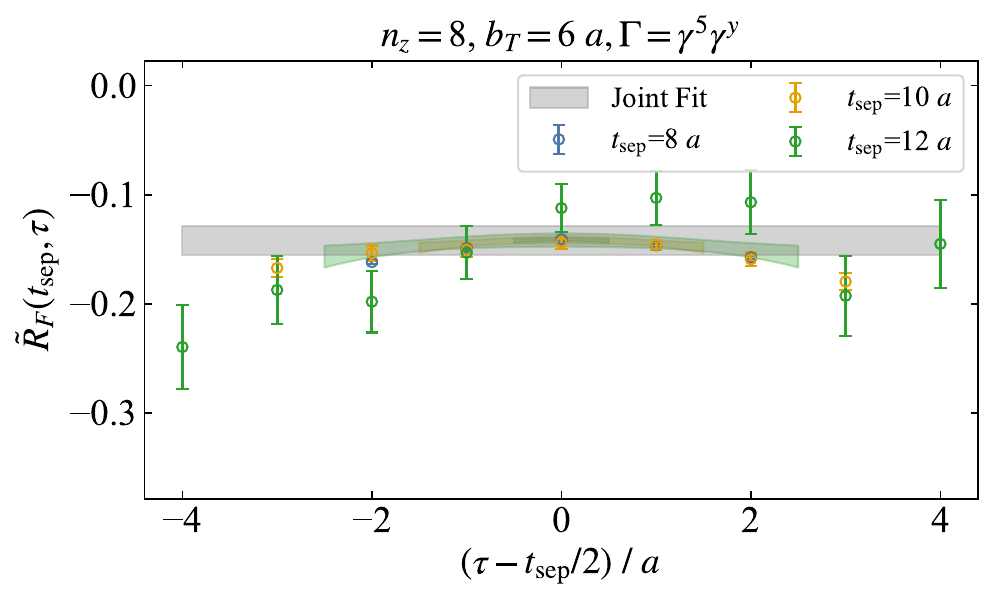}
 \caption{Joint fits of pion form-factor ratios for $\gamma^y\gamma^5$ currents. Reading order is $(n_z,b_T/a)=(6,3),(6,6),(8,3),(8,6)$. The bands are the fitted ground-state contributions to $\tilde R_F$.}
 \label{fig:formfactor_axial_fits}
\end{figure*}

\begin{figure*}[tbp]
 \centering
 \includegraphics[width=.485\textwidth]{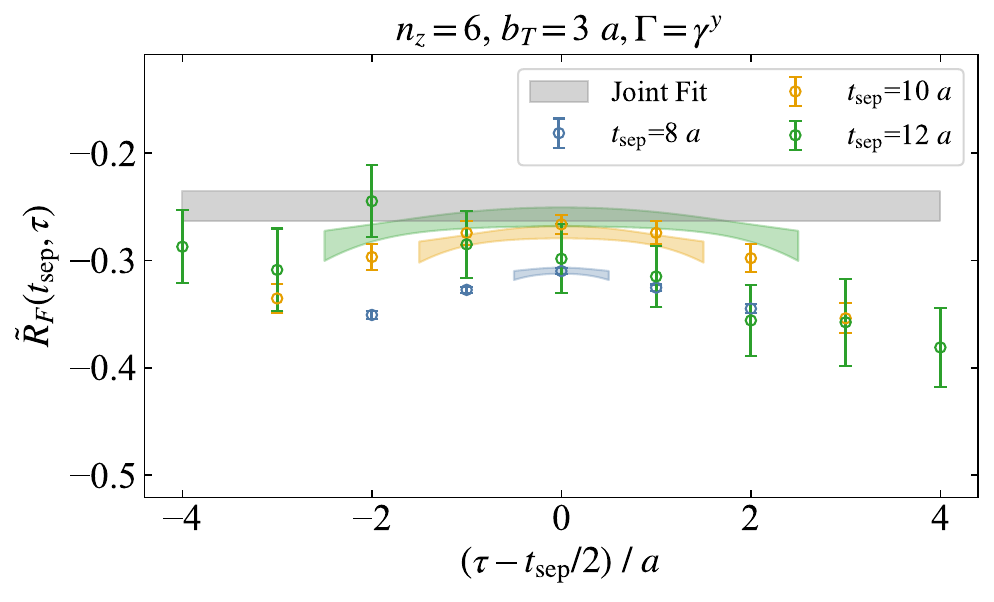}
 \includegraphics[width=.485\textwidth]{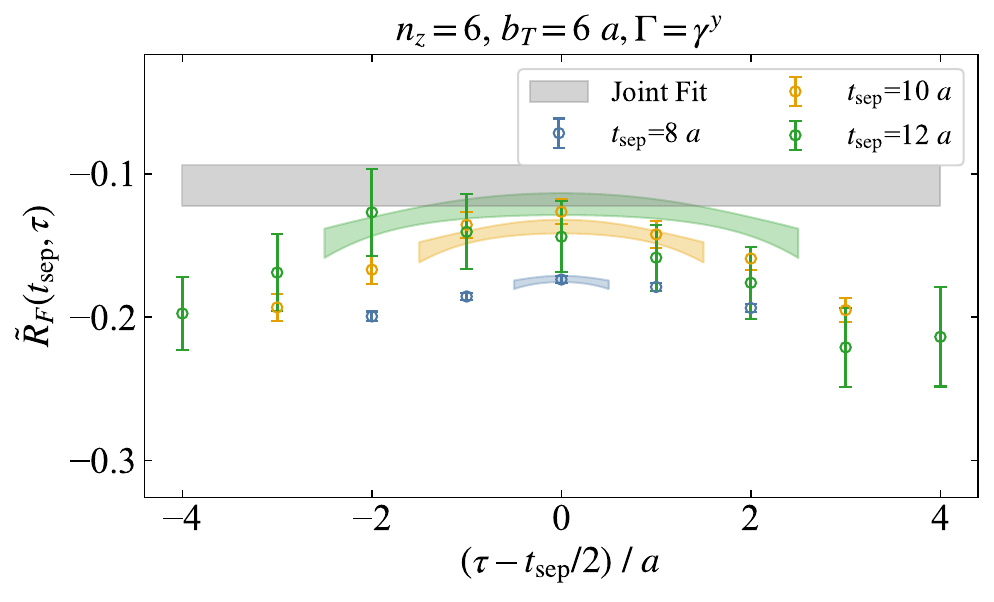}\\
 \includegraphics[width=.485\textwidth]{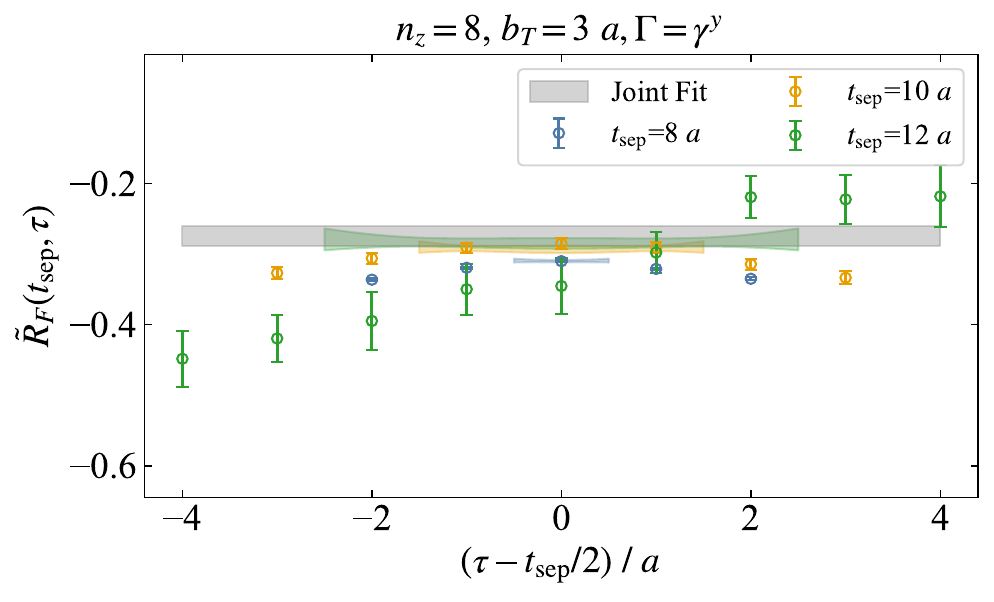}
 \includegraphics[width=.485\textwidth]{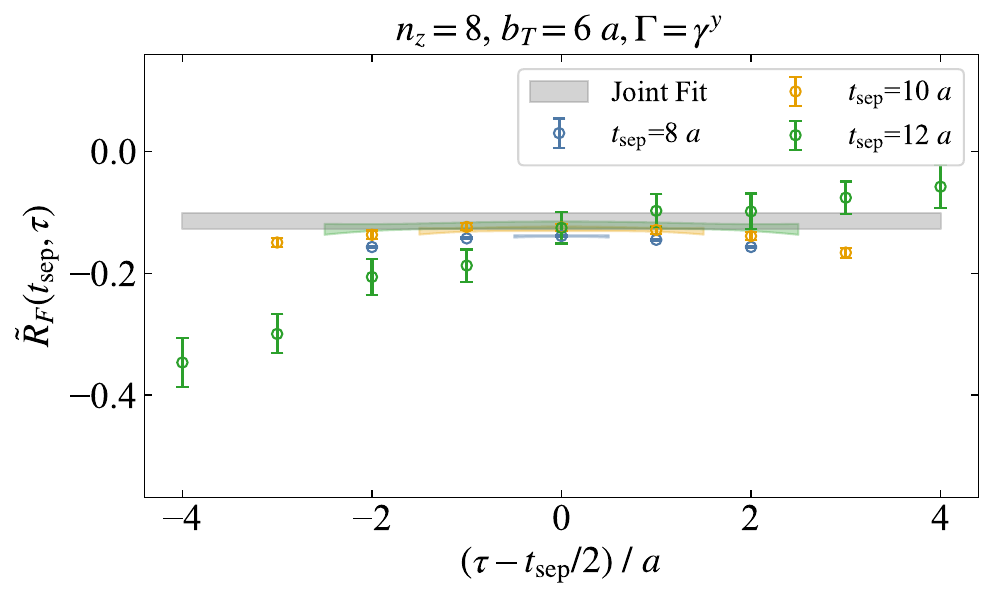}
 \caption{Joint fits of pion form-factor ratios for $\gamma^y$ currents, obtained with the same procedure as in \cref{fig:formfactor_axial_fits} at the same pion momenta and transverse separations. Reading order is $(n_z,b_T/a)=(6,3),(6,6),(8,3),(8,6)$. The gray bands show the extracted ground-state values of $\tilde R_F$; the colored bands show the fitted insertion-time dependence at each source-sink separation. The resulting ground-state matrix elements enter the vector-current contribution to the renormalized form factor in \cref{fig:formfactor}.}
 \label{fig:formfactor_fits}
\end{figure*}

\begin{figure}[tbp]
 \centering
 \includegraphics[width=\linewidth]{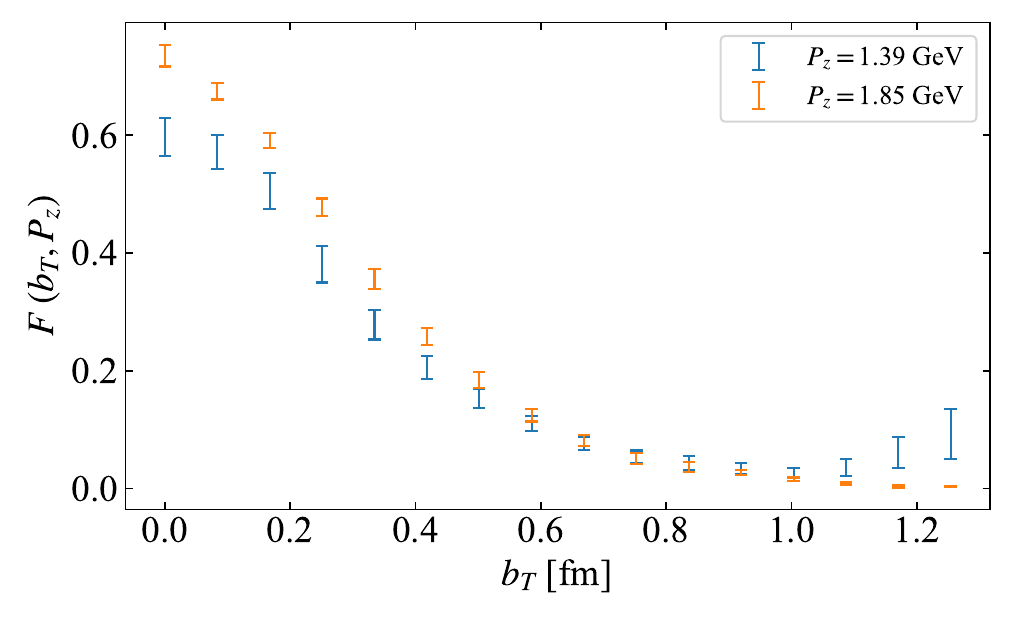}
 \caption{Renormalized pion form factors at $P_z=1.39,1.85~{\rm GeV}$. Their transverse dependence supplies the numerator of the intrinsic-soft-function extraction.}
 \label{fig:formfactor}
\end{figure}

To constrain this limit, we jointly fit the insertion-time dependence of $\tilde R_F$ and its average over the allowed insertion times,
\begin{align}
 \overline R_F(t)=\frac{1}{N_\tau}
 \sum_{\tau=\tau_{\rm cut}}^{t-\tau_{\rm cut}}\tilde R_F(t,\tau),
 \label{eq:formfactor_sum}
\end{align}
where $N_\tau$ is the number of included time slices. We take $\tau_{\rm cut}=4a$ and fit $t/a=8,10,12$. The wall-source spatial-volume normalization is included when converting the fitted ratio to $F^0$. For the vector and axial channels, the current renormalization uses $Z_V/Z_A=0.99935$~\cite{RBC:2014ntl,LatticePartonLPC:2023pdv}. Representative axial-current fits are shown in \cref{fig:formfactor_axial_fits}, and the corresponding vector-current fits are shown in \cref{fig:formfactor_fits}. The renormalized form factors at the two pion momenta are displayed in \cref{fig:formfactor}. The dependence on insertion time and source-sink separation provides the information used to constrain the excited-state terms in \cref{eq:formfactor_fit}.

\subsection{Soft-Function Extraction and Endpoint Treatment}

We obtain the intrinsic soft function from the form factor and reduced quasi-TMDWFs through \cref{eq:soft_extraction}. To examine the dependence on the available pion boosts, we label the momenta used for the wave function and form factor by $(P_{\rm WF},P_{\rm FF})$.

The wave-function momenta are $P_{\rm WF}=1.39,1.62,1.85~{\rm GeV}$, and we compare the measured momentum pairs $(P_{\rm WF},P_{\rm FF})=(1.39,1.39)$, $(1.62,1.85)$, and $(1.85,1.85)~{\rm GeV}$. For the mixed-momentum pair, each reduced wave function is evolved to $P_{\rm FF}$ by multiplying it by $\exp[\gamma^{\overline{\rm MS}}(b_T,\mu)\ln(P_{\rm FF}/P_{\rm WF})]$, using the CS kernel determined in this work at $\mu=2~{\rm GeV}$ on each bootstrap sample. The Sudakov kernel is evaluated at $P_z=P_{\rm FF}=1.85~{\rm GeV}$. This evolution is applied within each bootstrap sample before forming the ratio in \cref{eq:soft_extraction}. The momentum-pair comparison then probes residual finite-momentum dependence after rapidity alignment.

\begin{figure*}[tbp]
 \centering
 \includegraphics[width=.48\textwidth]{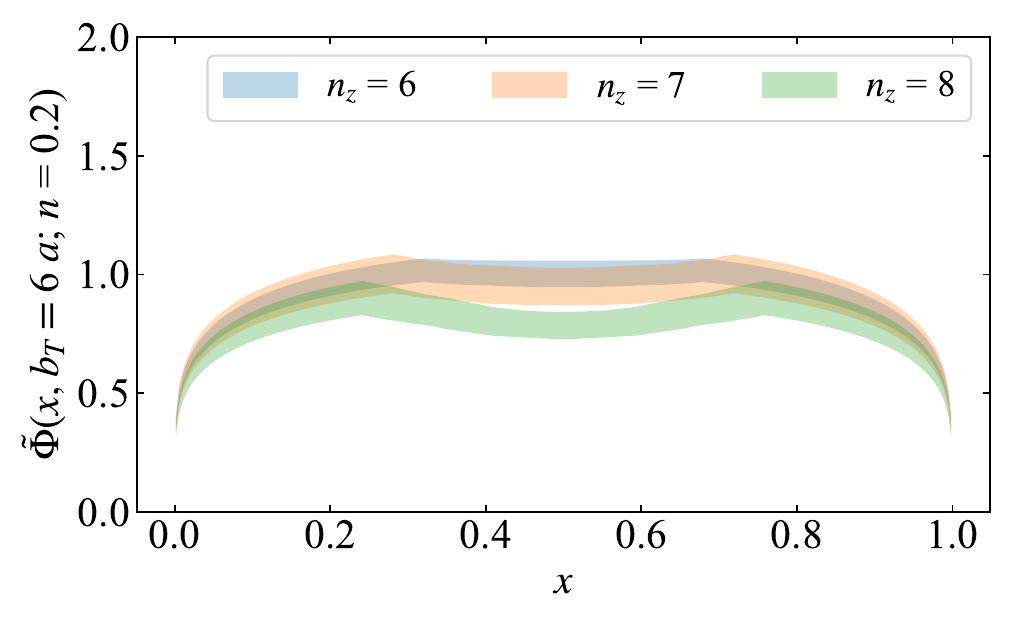}
 \includegraphics[width=.48\textwidth]{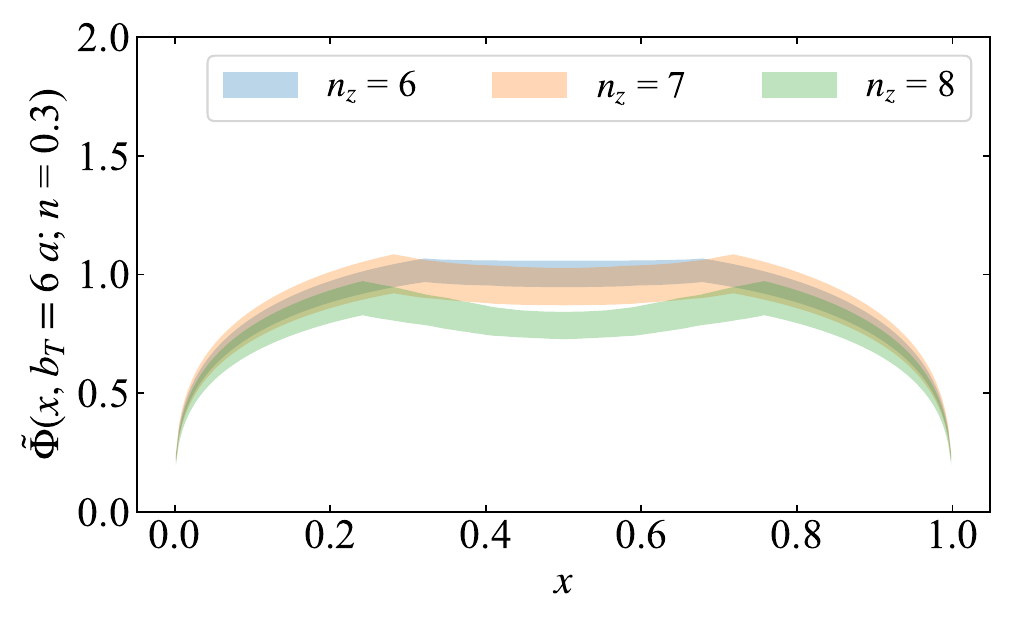}
 \caption{Reduced
 pion quasi-TMDWFs at $b_T=6a$ with endpoint powers $n=0.2$ and $0.3$. The normalization is fixed by matching to the resolved central-$x$ wave function.}
 \label{fig:reduced_wavefunctions}
\end{figure*}

The convolution in \cref{eq:soft_extraction} also requires the wave function near the endpoints, where a constituent carries a small longitudinal momentum and the large-momentum expansion is less effective. To assess the sensitivity to this region, we follow the treatment in Ref.~\cite{Bollweg:2025iol} by continuing the resolved reduced wave function using
\begin{align}
 \tilde\Phi(x)=c\,x^n(1-x)^n,
 \label{eq:endpoint}
\end{align}
with $c$ fixed by continuity to the resolved wave function. We vary the endpoint power between $n=0.2$ and $0.3$ as motivated by the end-point behavior of pion distribution amplitudes (DAs)~\cite{Cloet:2024vbv}; representative continuations are shown in \cref{fig:reduced_wavefunctions}. The convolution is restricted to $x_1,x_2\in[0.1,0.9]$, away from the endpoint singularities of the resummed kernel.

The endpoint-power variation estimates the sensitivity to the part of the pion quasi-TMDWF not directly resolved in the selected central-$x$ region; it is distinct from the longitudinal continuation of the proton matrix elements in \cref{sec:proton}. For each bootstrap sample, the accepted momentum-pair determinations are averaged before the central value and statistical uncertainty are obtained. The difference between endpoint powers and the spread among momentum-pair means provide estimates of two soft-sector systematics, which are combined with the statistical uncertainty in quadrature. 

\subsection{Long-Distance Behavior of the Soft Function}
\label{sec:soft_extrapolation}

\begin{figure}[tbp]
 \centering
 \includegraphics[width=\linewidth]{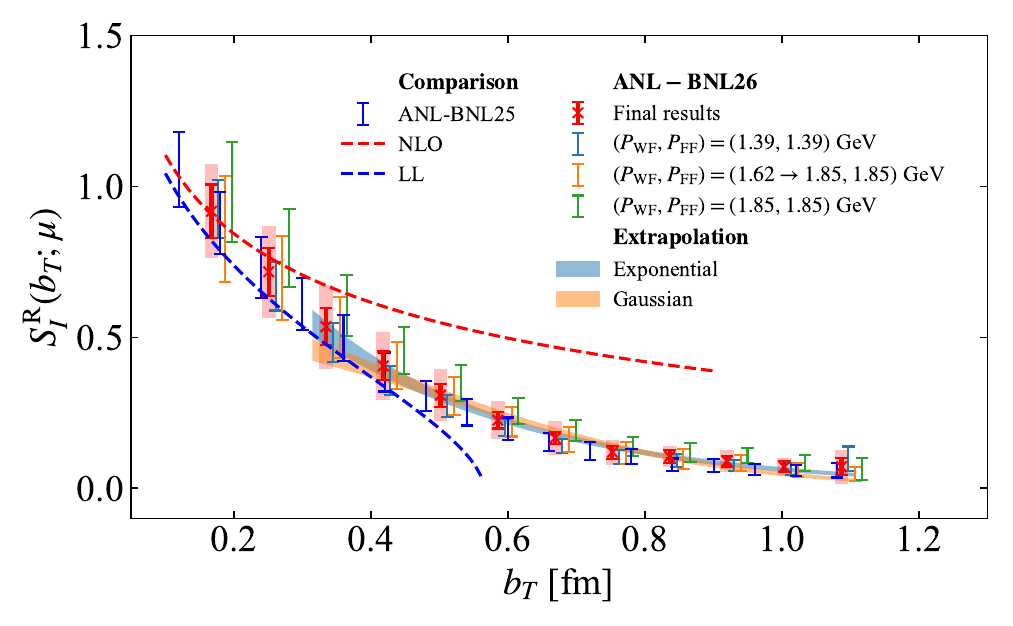}
 \caption{Renormalized intrinsic soft function. Individual momentum choices, the combined determination, perturbative curves, and the earlier domain-wall result~\cite{Bollweg:2025iol} are shown with exponential and Gaussian large-distance fits. For final results, the solid red error bars indicate statistical uncertainties, while the light red boxes show the total uncertainties, with statistical and systematic contributions combined in quadrature. } 
 \label{fig:soft}
\end{figure}

\begin{figure}[tbp]
 \centering
 \includegraphics[width=\linewidth]{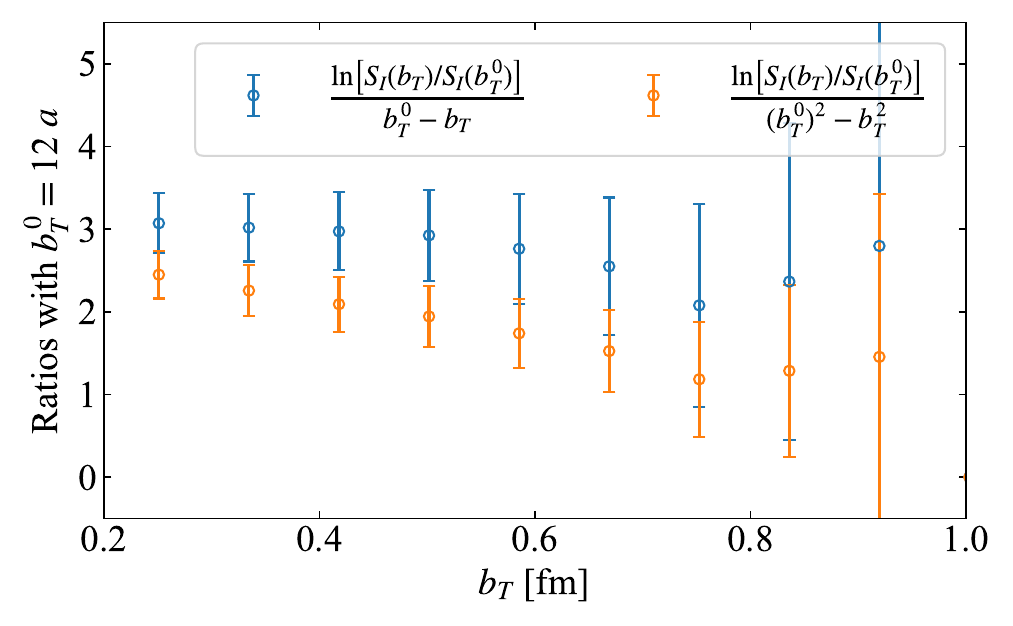}
 \caption{Logarithmic soft-function ratios with reference $b_T^0=12a$. Dividing $\ln[S_I(b_T)/S_I(b_T^0)]$ by $b_T^0-b_T$ gives a constant for an exponential; division by $(b_T^0)^2-b_T^2$ gives a constant for a Gaussian. Their units are ${\rm fm}^{-1}$ and ${\rm fm}^{-2}$, respectively.}
 \label{fig:soft_slopes}
\end{figure}

\cref{fig:soft} shows the soft function obtained from the individual momentum choices and their combination. Its marked decrease with $b_T$ is an essential ingredient of the absolute proton distributions in this R scheme. Perturbative results provide a reference at small $b_T$. At larger separations, where an extrapolation will be needed for the Fourier transform in the transverse directions, we compare exponential and Gaussian forms of the intrinsic soft function:
\begin{align}
 S_I^{\rm exp}(b_T)=A_Se^{-m_Sb_T},\qquad
 S_I^{\rm G}(b_T)=A_Se^{-m_S^2b_T^2}.
 \label{eq:soft_tails}
\end{align}
Both forms are fitted to the ten data points in the interval $0.3344\leq b_T\leq1.0868\,\mathrm{fm}$ using loose prior settings. The exponential form gives $\chi^2/{\rm dof}=0.3$, compared with $1.3$ for the Gaussian. The corresponding logarithms of the Bayesian evidence are $19.7$ and $14.2$, respectively, evaluated with the Gaussian approximation in \texttt{lsqfit}~\cite{lsqfit}. For these fit specifications, the evidence thus favors the exponential description by a factor of approximately $2.3\times10^2$. The logarithmic ratios in \cref{fig:soft_slopes} provide a complementary view of the comparison between the two forms. The flatter these ratios, the better the corresponding form describes the data, and the exponential form gives the flatter profile of the two, consistent with the evidence preference found above.

A recent lattice determination of the intrinsic soft function at physical quark masses and in the continuum limit has also reported an approximately exponential falloff~\cite{Gong:2026isf}. The transverse profile of an individual soft factor, however, is defined together with the operator and subtraction conventions used to separate soft and collinear contributions in TMD factorization. In the present LaMET construction, the renormalization of the quasi-TMD matrix elements introduces a further intermediate-scheme dependence into the extracted intrinsic soft function~\cite{Zhao:2023ptv,Bollweg:2025iol}. In particular, the R-scheme denominator is a transverse-separation-dependent pion matrix element. Restoring this matrix element to the quasi-TMDWFs changes the extracted soft-function profile, as illustrated by the $\overline{\rm MS}$-scheme result in \cref{sec:soft_scheme}, shown up to an overall normalization. A quantitative comparison with determinations using other methods, including those based on staple-link operators, therefore requires the distinct operator definitions and the associated subtraction, renormalization, and matching conventions to be taken into account.

The intermediate-scheme dependence discussed above cancels in the combination $\sqrt{S_I^{\rm R}}\,\tilde f_{\tilde\Gamma}^{\rm R}$, which enters the matching to the light-cone TMDPDFs together with the hard coefficient and CS evolution.
As mentioned in \cref{sec:longitudinal_extrapolation}, the quasi-beam functions vary comparatively slowly with $b_T$ due to the cancellation of $b_T$-dependence in the ratio. In the R scheme, the approximately exponential decrease of $\sqrt{S_I^{\rm R}}$ supplies the dominant attenuation in this combination. This behavior motivates an exponential ansatz for the large-$b_T$ extrapolation of the TMDPDFs. In the following analysis, the amplitude and decay scale are fitted independently for each spin channel and $x$.

\section{Spin-Dependent Proton Light-Cone TMDPDFs}
\label{sec:results}

\subsection{Ratios of TMDPDFs in $(x,b_T)$ Space}

We first consider the relative transverse dependence of the spin channels. At fixed $x$ and $b_T$, the hard coefficient, intrinsic soft function, and CS-evolution factor in \cref{eq:matching} are common to the three channels. They therefore cancel in the leading-power relation~\cite{Bollweg:2025ecn}
\begin{align}
 R_{\Gamma\Gamma'}(x,b_T)
 \equiv\frac{f_\Gamma(x,b_T;\mu,\zeta)}{f_{\Gamma'}(x,b_T;\mu,\zeta)}
 =\frac{\tilde f_{\tilde\Gamma}(x,b_T,P_z)}
        {\tilde f_{\tilde\Gamma'}(x,b_T,P_z)}.
 \label{eq:channel_ratios}
\end{align}
At finite proton momentum, their interpretation remains subject to power corrections in the individual channels. With the local normalization adopted here, we consider $f_1^{u-d}/(h_1^{u-d}/g_T)$ and $(g_{1L}^{u-d}/g_A)/(h_1^{u-d}/g_T)$.

\begin{figure}[tbp]
 \centering
 \includegraphics[width=\linewidth]{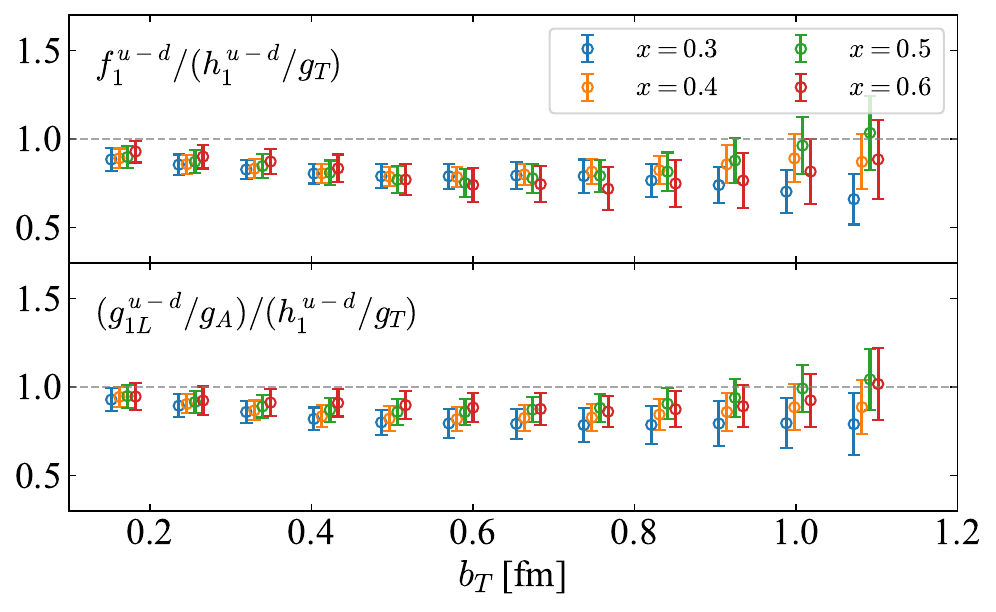}
 \caption{Ratios $f_1^{u-d}/(h_1^{u-d}/g_T)$ (upper) and $(g_{1L}^{u-d}/g_A)/(h_1^{u-d}/g_T)$ (lower) obtained from the quasi-beam functions. The leading-power relation is \cref{eq:channel_ratios}. Dashed lines mark unity. 
 }
 \label{fig:spin_ratios}
\end{figure}

\cref{fig:spin_ratios} displays the locally normalized unpolarized-to-transversity and helicity-to-transversity ratios at $x=0.3,0.4,0.5,0.6$. Their magnitudes distinguish the relative strengths of the channels, whereas their dependence on $b_T$ tests how the transverse profiles differ at fixed $x$. The observed variation with $b_T$ is mild over the resolved range at the present precision, consistent with similar profiles despite their different magnitudes. A common falloff would cancel in these ratios and must instead be studied through the individual distributions.

\subsection{Light-Cone TMDPDFs in $(x,b_T)$ Space}

\begin{figure*}[tbp]
 \centering
 \includegraphics[width=.32\textwidth]{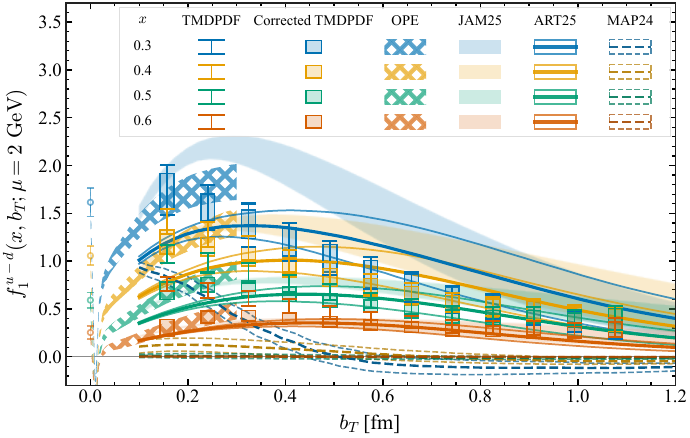}
 \includegraphics[width=.32\textwidth]{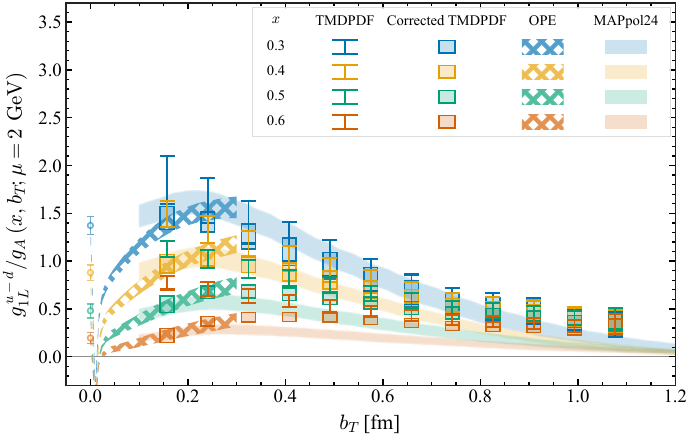}
 \includegraphics[width=.32\textwidth]{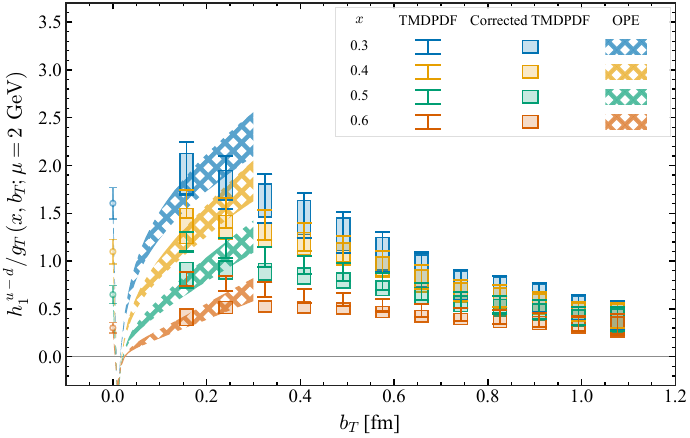}
 \caption{
 The isovector light-cone TMDPDFs $f_1^{u-d}$, $g_{1L}^{u-d}/g_A$, and $h_1^{u-d}/g_T$, from left to right, as functions of $b_T$ at $\mu=2~{\rm GeV}$ and $\zeta=4~{\rm GeV}^2$. The colors correspond to $x=0.3,0.4,0.5,0.6$. Error bars (``TMDPDF'') show the TMDPDF results from the matching in \cref{eq:matching}, without any small-$b_T$ input. Open squares (``Corrected TMDPDF'') show the same results with the N$^3$LO small-$b_T$ constraint added: the points at $b_T\geq2a$ include a correction fitted by comparison with the OPE at $b_T=2a$ and $3a$. The hatched bands show the OPE predictions. Phenomenological results are shown for the unpolarized distribution from JAM25~\cite{Barry:2025glq}, ART25~\cite{Moos:2025sal}, and MAP24~\cite{Bacchetta:2024qre}, and for the helicity distribution from MAPpol24~\cite{Bacchetta:2024yzl}.
 }
 \label{fig:bspace}
\end{figure*}

To obtain the individual distributions, we combine the proton quasi-beam functions with the CS kernel, the intrinsic soft function, and the hard coefficient according to \cref{eq:matching}, evaluating the combination on bootstrap samples and retaining correlations where the inputs share an ensemble. Each point labelled ``TMDPDF'' in \cref{fig:bspace} uses the proton quasi-beam function, the CS kernel, the soft function obtained with endpoint power $n=0.2$, and the hard coefficient with NLL renormalization-group improvement at its central scale. The quoted uncertainties combine the bootstrap width in quadrature with the CS momentum-window shift, the spread among intrinsic soft-function momentum pairs, and the shift between the endpoint powers $n=0.2$ and $0.3$; they therefore include the systematic errors of the CS kernel and of the intrinsic soft function, propagated through the matching. The resulting TMDPDFs are shown in \cref{fig:bspace} for $x=0.3$--$0.6$ at the common scales $\mu=2~{\rm GeV}$ and $\zeta=4~{\rm GeV}^2$; all three channels are resolved beyond $b_T=1~{\rm fm}$. 

The distributions exhibit a clear dependence on the longitudinal momentum fraction: their magnitudes decrease as $x$ increases from $0.3$ to $0.6$. At fixed $x$, the three channels differ in magnitude but show a similar falloff at large $b_T$ within the present uncertainties. \Cref{fig:bspace} also presents phenomenological determinations at the same scales. In the unpolarized channel, the lattice results are broadly comparable with JAM25~\cite{Barry:2025glq} and ART25~\cite{Moos:2025sal} over part of the displayed range, with the level of agreement depending on $x$ and $b_T$. The MAP24~\cite{Bacchetta:2024qre} curves generally fall more rapidly with transverse separation and lie below the lattice results at large $b_T$. In the helicity channel, the lattice results and MAPpol24~\cite{Bacchetta:2024yzl} are comparable at shorter separations, while at larger $b_T$ the lattice distributions generally decrease more slowly.

The transversity distribution provides a further perspective on the spin structure of the proton. Its chiral-odd character requires an additional chiral-odd quantity in experimental observables, whereas the lattice calculation accesses the corresponding proton matrix element directly. The resulting TMDPDF therefore supplies complementary information on its magnitude and transverse dependence, alongside the unpolarized and helicity distributions obtained in the same framework.

\subsection{Small-$b_T$ matching and Finite-Momentum Corrections}
\label{sec:short_distance}

At nonzero but short transverse separation, the OPE relates the TMDPDF to a collinear PDF through perturbatively calculable coefficients. The leading term connects the small-$b_T$ transverse dependence to longitudinal parton structure, while contributions suppressed by powers of $b_T$ contain information beyond the leading collinear description. The expansion has the form
\begin{align}
 f_\Gamma(x,b_T;\mu,\zeta)
 &=C_\Gamma(x,b_T;\mu,\zeta)\otimes f_\Gamma^{\rm coll}(x,\mu)
 \nonumber\\
 &\quad+{\cal O}(b_T^2\Lambda_{\rm QCD}^2).
 \label{eq:ope}
\end{align}
The coefficients are available through N$^3$LO for all three channels~\cite{Luo:2020epw,Zhu:2025gts,Zhu:2025brn}. Phenomenological analyses commonly use this matching to construct the small-$b_T$ part of the TMDPDF from collinear PDF inputs, supplemented by a description of the nonperturbative transverse dependence at larger separations~\cite{Bury:2022czx,Bacchetta:2022awv}. As $b_T$ increases, power-suppressed contributions become important and the TMDPDF probes transverse structure beyond the leading collinear description.

For comparisons, in \cref{fig:bspace}, we show the physical-mass collinear PDFs of proton at $b_T=0$, obtained from the lattice calculations with exactly the same setup. Their extraction and matching, as well as the perturbative-order dependence of the OPE predictions, are discussed in \cref{sec:collinear}. The hatched bands at nonzero separation are the corresponding OPE predictions.

The comparison in \cref{fig:bspace} brings together two expansions whose regions of applicability are governed by different scales. The OPE is most useful at short transverse distance, whereas quasi-TMD matching also requires a sufficiently large product of the parton momentum and $b_T$. At smaller separations, the finite-momentum power corrections $1/(xP_zb_T)$ in \cref{eq:matching} are enhanced.
Thus, the shortest-distance part of the distribution entering the Fourier transform requires a separate treatment.

A systematic treatment of the transition from small $b_T$ (collinear) to large $b_T$ (TMD) regions requires a unified factorization framework along the unexpanded matching proposed in Ref.~\cite{Avkhadiev:2023poz}, which has not been completed yet. In this work, we therefore absorb the remaining discrepancy between the ``TMDPDF'' results and the OPE predictions into a multiplicative correction,
\begin{align}
 f_\Gamma^{\rm corr}=\delta C_\Gamma f_\Gamma^{\rm direct},
 \qquad
 \delta C_\Gamma=1+\frac{c_\Gamma}{2xb_TP_z},
 \label{eq:power_correction}
\end{align}
where $f_\Gamma^{\rm direct}$ is the ``TMDPDF'' distribution obtained from \cref{eq:matching}, and the factor $2xb_TP_z$ entering $\delta C_\Gamma$ is the dimensionless measure of the finite-momentum power correction identified above. The coefficient $c_\Gamma$ is fitted channel by channel on bootstrap samples by requiring $f_\Gamma^{\rm corr}$ to reproduce the OPE at $b_T=2a$ and $3a$. The ``Corrected TMDPDF'' points of \cref{fig:bspace} show the resulting $f_\Gamma^{\rm corr}$ for $b_T\geq2a$.

\subsection{Large-$b_T$ extrapolation and Fourier transform}
\label{sec:fourier}

The transformation to transverse momentum space requires the distribution over the full range of $b_T$, which we assemble in three pieces: the collinear PDF obtained on the same lattice ensemble at $b_T=0$, the N$^3$LO OPE of this PDF at $b_T=a$, and the corrected distribution $f_\Gamma^{\rm corr}$ of \cref{eq:power_correction} at $b_T\geq2a$, which supplements the ``TMDPDF'' determination by the fitted small-$b_T$ correction. All three pieces enter the Fourier transform, together with the extrapolation introduced below. Note that the light-cone TMDPDF should be logarithmically divergent as $b_T\to0$ according to the OPE. Although we normalize it to the colliear PDF at $b_T=0$ here, the difference only contributes to a contact term in the Fourier transform and is suppressed as a discretization effect in the $k_T$ space.

Beyond the largest separations resolved in the calculation, the TMDPDFs must be extrapolated for the Fourier transform. Inspired by the large $b_T$ behavior of the intrinsic soft function in \cref{sec:soft_extrapolation}, we extrapolate them with an exponential form,
\begin{align}
 f_\Gamma(x,b_T)\sim A_\Gamma(x)e^{-M_\Gamma(x)b_T}
 \label{eq:proton_tail}
\end{align}
in the extrapolation region. For every channel and $x$, we fit the seven points at $0.59\leq b_T\leq1.09\,\mathrm{fm}$ with loose prior settings. The fitted exponential is used from $b_T=7a \approx 0.59$ fm onward, and the reconstruction is propagated sample by sample through the Fourier transform.

\begin{figure*}[tbp]
 \centering
 \includegraphics[width=.32\textwidth]{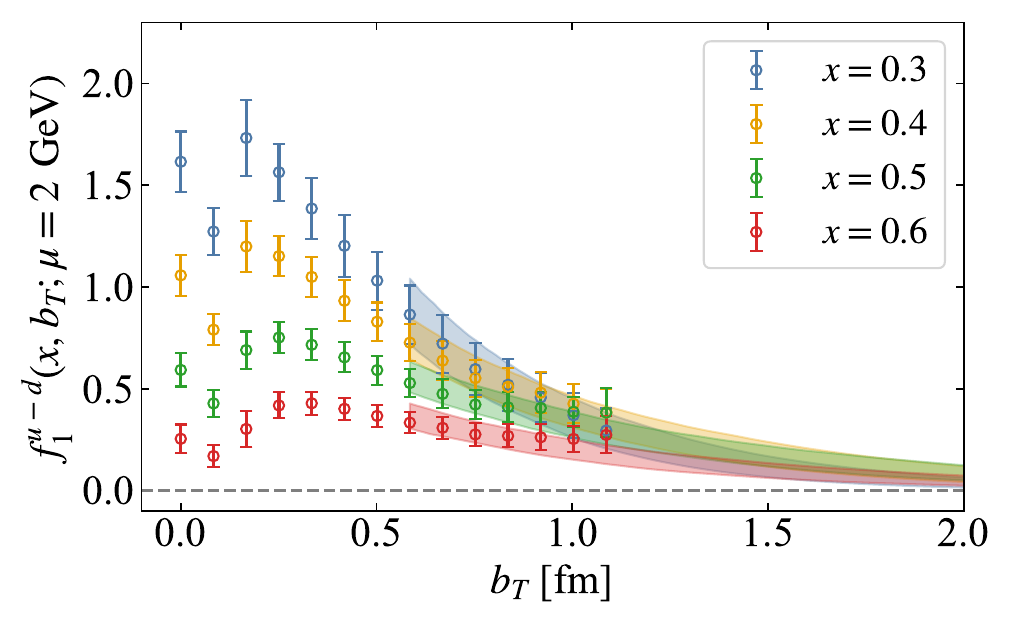}
 \includegraphics[width=.32\textwidth]{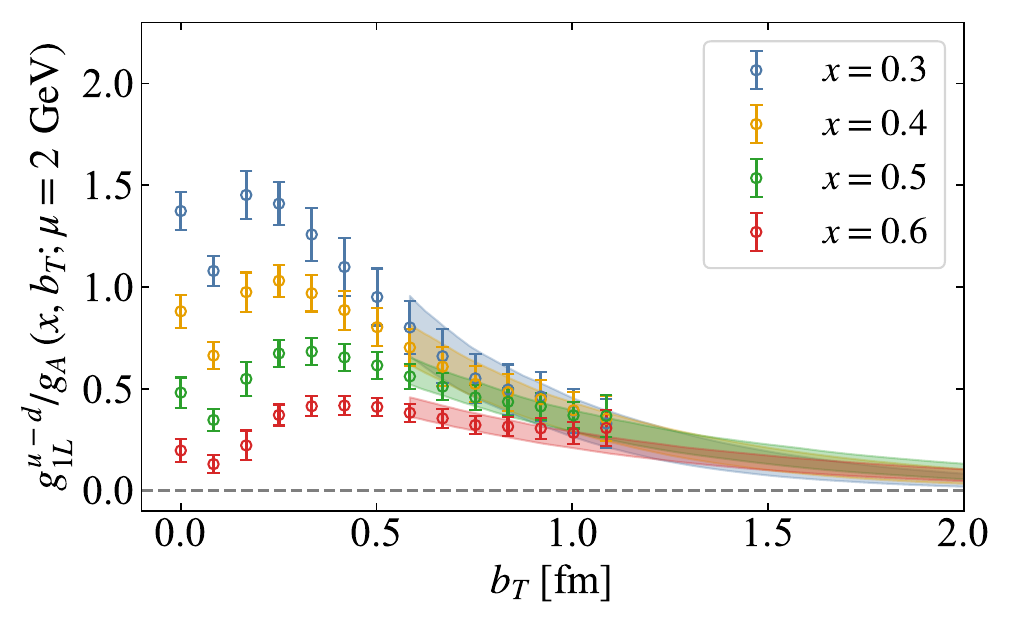}
 \includegraphics[width=.32\textwidth]{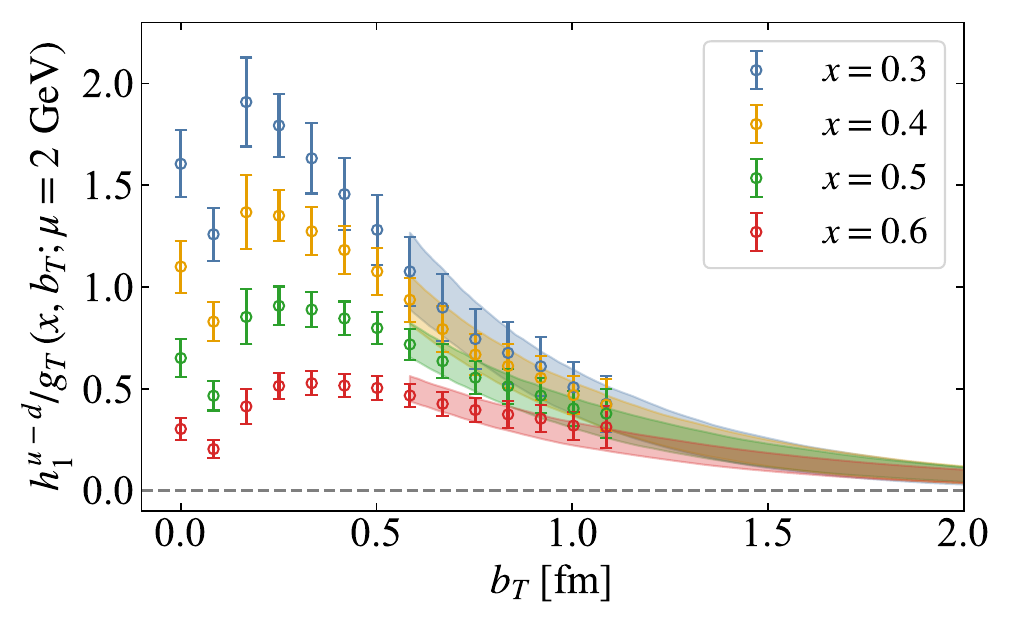}
 \caption{Transverse-separation profiles of the three spin channels and their fitted large-$b_T$ extrapolations. The points show the coordinate-space distributions that enter the transverse Fourier integral: the collinear PDF calculated on the same lattice ensemble at $b_T=0$, the N$^3$LO OPE at $b_T=a$, and the lattice TMDPDFs with the small-$b_T$ correction in \cref{eq:power_correction}for $b_T\geq2a$. The bands show the exponential extrapolation fitted over the resolved separations and continued beyond the largest one.}
 \label{fig:transverse_tails}
\end{figure*}

\cref{fig:transverse_tails} shows the resulting full $b_T$-range TMDPDFs for the three spin channels. At large $b_T$, the exponential fitted to the seven resolved separations is used to extend this decrease beyond the largest measured separation. At low $k_T$ the Bessel weight $b_T$ emphasizes large separations, so the reconstructed distributions there inherit a dependence on the extrapolation, which we account for through a broad prior on the decay mass, $\ln[M_\Gamma/(1~{\rm GeV})]\sim\mathcal{N}(\mu_S,(5\sigma_S)^2)$, where $\mu_S$ and $\sigma_S$ are the posterior mean and standard deviation of $\ln[m_S/(1\,\mathrm{GeV})]$ from the exponential soft-function fit. The shaded bands follow this exponential, refitted on each bootstrap sample over the same interval.

\subsection{Light-Cone TMDPDFs in $(x,k_T)$ Space}

With the small-$b_T$ treatment and the large-$b_T$ extrapolation in place, the $k_T$-space TMDPDFs follow from a Fourier transform of the complete coordinate-space profiles. All distributions considered here are azimuthally symmetric, so that the transform reduces to a Bessel integral,
\begin{align}
 f_\Gamma(x,k_T;\mu,\zeta)
 =\int_0^\infty\frac{db_T\,b_T}{2\pi}
 J_0(k_Tb_T)f_\Gamma(x,b_T;\mu,\zeta).
 \label{eq:transverse_fourier}
\end{align}
The transform is applied to the bootstrap distributions, with the systematic variations discussed above passed through the same exponential extrapolation and Bessel transform and combined in quadrature with the bootstrap uncertainty. Since the measure weights the integrand by $b_T$, the low-$k_T$ region receives contributions from the largest separations, while the oscillatory $J_0$ kernel suppresses them as $k_T$ increases. The resulting distributions have dimensions ${\rm GeV}^{-2}$ for $k_T$ expressed in GeV.

\begin{figure*}[tbp]
 \centering
 \includegraphics[width=.32\textwidth]{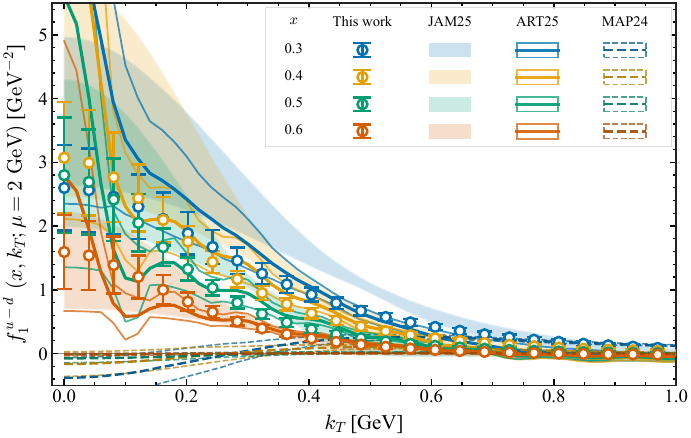}
 \includegraphics[width=.32\textwidth]{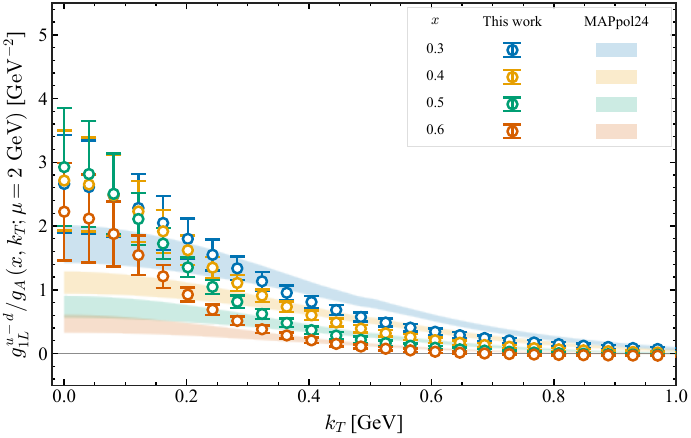}
 \includegraphics[width=.32\textwidth]{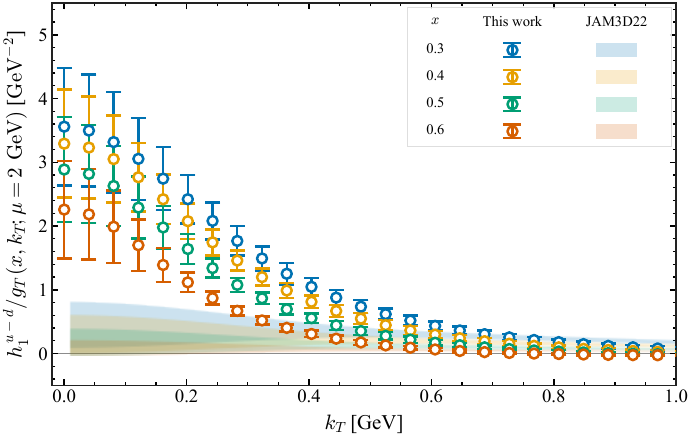}
 \caption{Momentum-space TMDPDFs at $\mu=2~{\rm GeV}$ and $\zeta=4~{\rm GeV}^2$ for $x=0.3,0.4,0.5,0.6$. The transform combines the small-$b_T$ prescription \sout{, resolved lattice data,} and the large-$b_T$ extrapolation. Comparisons use the fits identified in \cref{fig:bspace} and, for the transversity case, JAM3D22~\cite{Gamberg:2022kdb}.}
 \label{fig:kspace}
\end{figure*}

\cref{fig:kspace} shows the reconstructed distributions at the same representative $x$ values as in transverse-coordinate space. In all three channels the distributions have substantial magnitudes at low transverse momentum and decrease as $k_T$ increases. Their magnitudes depend on $x$, while the broad pattern of the $k_T$ dependence is similar across the channels within the precision of the results. The error bars retain the systematic uncertainties of the CS kernel and of the intrinsic soft function, propagated through the transform.

The unpolarized channel compares the lattice results with ART25~\cite{Moos:2025sal}, JAM25~\cite{Barry:2025glq}, and MAP24~\cite{Bacchetta:2024qre}. 
For clarity, we display the continuous Fourier–Bessel reconstruction as points with error bars, showing every other point of a uniform 100-point grid spanning $0\leq k_T\leq 2\,\mathrm{GeV}$.
The phenomenological fits have different $k_T$-dependencies and magnitudes, particularly at low $k_T$, where the lattice calculation can provide first-principles constraints.

The polarized channels offer a further perspective on how quark spin is correlated with transverse momentum. In the helicity panel, the lattice results tend to lie above MAPpol24~\cite{Bacchetta:2024yzl} at low $k_T$, with the comparison depending on $x$ and $k_T$. For transversity, the lattice central values lie above the displayed JAM3D22~\cite{Gamberg:2022kdb} bands at low $k_T$. These comparisons reflect the challenges in constraining the nonperturbative information of the polarized TMDPDFs and how lattice QCD can complement the phenomenological efforts.

\section{Conclusions}

In this work, we have determined the isovector unpolarized, helicity, and transversity TMDPDFs of the proton from lattice QCD at physical quark masses. The calculation brings together the proton quasi-TMD beam functions, CS kernel, intrinsic soft function, and collinear PDFs within a common unitary $2+1$-flavor domain-wall fermion setup, with chiral symmetry well preserved at finite lattice spacing. This unified framework enables a direct comparison of the transverse structure of the three spin channels at $\mu=2~{\rm GeV}$ and $\zeta=4~{\rm GeV}^2$.

From the momentum dependence of the pion quasi-TMDWF, we determine the Collins-Soper kernel at transverse separations beyond $b_T=1.2~\mathrm{fm}$. At small $b_T$, the kernel is consistent with the three-loop perturbative result and, over the overlapping ranges, agrees within uncertainties with recent lattice and phenomenological determinations. The same pion quasi-TMDWFs, combined with large-momentum pion form factors, yield the intrinsic soft function. Its transverse behavior depends on the scheme used to renormalize the quasi-TMD matrix elements. In our R scheme, unlike the quasi-beam function, the soft function exhibits a pronounced decrease with transverse separation, with a preference for an exponential over a Gaussian form in the fitted interval, motivating the form used to extrapolate the proton TMDPDFs at large $b_T$.

Combining the proton quasi-TMD beam functions with the CS kernel and intrinsic soft function, we obtain the light-cone TMDPDFs in $(x,b_T)$ space using a hard matching coefficient with NLL RG resummation. At short transverse distances, we constrain the distributions through the N$^3$LO OPE using collinear PDFs calculated with the same lattice setup. The residual difference between the matched distributions and the OPE at $b_T=2a$ and $3a$ determines the finite-momentum power correction, which is then applied to the matched distributions at those and larger separations. The resulting TMDPDFs extend to $b_T\simeq1.1~{\rm fm}$, providing access to their transverse dependence in the nonperturbative region. At moderate $x$, the three distributions differ in magnitude but exhibit similar transverse falloff within the present uncertainties. The ratios of the unpolarized and helicity distributions to transversity vary only weakly with $b_T$. Together, these results suggest that the nonperturbative $b_T$ dependence is similar among the three spin channels within the present uncertainties.

To obtain the transverse-momentum dependence, we Fourier transform the $(x,b_T)$-space profiles, which join the small-$b_T$ OPE input, the corrected TMDPDFs, and the exponential extrapolation at large $b_T$. The resulting distributions in the $(x,k_T)$-space are compared with phenomenological extractions across all three spin channels. The spread in magnitude and transverse-momentum dependence among the global analyses illustrates the present challenges in determining the nonperturbative TMDPDFs from experimental data. Our lattice results provide complementary first-principles information on these distributions, particularly in the polarized channels, where phenomenological constraints are more limited.

Extending the calculation to additional proton momenta, lattice spacings, and volumes will enable systematic studies of finite-momentum, discretization, and finite-volume effects. Improved precision at large transverse separations will further sharpen the reconstruction at low $k_T$. Together with continuing phenomenological progress and future measurements at the Electron-Ion Collider, these developments will advance a quantitative understanding of the proton's three-dimensional spin-dependent momentum structure.

\begin{acknowledgments}
\emph{Acknowledgments.}
We thank Valentin Moos, Lorenzo Rossi, Patrick C. Barry, Daniel Pitonyak, Matteo Cerutti, Congyue Zhang, and Aleksandra Lelek for sharing phenomenological results used for comparison, and Yushan Su for valuable discussions. The measurement of the correlators was carried out with the \texttt{GPT}~\cite{GPT} software suite and the \texttt{Grid}~\cite{Boyle:2016lbp,Yamaguchi:2022feu} library.

This material is based upon work supported by the U.S. Department of Energy, Office of Science, Office of Nuclear Physics through Contract No.~DE-SC0012704, No.~DE-AC02-06CH11357, within the framework of Scientific Discovery through Advanced Computing (SciDAC) award Fundamental Nuclear Physics at the Exascale and Beyond, and under the umbrella of the Quark-Gluon Tomography (QGT) Topical Collaboration with Award DE-SC0023646. This manuscript has been authored by Fermi Forward Discovery Group, LLC under Contract No. 89243024CSC000002 with the U.S. Department of Energy, Office of Science, Office of High Energy Physics. The work of YZ is also supported by the U.S. Department of Energy, Office of Science, Office of Nuclear Physics through the Early Career Award through Contract No.~DE-SCL0000017.

This research used awards of computer time provided by the INCITE program at Argonne Leadership Computing Facility, a DOE Office of Science User Facility operated under Contract DE-AC02-06CH11357, the ALCC program at the Oak Ridge Leadership Computing Facility, which is a DOE Office of Science User Facility supported under Contract DE-AC05-00OR22725, and the National Energy Research Scientific Computing Center, a DOE Office of Science User Facility supported by the Office of Science of the U.S. Department of Energy under Contract DE-AC02-05CH11231 using NERSC awards NP-ERCAP0028137 and NP-ERCAP0032114. Computations for this work were carried out in part on facilities of the USQCD Collaboration, which is funded by the Office of Science of the U.S. Department of Energy. We gratefully acknowledge the computing resources provided on Swing, a high-performance computing cluster operated by the Laboratory Computing Resource Center at Argonne National Laboratory. This research also used resources of the Argonne Leadership Computing Facility, a U.S. Department of Energy Office of Science user facility at Argonne National Laboratory and is based on research supported by the U.S. DOE Office of Science-Advanced Scientific Computing Research Program, under Contract No. DE-AC02-06CH11357.
\end{acknowledgments}

\appendix
\section{Collinear PDFs from Proton Matrix Elements}
\label[appsection]{sec:collinear}

\begin{figure*}[tbp]
 \centering
 \includegraphics[width=.32\textwidth]{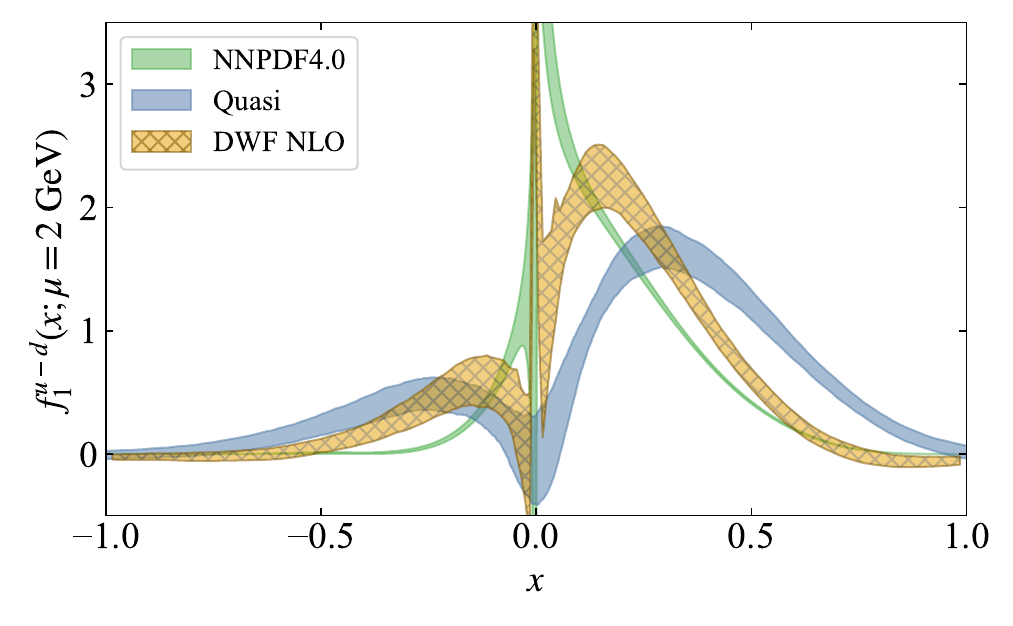}
 \includegraphics[width=.32\textwidth]{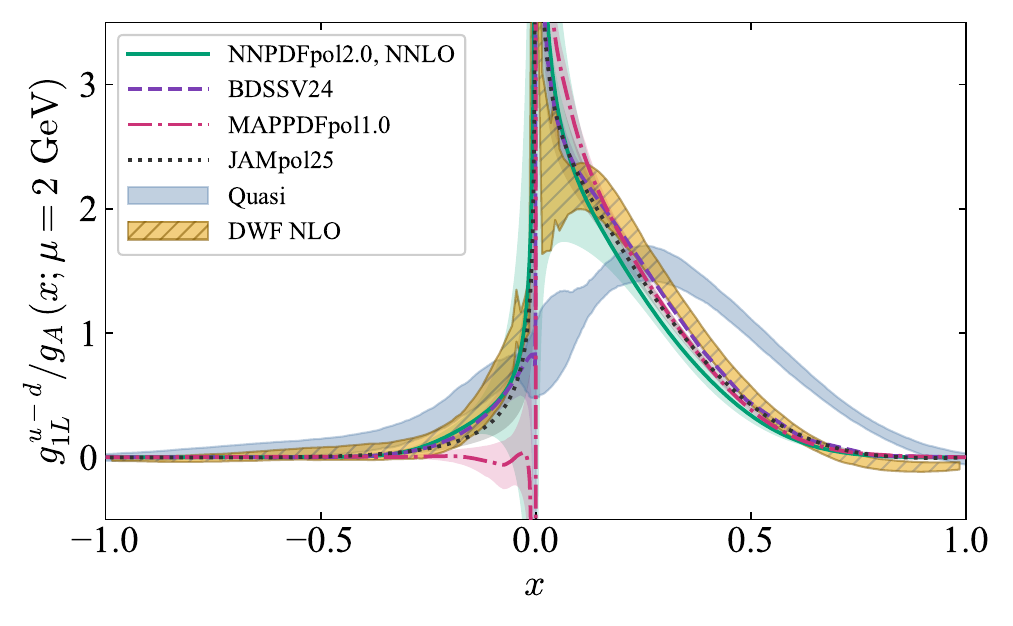}
 \includegraphics[width=.32\textwidth]{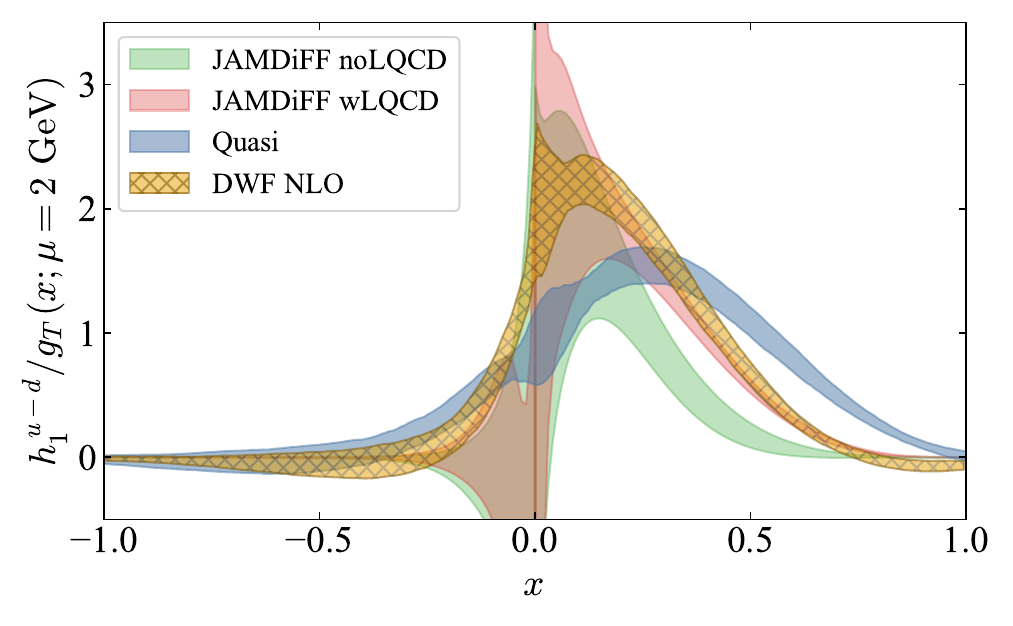}
 \caption{Hybrid-renormalized quasi-PDFs and NLO-matched collinear PDFs at $\mu=2~{\rm GeV}$. From left to right: unpolarized, helicity, and transversity channels. Phenomenological comparisons include NNPDF4.0~\cite{NNPDF:2021njg} in the unpolarized channel; NNLO NNPDFpol2.0~\cite{Cruz-Martinez:2025ahf}, BDSSV24~\cite{Borsa:2024mss}, MAPPDFpol1.0~\cite{Bertone:2024taw}, and JAMpol25~\cite{Cocuzza:2025qvf} in the helicity channel; and JAMDiFF~\cite{Cocuzza:2023oam,Cocuzza:2023vqs} in the transversity channel. The JAMDiFF fits without and with lattice-QCD constraints are labeled noLQCD and wLQCD, respectively.}
 \label{fig:collinear}
\end{figure*}

The small-$b_T$ expansion in \cref{sec:short_distance} uses collinear PDFs determined from the same proton matrix elements as the quasi-TMD beam functions. At $b_T=0$, the spatial bilinear reduces to the operator defining a quasi-PDF. Following the same analysis procedure in Refs.~\cite{Gao:2026hix,Gao:2026jkl}, we extract the unpolarized, helicity, and transversity distributions from these matrix elements on the same ensemble, with the proton momentum and local normalization used in the corresponding TMD channels.

We renormalize the quasi-PDF matrix element in the hybrid scheme,
\begin{align}
 \tilde h^{\rm hyb}_{\tilde\Gamma}(b_z,P_z;z_s)
 &=\mathcal N_{\tilde\Gamma}
 \frac{\tilde h^0_{\tilde\Gamma}(b_z,P_z)}{\tilde h^0_{\tilde\Gamma}(b_z,0)}
 \theta(z_s-|b_z|)\nonumber\\
 &\quad+\mathcal N_{\tilde\Gamma}
 \frac{\tilde h^0_{\tilde\Gamma}(b_z,P_z)}{\tilde h^0_{\tilde\Gamma}(z_s,0)}
 \theta(|b_z|-z_s),
 \label{eq:hybrid}\\
 \mathcal N_{\tilde\Gamma}&=\frac{\tilde h^0_{\tilde\Gamma}(0,0)}
                  {\tilde h^0_{\tilde\Gamma}(0,P_z)}.
 \label{eq:hybrid_normalization}
\end{align}
For $|b_z|<z_s$, the boosted matrix element is divided by the rest-frame correlator at the same separation; beyond $z_s$, the denominator is held fixed. The factor $\mathcal N_{\tilde\Gamma}$ normalizes the local matrix element in the same way as in the corresponding quasi-TMD channel. A longitudinal Fourier transform gives the quasi-PDF, which is matched at NLO to the light-cone PDF in the $\overline{\rm MS}$ scheme. \cref{fig:collinear} compares the distributions before and after this matching at $\mu=2~{\rm GeV}$.
We use $z_s/a=2,3,4$, corresponding to $z_s=0.1672,0.2508,0.3344\,\mathrm{fm}$. For all three channels, matching uses the Coulomb-gauge hybrid-scheme NLO kernels~\cite{Gao:2023lny,Gao:2026hix} evaluated at each $z_s$, with $\mu=2\,\mathrm{GeV}$ and $P_z=1.62\,\mathrm{GeV}$. The convolution is discretized with $\Delta y\simeq0.001$ over $-2\lesssim y\lesssim2$; the plus prescription is implemented by column-sum subtraction, and the leading-order identity is added. The $z_s$ dependence is incorporated by selecting one of these choices with equal probability for each bootstrap sample.

\begin{figure*}[tbp]
 \centering
 \includegraphics[width=.32\textwidth]{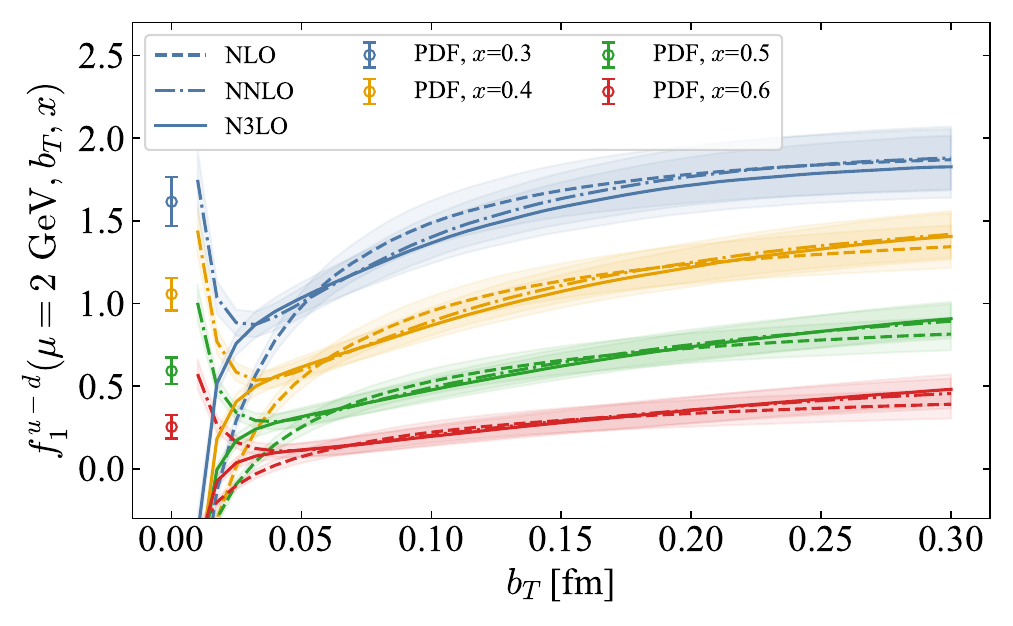}
 \includegraphics[width=.32\textwidth]{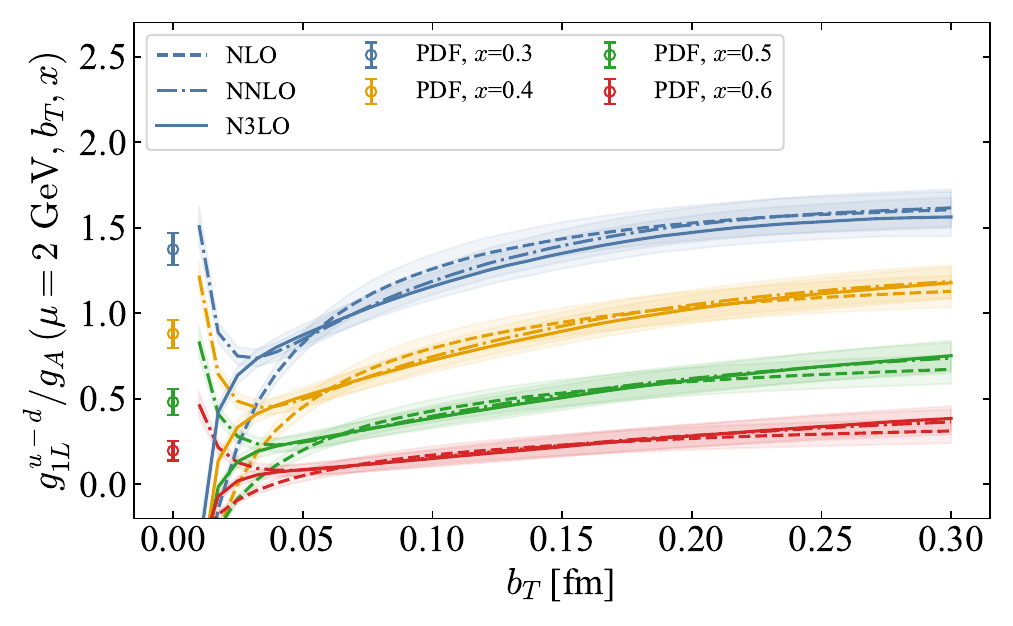}
 \includegraphics[width=.32\textwidth]{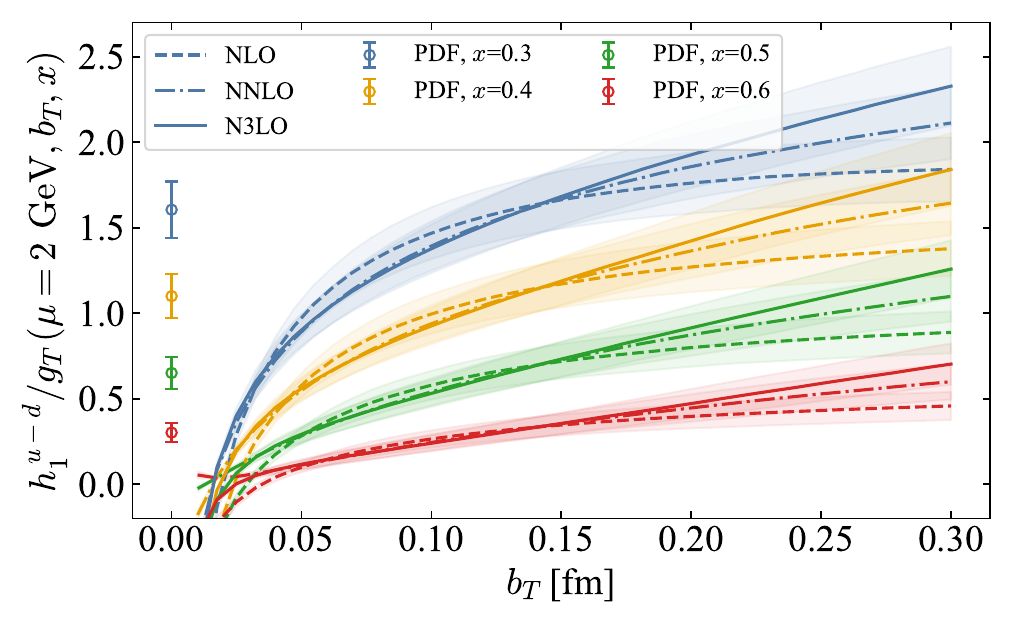}
 \caption{Small-$b_T$ OPE constructed from the collinear PDFs in this appendix. NLO, NNLO, and N$^3$LO coefficient functions are compared. The collinear PDF inputs are displayed at $b_T=0$ for reference.}
 \label{fig:ope_orders}
\end{figure*}

We can utilize the collinear nucleon PDF to obtain the TMDPDF at small $b_T$ by using the OPE given by \cref{eq:ope}. In \cref{fig:ope_orders} we show the TMDPDF from this matching using the coefficient function $C_\Gamma(x,b_T;\mu,\zeta)$ calculated at NLO, next-to-next-to-leading order (NNLO), and N$^3$LO. For $b_T>0.05$ fm, which is relevant for our study, the difference between NLO, NNLO, and N$^3$LO matching is smaller than the uncertainty from the errors of the collinear PDFs. At very small $b_T$ the different perturbative orders for $C_\Gamma(x,b_T;\mu,\zeta)$ give very different results pointing to the need of resummation.

The OPE predictions are shown at nonzero transverse separation. The renormalized TMDPDF and its coefficients contain logarithms of $b_T$, so the collinear PDF is not obtained by simply setting $b_T=0$ in the renormalized TMDPDF. The points at $b_T=0$ in \cref{fig:ope_orders} denote the collinear inputs and provide a reference for the bands at nonzero separation; the same convention is used in \cref{fig:bspace}.

\section{Spin-Channel Ratios in Transverse Momentum}
\label[appsection]{sec:momentum_ratios}

\begin{figure}[tbp]
 \centering
 \includegraphics[width=\linewidth]{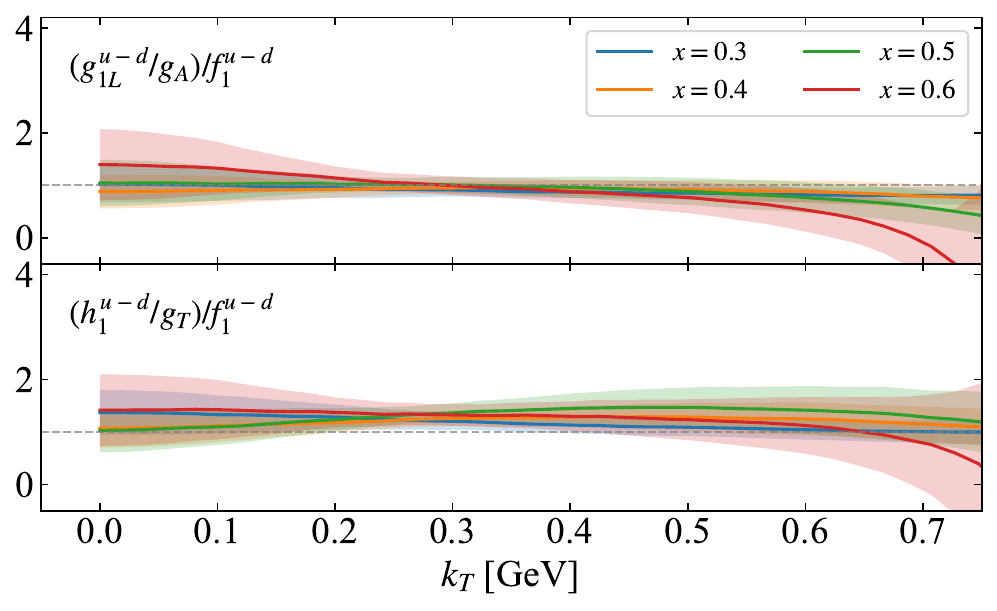}
 \caption{Ratios $(g_{1L}^{u-d}/g_A)/f_1^{u-d}$ (upper) and $(h_1^{u-d}/g_T)/f_1^{u-d}$ (lower) in transverse-momentum space. Each numerator and denominator is Fourier transformed separately; dashed lines mark unity.}
 \label{fig:momentum_ratios}
\end{figure}

The reconstructed momentum-space distributions provide a further comparison of spin dependence. \cref{fig:momentum_ratios} shows the helicity-to-unpolarized and transversity-to-unpolarized ratios at the representative $x$ values used in \cref{sec:results}. The helicity and transversity distributions retain the local charge normalization specified in \cref{sec:factorization}. The dashed lines at unity denote equality of the locally normalized distributions; they do not imply equality before division by the axial and tensor charges.

At low and intermediate $k_T$, both ratios show relatively modest variation at the present precision. The helicity ratio generally decreases with increasing $k_T$, with a more pronounced change in the central values at $x=0.6$. The transversity ratio is flatter over much of the displayed range, with central values often above unity. At larger $k_T$, the uncertainties broaden, particularly at $x=0.6$, and limit the resolution of differences between the spin channels.

The momentum-space comparison is complementary to the coordinate-space ratios in \cref{eq:channel_ratios}. Each numerator and denominator is Fourier transformed separately. The common $b_T$-dependent soft and CS-evolution factors in \cref{eq:matching} remain inside the integrals and therefore do not generally cancel, whereas the $b_T$-independent hard coefficient cancels in the ratio. The ratios consequently reflect the individual transverse profiles as well as the soft and evolution inputs. In particular, low $k_T$ receives contributions from a broad range of transverse separations and is sensitive to the extrapolation beyond the resolved lattice region. The small-$b_T$ treatment also enters the Fourier integrals, especially as $k_T$ increases.

\section{Scheme Dependence of the Intrinsic Soft Function}
\label[appsection]{sec:soft_scheme}

The intrinsic soft function $S_I^{\rm R}$ extracted in
\cref{sec:soft} uses the intermediate R scheme of
\cref{eq:ratio_scheme}. Let $M_b$ denote the bare pion quasi-TMD
wave-function matrix element at $P^z=0$, $b_z=0$, and transverse
separation $b_T$, and let $M_0$ denote its value at $b_T=0$ and $b_z=0$.
The ratio scheme divides the locally normalized wave function by
$M_b/M_0$, which introduces an explicit $b_T$ dependence into
the extraction of $S_I^{\rm R}$.

To exhibit this dependence, we restore $M_b/M_0$ to each of the two
wave functions in the denominator of the soft-function extraction.
With $O_{\rm bare}=Z_q O_{\overline{\rm MS}}$ for the nonlocal quark bilinear and $A_{\rm ren}=Z_A A_{\rm bare}$ for the local axial current, this gives
\begin{align}
  S_I^{\rm R}(b_T)\left[\frac{M_0}{M_b}\right]^2
  = \frac{S_I^{\overline{\rm MS}}(b_T)}{(Z_q Z_A)^2}\,,
\end{align}
where the $\overline{\rm MS}$ Coulomb-gauge soft function is defined through the following relation~\cite{Zhao:2023ptv}
\begin{align}\label{eq:cgsoft}
    \frac{{1\over N_c} \langle 0| \mbox{Tr}\!\left[ S^\dagger_n(b_T) S_n(0)\right]_{\vec{\nabla}\cdot \vec{A}=0}\! |0 \rangle}{S(b_T,\ldots,y_n=0)}  &= \frac{1}{\sqrt{S_I^{\overline{\rm MS}}(b_T)}}\,,
\end{align}
where $S_n$ represents a lightlike Wilson line along the direction $n$, and $S(b_T,\ldots)$ denotes the standard light-cone soft function. Both the numerator and denominator on the left-hand side are regularized using the same ultraviolet and rapidity regulators, collectively denoted by $\ldots$, while $y_n$ is a finite, freely chosen parameter that characterizes the CS scale dependence after rapidity renormalization.

\begin{figure}[tbp]
 \centering
 \includegraphics[width=\linewidth]{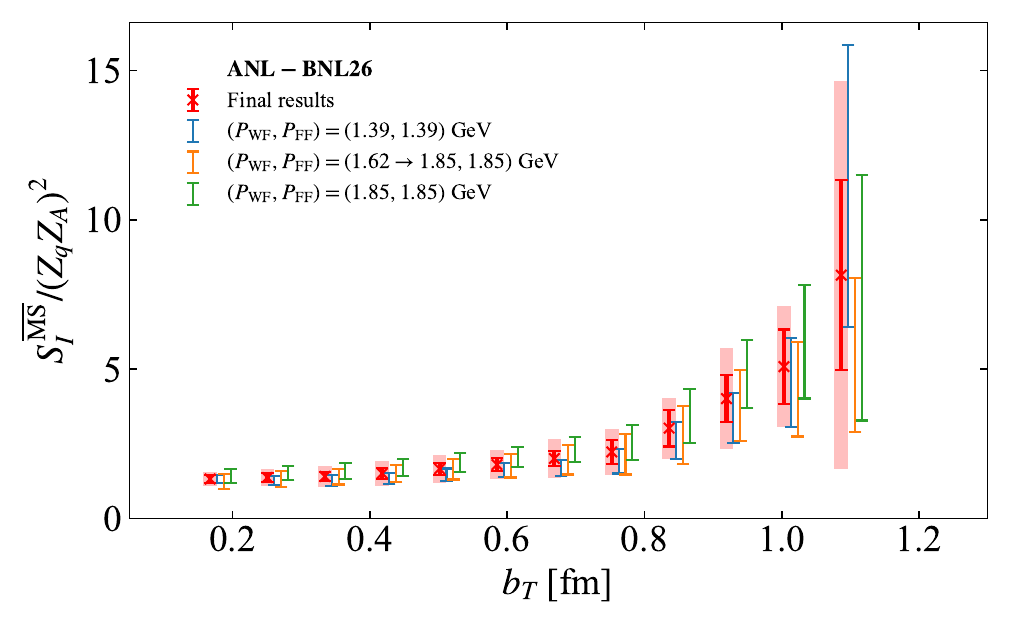}
 \caption{Intrinsic soft function $S_I^{\overline{\rm MS}}/(Z_q Z_A)^2$ as a function of $b_T$ for the three momentum pairs indicated in the legend. The red crosses show the combined result with statistical uncertainties, and the shaded bars show the total uncertainties. The factors $Z_q$ and $Z_A$ enter only through the overall normalization.}
 \label{fig:soft_msbar}
\end{figure}

\cref{fig:soft_msbar} shows ${S_I^{\overline{\rm MS}}(b_T)}/{(Z_q Z_A)^2}$ for each momentum pair and for their combination. The overall factor $(Z_q Z_A)^2$ is independent of $b_T$ and left undetermined, though empirically its value is close to 1~\cite{Gao:2026hix,Gao:2026jkl}.
The combined central values in \cref{fig:soft_msbar} rise with
$b_T$ over the measured range, which can be described by an exponential. This feature corresponds to an exponential decay in $b_T$ in the left-hand side of Eq.~\eqref{eq:cgsoft}. Over the same range, $S_I^{\rm R}$ decreases, with an exponential decay providing a good description over the fit interval specified in \cref{sec:soft}. 

In addition, the intrinsic soft function defined in Coulomb gauge is not the same quantity as the gauge-invariant intrinsic soft function built from staple-shaped Wilson lines, so their magnitudes and decay parameters are not directly comparable.

\bibliography{main}
\end{document}